\documentclass[11pt]{article}
\usepackage[T1]{fontenc}
\usepackage{lmodern}
\usepackage[margin=1in]{geometry}
\usepackage{amsmath,amssymb,amsthm,mathtools}
\usepackage{array}
\usepackage{needspace}
\usepackage{flafter}
\usepackage[numbers,square]{natbib}
\usepackage[colorlinks=true,linkcolor=blue,citecolor=blue,urlcolor=blue]{hyperref}
\providecommand{\doi}[1]{\href{https://doi.org/#1}{\nolinkurl{doi:#1}}}
\usepackage{microtype}
\usepackage{authblk}
\usepackage{tikz}
\usetikzlibrary{arrows.meta,positioning,calc,fit,decorations.pathreplacing}
\newtheorem{theorem}{Theorem}[section]
\newtheorem{lemma}[theorem]{Lemma}
\newtheorem{proposition}[theorem]{Proposition}
\newtheorem{corollary}[theorem]{Corollary}
\theoremstyle{definition}
\newtheorem{definition}[theorem]{Definition}
\theoremstyle{remark}
\newtheorem{remark}[theorem]{Remark}
\newcommand{\F}{\mathcal F}
\newcommand{\QMAone}{\mathrm{QMA}_1}
\newcommand{\inc}{\mathsf{i}}
\newcommand{\ret}{\mathsf{r}}
\newcommand{\Ran}{\operatorname{ran}}
\newcommand{\ket}[1]{\lvert #1\rangle}
\newcommand{\bra}[1]{\langle #1\rvert}
\newcommand{\norm}[1]{\lVert #1\rVert}
\newcommand{\abs}[1]{\lvert #1\rvert}
\newcommand{\Lsharp}{L_{\sharp}}
\newcommand{\Dhat}{\widehat D}
\DeclareMathOperator{\coker}{coker}

\newcommand{\mbSdat}{S_{\mathrm{dat}}}
\newcommand{\mbcirc}{\phi}
\newcommand{\mbmem}{\operatorname{mem}}
\newcommand{\mbP}{\mathbb{P}}
\newcommand{\mbword}{\mathcal{O}}
\newcommand{\mbinc}{\iota}
\newcommand{\mbagg}{b}
\newcommand{\mbcden}{\mathfrak{d}}
\newcommand{\mbgH}{\mathrm{H}}
\newcommand{\mbgT}{\mathrm{T}}
\newcommand{\mbgX}{\mathrm{X}}
\newcommand{\mbdig}{\xi}
\newcommand{\mbfac}{\mathsf{f}}
\newcommand{\mbmA}{a'}
\newcommand{\mbmB}{b'}
\newcommand{\mbmC}{c'}
\newcommand{\mbmE}{d'}
\newcommand{\mbmz}{w}
\newcommand{\mbmzc}{w'}
\newcommand{\mbmodA}{w_1}
\newcommand{\mbmodB}{w_2}
\newcommand{\mbres}{w}
\newcommand{\mbvec}{\omega}
\title{The Fermionic Cohomology Problem Is \texorpdfstring{$\QMAone$}{QMA1}-Complete on a Line}
\hypersetup{pdftitle={The Fermionic Cohomology Problem Is QMA1-Complete on a Line}}
\author{Yibin Wang}
\affil{Graduate School of Mathematics, Nagoya University, Nagoya, 464-8601, Aichi, Japan\authorcr
\texttt{yibinw0210@gmail.com}}
\date{}
\begin{document}
\maketitle
\begin{abstract}
The fermionic cohomology problem asks whether a local fermionic supercharge, an operator
that raises the particle number by one and squares to zero, has nonzero cohomology at a
specified particle number. In terms of the associated supersymmetric Hamiltonian, it asks
whether the ground energy at that particle number is zero or at least an inverse
polynomial. Cade and Crichigno proved this problem \(\QMAone\)-hard under occupation
constraints and placed it in \(\mathrm{QMA}\). In their hard instances the supercharge
squares to zero because all terms share an auxiliary site, which rules out geometric
locality. We prove that the problem, with or without constraints, is
\(\QMAone\)-complete for exactly encoded inputs and a fixed gate set even when the
supercharge is geometrically local on a line. The same holds for deciding whether
supersymmetry is unbroken, which is the analogous problem on the entire Fock space. The proof
replaces the auxiliary site by a fermionic clock, which turns a chain of local positive
semidefinite operators into a geometrically local supercharge. By theorems of Grewal and
Rudolph and of Liu and Vidick, \(\QMAone\) over this gate set equals \(\mathrm{QMA}\), so
these problems are also \(\mathrm{QMA}\)-complete. At a specified particle number, the
problem remains \(\QMAone\)-complete for terms on at most three modes in a bounded window,
whereas for at most two modes in such a window and without constraints the cohomology can be
computed in polynomial time.
Finally, estimating the ground energy on a line is \(\mathrm{QMA}\)-complete even when it is
known to be positive.
\end{abstract}

\section{Introduction}\label{sec:intro}
Quantum Hamiltonian complexity studies how local constraints determine
many-body ground states~\cite{Gharibian2015}. When the constraints are local
projectors and the question is whether they have a common zero-energy state,
the problem is quantum satisfiability~\cite{Bravyi2011}. Such exact questions
are naturally compared with \(\QMAone\), the variant of \(\mathrm{QMA}\) with
perfect completeness, and quantum satisfiability is \(\QMAone\)-complete already
on a line of particles of dimension eleven~\cite{Nagaj2008}. In supersymmetric
quantum mechanics the same kind of question has an algebraic side, because
zero-energy states are connected with the cohomology of a nilpotent operator,
the supercharge. Examples are Witten's deformation of the de Rham
complex~\cite{Witten1982} and, on a lattice, hard-core fermion models with
nilpotent charge-one supercharges~\cite{Fendley2003}, whose zero-energy spaces
are related to the cohomology of graph independence
complexes~\cite{Huijse2010}.

Cade and Crichigno introduced the corresponding decision problem, which asks whether the
cohomology of a locally given fermionic supercharge is nonzero at a specified particle
number, on a subspace selected by occupation constraints~\cite{Cade2024}. They proved that
this problem is \(\QMAone\)-hard and lies in \(\mathrm{QMA}\). Their hard instances obey no
geometric locality, and for the related problem of estimating the ground energy they asked
whether hardness survives geometric locality of the
Hamiltonian~\cite[Section~3.2]{Cade2024}. In earlier work we showed that on a chain it
does~\cite{WangExactZero}, but with supercharges whose terms all act on two auxiliary modes
at one end of the chain.

Quantum satisfiability does stay hard on a line, but its projectors can be chosen
independently of each other, whereas the terms of a supercharge have to be chosen so
that their sum squares to zero. Cade and Crichigno achieve this with an auxiliary site
on which every term acts. With such a site, the condition that the supercharge squares
to zero is no restriction,
because the
product of any even operator on the other modes with a creation operator of the site
squares to zero. In lattice models of supersymmetry such as those of
Refs.~\cite{Fendley2003,SannomiyaKatsuraNakayama2016}, by contrast, the supercharge
itself is a sum of local terms, and the condition that it squares to zero is a relation
between overlapping terms.

We show that hardness persists when the terms of the supercharge are themselves local on a
line. For exactly encoded inputs, the cohomology problem is \(\QMAone\)-complete even when
every term acts within a bounded window. So the condition that the supercharge squares to
zero does not make the zero-energy question easier than quantum satisfiability. By contrast,
if each term acts on at most two modes in a bounded window and there are no occupation
constraints, the cohomology can be computed in polynomial time.

\paragraph{The problem.}
A supercharge on \(M\) fermionic modes is an operator \(D\) that raises the particle number
by one and satisfies \(D^2=0\). It is given as a list of terms, each a product of creation
and annihilation operators with a coefficient, and it defines the supersymmetric Hamiltonian
\(\Delta_D=DD^\dagger+D^\dagger D\), which is positive semidefinite and preserves the
particle number. By Hodge theory, the zero-energy states of \(\Delta_D\) with \(r\)
particles correspond to the cohomology of \(D\) at degree \(r\), which consists of the
\(r\)-particle states annihilated by \(D\) modulo those in the image of \(D\). So the
cohomology is nonzero if and only if there is a state of energy exactly zero. We ask whether
there is such a state at a particle number specified in the input, with or without
occupation constraints, or at any particle number, which is the total-cohomology problem. As
in quantum satisfiability, a promise separates the two answers. A YES instance has a
zero-energy state of the required kind, and in a NO instance all states in question have
energy at least an inverse polynomial in \(M\).

In physical terms, a zero-energy state is a supersymmetric ground state, and the
total-cohomology problem asks whether supersymmetry is unbroken in the finite-volume sense
of Ref.~\cite{SannomiyaKatsuraNakayama2016}. Broken supersymmetry affects the low-energy
physics. In the extended Nicolai model on a periodic chain, for example, it implies gapless
fermionic excitations if the ground energy per site stays bounded away from zero and the
ground-state degeneracy does not depend on the length of the
chain~\cite[Section~IV.A]{SannomiyaKatsuraNakayama2016}. The Witten index does not decide
whether supersymmetry is broken, because it is the Euler characteristic of the cochain
complex that the supercharge defines~\cite[eq.~(2.32)]{Cade2024} and vanishes on the entire
Fock space.

A small example with unbroken supersymmetry is \(D=c_1^\dagger(1-n_2)\) on two modes, where
\(n_2\) is the number operator of mode \(2\). It satisfies \(D^2=0\) and \(\Delta_D=1-n_2\),
so the states with mode \(2\) occupied have energy zero and the vacuum has energy one. This
is a YES instance at the particle numbers one and two and a NO instance at particle number
zero. For \(D=c_1^\dagger\) the Hamiltonian is the identity, and supersymmetry is broken. An
example with overlapping terms is the Nicolai chain, to which the extended model reduces
when its parameter \(g\) vanishes~\cite[eq.~(3)]{SannomiyaKatsuraNakayama2016}. Up to taking
the adjoint, the supercharge of this chain is \(\sum_kc_{2k+1}^\dagger
c_{2k}c_{2k-1}^\dagger\). It squares to zero, because the product of a term with itself or
with a neighboring term contains a creation operator twice and therefore vanishes, while
terms farther apart anticommute.

Since the energy in question is exactly zero, we take the input to be exact as well, with
coefficients of modulus at most one in \(\mathbb Z[1/2,\sqrt2,i]\). The constraints are
given by a Boolean circuit, and the supercharge is promised to preserve the subspace that
they select. The class \(\QMAone\) is defined with the Hadamard, \(\mbgT\) and
controlled-NOT gates, as in the work of Cade and Crichigno~\cite[App.~A]{Cade2024}. Grewal
and Rudolph~\cite{GrewalRudolph2026} and, concurrently, Liu and Vidick~\cite{LiuVidick2026}
recently proved that \(\QMAone\) equals \(\mathrm{QMA}\) for suitable fixed gate sets,
including this one (Corollary~\ref{cor:qma}). Our \(\QMAone\)-complete problems are thus
\(\mathrm{QMA}\)-complete as well, but the proofs of \(\QMAone\)-completeness do not use
this.

In Ref.~\cite{WangExactZero} we showed that, on a chain with a geometrically local
Hamiltonian, the zero-energy problem on the entire Fock space is \(\QMAone\)-complete and
estimating the ground energy is \(\mathrm{QMA}\)-complete~\cite[Theorem~3.9 and
Proposition~8.1]{WangExactZero}. The nilpotent supercharges used there have no definite
particle number, and every term acts on the two auxiliary modes~\cite[Remark~8.2 and
Appendix~C.2]{WangExactZero}. The Hamiltonian does not act on these modes, and, as with the
auxiliary site of Cade and Crichigno, the supercharge squares to zero whatever the other
factors of its terms are~\cite[Theorem~7.2]{WangExactZero}. That reference also treats
Hermitian supercharges, whose square is the Hamiltonian and whose terms are geometrically
local~\cite[Definition~3.1 and Theorem~3.5]{WangExactZero}. The case in which every term of
a nilpotent supercharge is geometrically local was left
open~\cite[Section~9]{WangExactZero}, and it is the case that we settle here.

\paragraph{Results.}
We call a supercharge local if each of its terms acts on a bounded number of modes, and
geometrically local on a line if each term acts within a bounded number of consecutive
modes. We suppress most constants and the choice of the polynomials that bound the input
length and the energy in NO instances, and we name the precise statements in parentheses.

\begin{theorem}[Cade and Crichigno]\label{thm:intro-cc}
For local supercharges, the following hold.
\begin{enumerate}
\item[(i)] Deciding whether there is a zero-energy state that has a specified particle
number and satisfies given occupation constraints is \(\QMAone\)-hard and lies in
\(\mathrm{QMA}\)~\cite[Theorems~3 and~4]{Cade2024}.
\item[(ii)] Deciding whether the ground energy on the entire Fock space is at most a given
threshold or exceeds it by at least an inverse polynomial is
\(\mathrm{QMA}\)-complete~\cite[Theorem~1]{Cade2024}.
\end{enumerate}
\end{theorem}

\begin{theorem}[This paper, Theorems~\ref{thm:containment}, \ref{thm:main}
and~\ref{thm:five-modes}]
\label{thm:intro-line}
For local supercharges, deciding whether there is a zero-energy state is
\(\QMAone\)-complete, even when the supercharge is geometrically local on a line. The
same holds for zero-energy states with a specified particle number, with or without
occupation constraints. Without geometric locality, all these problems are
\(\QMAone\)-complete already for supercharges whose terms act on at most five modes.
\end{theorem}

Theorem~\ref{thm:intro-line} strengthens the hardness in Theorem~\ref{thm:intro-cc}(i).
Every term of the supercharge now acts within a bounded window, and the Hamiltonian is then
geometrically local as well, because terms on disjoint sets of modes anticommute. Hardness
also does not need the occupation constraints. Without geometric locality this already
follows by a route that Cade and Crichigno note (Remark~\ref{rem:aux-attribution}). Our hard
instances use no constraint and are not translation invariant, and their coefficients come
from one finite set for all system sizes. Since these instances also fit the formulation of
Cade and Crichigno, their problem itself remains hard on a line
(Section~\ref{sec:completeness-line}).

The next theorem concerns the number of modes on which a term of the supercharge has to act
for the problem to be hard on a line. At a specified particle number and without occupation
constraints, the change occurs between two and three modes. The satisfiability of projectors
on qubits, without geometric locality, changes at the same number, from solvable in
polynomial time for two qubits per projector~\cite{Bravyi2011} to \(\QMAone\)-complete for
three~\cite{Gosset2013}. We count the modes per term of the supercharge, while the terms of
the Hamiltonian \(\Delta_D\) can act on more. Already three creation and annihilation
operators per term suffice. This is the first nontrivial case, because a term raises the
particle number by one and so contains an odd number of these operators, and if all terms
are single creation operators, \(\Delta_D\) is a multiple of the identity.

\begin{theorem}[This paper, Theorems~\ref{thm:cubic} and~\ref{thm:cubic-hard}]
\label{thm:intro-short}
For supercharges that are geometrically local on a line, the following hold.
\begin{enumerate}
\item[(i)] If every term acts on at most three modes, deciding whether there is a
zero-energy state with a specified particle number, with or without occupation
constraints, is \(\QMAone\)-complete, already when every term contains at most three
creation and annihilation operators.
\item[(ii)] If every term acts on at most two modes and there are no occupation
constraints, the dimension of the cohomology at every particle number can be computed in
polynomial time.
\end{enumerate}
\end{theorem}

The algorithm in part~(ii) exists because for terms on at most two modes the condition
\(D^2=0\) forces a simple structure. Some modes keep their occupation, and once these
occupations are fixed, \(D\) splits into operators on disjoint sets of boundedly many
modes. The occupations can then be summed over along the line. This uses geometric
locality, since without it terms on at most two modes already encode the satisfiability of
Boolean formulas (Remark~\ref{rem:two-nonlocal}). The window in part~(i) has a constant length
that we do not optimize, and without occupation constraints the case of terms on three
consecutive modes remains open (Section~\ref{sec:discussion}).

Hardness on a line comes from two constructions (Section~\ref{sec:overview}). The one behind
Theorem~\ref{thm:intro-line}, the fermionic clock, applies more generally, to every chain of
positive semidefinite operators of norm at most one that preserve the particle number and of
which only neighbors may fail to commute. It turns such a chain into a supercharge each of
whose terms contains at most one of these operators and otherwise acts only on a bounded
number of consecutive additional modes. In contrast to an auxiliary site, each additional mode
occurs together with at most two of the operators, which are neighbors. The cohomology of
this supercharge consists of two copies of the kernel of the sum of the operators, and an
inverse-polynomial lower bound on the sum gives an inverse-polynomial energy bound for every
state of the Fock space (Theorem~\ref{thm:general}). The construction behind
Theorem~\ref{thm:intro-short}(i) uses at most three creation and annihilation operators per
term (Theorem~\ref{thm:cubic-hard}). In its NO instances, however, zero-energy states can
occur at smaller particle numbers than the specified one. Unlike the clock, it therefore does
not settle the problem on the entire Fock space.

When there is no zero-energy state, one can still ask how large the ground energy is. Our
last theorem shows that it is hard to estimate even when it is known to be positive.

\begin{theorem}[This paper, Proposition~\ref{prop:positive}]
\label{thm:intro-positive}
For supercharges that are geometrically local on a line and have no zero-energy state,
deciding whether the ground energy is at most one inverse polynomial or at least a larger
one is \(\mathrm{QMA}\)-complete.
\end{theorem}

Theorem~\ref{thm:intro-positive} carries Theorem~\ref{thm:intro-cc}(ii) over to supercharges
that are geometrically local on a line. For hardness we shift the Hamiltonian of the hard
instances of Theorem~\ref{thm:intro-line} by a small inverse polynomial, for example with
one new mode at the end of the line (Remark~\ref{rem:end-mode}), and use that \(\QMAone\)
equals \(\mathrm{QMA}\).

These results have three consequences for supersymmetric chains
(Section~\ref{sec:consequences}). Unless \(\mathrm{QMA}=\mathrm{NP}\), some supersymmetric
ground states on a line cannot be approximated to within an inverse polynomial by matrix
product states of polynomial bond dimension whose entries are exactly encoded with
polynomially many bits. Broken supersymmetry is certified by a contracting homotopy of
\(D\), that is, a linear map \(h\) that lowers the particle number by one and satisfies
\(Dh+hD=I\). Such a map exists exactly when the cohomology of \(D\) vanishes, and one of
small norm certifies a large ground energy (Lemma~\ref{lem:least-norm}). For the extended
Nicolai model with a positive parameter, one with few terms is
known~\cite{SannomiyaKatsuraNakayama2016}, but unless \(\mathrm{NP}=\mathrm{coNP}\), not
every supercharge on a line with broken supersymmetry has one with polynomially many terms
and exactly encoded coefficients of polynomial length.
Finally, counting the supersymmetric ground states at a specified particle number, which
Cade and Crichigno proved \(\#\mathrm P\)-hard on a subspace selected by occupation
constraints~\cite[Theorem~5]{Cade2024}, remains \(\#\mathrm P\)-hard on a line without
constraints.

Table~\ref{tab:comparison} arranges these results and those of earlier work by the locality
of the supercharge. The geometrically local hard instances of Theorem~\ref{thm:intro-line}
have at most 10 modes per term, all within 33 consecutive modes (Theorem~\ref{thm:main}).

\begin{table}[htbp]
\centering\small
\begin{tabular}{@{}>{\raggedright\arraybackslash}p{3.7cm}%
>{\raggedright\arraybackslash}p{3.8cm}%
>{\raggedright\arraybackslash}p{3.55cm}%
>{\raggedright\arraybackslash}p{3.55cm}@{}} Terms of the supercharge
 &Zero-energy state with a specified particle number
 &Zero-energy state on the entire Fock space
 &Ground energy on the entire Fock space, positive thresholds\\\hline\noalign{\vskip 3pt}%
local
 &\(\QMAone\)-hard, in \(\mathrm{QMA}\)\newline\cite[Theorems~3 and~4]{Cade2024}\newline
 \(\QMAone\)-complete\newline(Theorem~\ref{thm:five-modes})
 &\(\QMAone\)-complete\newline(Theorem~\ref{thm:five-modes})
 &\(\mathrm{QMA}\)-complete\newline\cite[Theorem~1]{Cade2024}\\\noalign{\vskip 4pt}
local, with geometrically local Hamiltonian
 &\(\QMAone\)-complete\newline(Theorem~\ref{thm:main})
 &\(\QMAone\)-complete\newline\cite[Theorem~3.9]{WangExactZero}
 &\(\mathrm{QMA}\)-complete\newline\cite[Prop.~8.1]{WangExactZero}\\\noalign{\vskip 4pt}
geometrically local
 &\(\QMAone\)-complete\newline(Theorem~\ref{thm:main})
 &\(\QMAone\)-complete\newline(Theorem~\ref{thm:main})
 &\(\mathrm{QMA}\)-complete\newline(Proposition~\ref{prop:positive})\\\noalign{\vskip 4pt}
geometrically local, at most three operators
 &\(\QMAone\)-complete\newline(Theorem~\ref{thm:cubic-hard})
 &open
 &open\\\noalign{\vskip 4pt}
geometrically local, on at most two modes
 &in \(\mathrm P\)\newline(Theorem~\ref{thm:cubic})
 &in \(\mathrm P\)\newline(Theorem~\ref{thm:cubic})
 &in \(\mathrm P\)\newline(Remark~\ref{rem:cubic-least})
\end{tabular}
\caption{The complexity of the problems by the locality of the supercharge, which becomes
more restrictive from row to row. Citations mark earlier results, and the other results
are proved here. Geometric locality refers to a line. The column for a specified particle
number allows occupation constraints except in the last row. The construction behind
Theorem~\ref{thm:five-modes} adapts that of the proof of Theorem~2 of
Ref.~\cite{Cade2024} (Remark~\ref{rem:aux-attribution}). The terms of the supercharges in
Ref.~\cite{WangExactZero} have no definite particle number.}
\label{tab:comparison}
\end{table}

\paragraph{Related work.}
Clique-homology problems encode a complex by a graph rather than by an explicit
fermionic differential. For their own gate set, Crichigno and Kohler proved
\(\QMAone\)-hardness of deciding whether the clique homology of a graph is nonzero in an
input-specified degree~\cite{CrichignoKohler2024}, which through independence complexes
also concerns the spaces of supersymmetric ground states of hard-core fermion
models~\cite[arXiv v1, Sections~2.2 and~5.3 and Appendix~C.2]{CrichignoKohler2024}. For
the weighted problem with a gap promise, King and Kohler gave a hardness reduction and
proved containment in \(\mathrm{QMA}\)~\cite{KingKohler2024}. Barak reports a gap in
the hardness proof and gives a complete proof of \(\QMAone\)-hardness for the gate set of
Crichigno and Kohler~\cite{Barak2026}. With hardness proofs that build on the reduction
of King and Kohler, Rudolph and Hayakawa, respectively, stated \(\QMAone\)-completeness
of the weighted and the unweighted problems for the gate set
\(\{\mbgX,\mathrm{CX},\mathrm{CCX},\mbgH\otimes\mbgH\}\)~\cite{Rudolph2024gateset,Hayakawa2026},
from which Grewal and Rudolph deduce completeness for
\(\mathrm{QMA}\)~\cite[Corollary~1.5]{GrewalRudolph2026}. With positive thresholds in
place of zero, Rayudu proved that estimating the least eigenvalue of the Laplacian of
the independence complex of a vertex-weighted graph in a given degree is
\(\mathrm{QMA}\)-hard~\cite{Rayudu2024}.

Supercharges with at most three operators per term occur in the cohomology of Lie
algebras. Using the perfect completeness of \(\mathrm{QMA}\), Aldi, Gharibian, and
Rudolph proved that a gapped basic-cohomology problem for two-step nilpotent Lie
algebras is \(\mathrm{QMA}\)-complete~\cite[Definition~43 and
Theorem~44]{AldiGharibianRudolph2026}, and they leave the complexity of the full
cohomology open. The hard instances of Theorem~\ref{thm:cubic-hard} come from extensions of
such algebras by
derivations, with twisted coefficients (Section~\ref{sec:cubic-hard}).

Hardness is also known without supersymmetry. O'Gorman, Irani, Whitfield, and Fefferman
proved that estimating the ground energy of the electronic-structure Hamiltonian is
\(\mathrm{QMA}\)-complete when the number of electrons and a finite single-particle basis
are given in the input~\cite{OGorman2022}. On a line, Aharonov, Gottesman, Irani, and Kempe
proved \(\mathrm{QMA}\)-completeness of approximating the ground energy of nearest-neighbor
Hamiltonians on a chain of particles of constant dimension~\cite{Aharonov2011}, and Rudolph,
Gharibian, and Nagaj proved that \((3,d)\)-quantum satisfiability on a line is
\(\QMAone\)-complete for a constant \(d\)~\cite{Rudolph2025}. Chains with a constant
spectral gap and a unique ground state are more tractable, since an area law gives
matrix-product-state approximations~\cite{Hastings2007} and the ground state can be
approximated in randomized polynomial time~\cite{LandauVaziraniVidick2015}. These results do
not apply here, because our energy bound for NO instances is only inverse polynomial and no
gap is promised on YES instances.

\paragraph{Organization.}
Section~\ref{sec:overview} gives an overview of the proofs. Section~\ref{sec:model} defines
the problems and states containment and completeness on a line. Sections~\ref{sec:source}
to~\ref{sec:geometry} construct the hard instances on a line, and
Section~\ref{sec:five-modes} those with terms on at most five modes and without geometric
locality. Sections~\ref{sec:positive} and~\ref{sec:cubic} treat positive thresholds and terms
on two and on three modes, and Section~\ref{sec:consequences} draws consequences for
supersymmetric chains. The appendices contain the remaining proofs.

\section{Overview of the proofs}\label{sec:overview}
\begin{figure}[htbp]
\centering
\begin{tikzpicture}[
  stage/.style={draw=blue!55!black,fill=blue!5,rounded corners=2pt,
    minimum height=1.05cm,text width=2.3cm,align=center,font=\small,execute at end node=\strut},
  flow/.style={-{Stealth[length=2mm]},thick,blue!55!black}]
 \node[stage] (source) at (0,0) {Chain of\\projectors};
 \node[stage] (selector) at (3.05,0) {Selector\\$\Lsharp$};
 \node[stage] (path) at (6.10,0) {Path\\complex};
 \node[stage] (clock) at (9.15,0) {Clock on the\\Fock space};
 \node[stage] (output) at (12.20,0) {Supercharge\\on a line};
 \draw[flow] (source)--(selector);
 \draw[flow] (selector)--(path);
 \draw[flow] (path)--(clock);
 \draw[flow] (clock)--(output);
 \foreach \x/\s in {0/{Section~\ref{sec:source-gates}},3.05/{Section~\ref{sec:selector}},
   6.10/{Sections~\ref{sec:grouping}, \ref{sec:typed}},9.15/{Section~\ref{sec:clock}},
   12.20/{Section~\ref{sec:geometry}}}
  \node[font=\small,anchor=base,inner sep=0pt] at (\x,-0.95) {\s};
\end{tikzpicture}
\caption{The stages of the first construction and the sections that treat them.}
\label{fig:construction}
\end{figure}
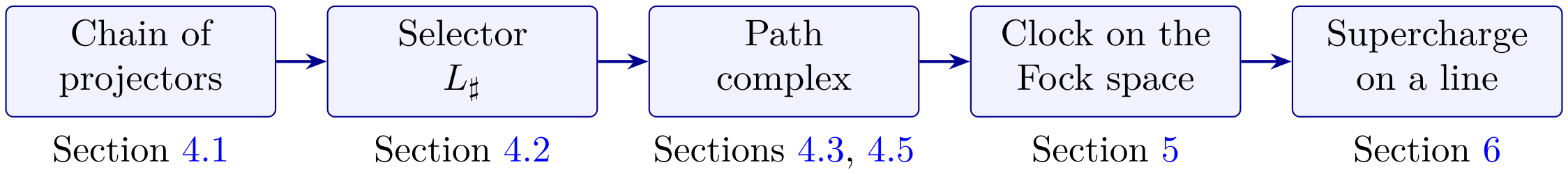

We outline the two constructions that give hardness on a line and then the upper bound. For
the first construction, we start from a chain of local projectors constructed from a
\(\QMAone\) verification circuit~\cite{WangExactZero} and turn it into a supercharge on a
line, in the stages shown in Figure~\ref{fig:construction}. We encode each site of the chain
by a block of fermionic modes. The result is a positive semidefinite operator \(\Lsharp\) on
the entire Fock space, the selector, whose zero-energy states have one particle in every
block and encode those of the chain. What remains is to
turn the selector into a supercharge. Without geometric locality this takes one step, which
follows the proof of Theorem~2 of Cade and Crichigno, who also note that it gives hardness
of the cohomology problem (Remark~\ref{rem:aux-attribution}). Multiplied by the creation
operator of one new mode, the selector becomes an operator that squares to zero and whose
Hamiltonian is the square of the selector. The new mode, however, occurs in every term. Up
to a scale, the selector is a sum of local operators \(L_1,\ldots,L_n\). To keep every term
local on a line, each \(L_j\) needs its own new mode \(a_j\) nearby, and the resulting
operator \(D=\sum_jc_{a_j}^\dagger L_j\) has
\[
 D^2=\sum_{j=1}^{n-1}c_{a_j}^\dagger c_{a_{j+1}}^\dagger[L_j,L_{j+1}],
\]
which need not vanish, because neighboring \(L_j\) need not commute.

The key idea is to test the \(L_j\) one at a time along a path and to realize this path by
further modes. We first replace the equation \(\Lsharp u=0\) by a linear system for several
copies of \(u\), the path complex (Section~\ref{sec:typed}). For two operators it has the
unknowns \(z_1\), \(v_1\) and \(z_2\) and reads \(z_2=z_1\), \(v_1=-L_1z_1\) and
\(v_1=L_2z_2\), which says that \(z_1=z_2=u\) and \((L_1+L_2)u=0\). In general the unknowns
are \(z_1,v_1,z_2,\ldots,v_{n-1},z_n\). The \(z_j\) are copies of \(u\), and \(-v_j\) is the
partial sum \((L_1+\cdots+L_j)u\), which has to return to zero at the end of the path. No
product of two of the \(L_j\) occurs, so their commutators play no role.

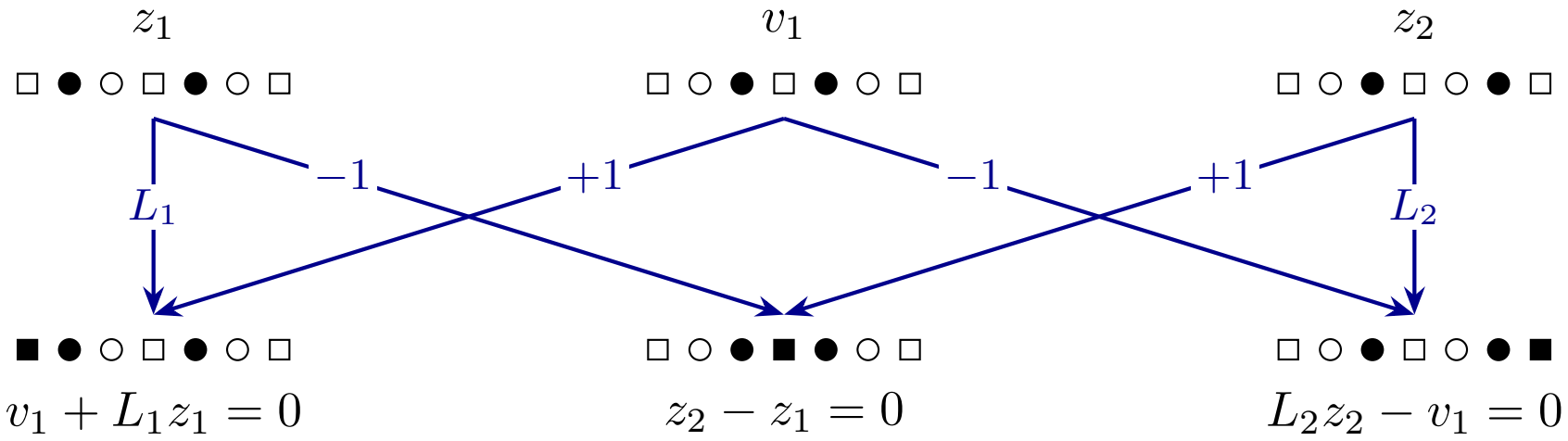
\begin{figure}[htbp]
\centering
\newcommand{\introclock}[3]{%
 \foreach \i in {0,...,6}{%
  \pgfmathtruncatemacro{\r}{mod(\i,3)}%
  \ifnum\r=0
   \draw (#1+0.3*\i-0.97,#2-0.07) rectangle ++(0.14,0.14);
  \else
   \draw (#1+0.3*\i-0.9,#2) circle (0.075);
  \fi}%
 \foreach \i in #3{%
  \pgfmathtruncatemacro{\r}{mod(\i,3)}%
  \ifnum\r=0
   \fill (#1+0.3*\i-0.97,#2-0.07) rectangle ++(0.14,0.14);
  \else
   \fill (#1+0.3*\i-0.9,#2) circle (0.075);
  \fi}}
\begin{tikzpicture}[
  arr/.style={-{Stealth[length=2mm]},thick,blue!55!black},
  lab/.style={font=\footnotesize,fill=white,inner sep=1pt}]
 \foreach \t/\x/\occ/\name in {0/-4.5/{1,4}/z_1,1/0/{2,4}/v_1,2/4.5/{2,5}/z_2}{
  \introclock{\x}{0}{\occ}
  \node[font=\small] at (\x,0.42) {$\name$};
  \coordinate (w\t) at (\x,-0.25);}
 \foreach \t/\x/\occ/\eqn in {0/-4.5/{0,1,4}/{v_1+L_1z_1=0},1/0/{2,3,4}/{z_2-z_1=0},2/4.5/{2,5,6}/{L_2z_2-v_1=0}}{
  \introclock{\x}{-1.9}{\occ}
  \node[font=\small] at (\x,-2.35) {$\eqn$};
  \coordinate (y\t) at (\x,-1.65);}
 \draw[arr] (w0)--(y0) node[lab,pos=0.45] {$L_1$};
 \draw[arr] (w0)--(y1) node[lab,pos=0.3] {$-1$};
 \draw[arr] (w1)--(y0) node[lab,pos=0.3] {$+1$};
 \draw[arr] (w1)--(y2) node[lab,pos=0.3] {$-1$};
 \draw[arr] (w2)--(y1) node[lab,pos=0.3] {$+1$};
 \draw[arr] (w2)--(y2) node[lab,pos=0.45] {$L_2$};
\end{tikzpicture}
\caption{The clock for two operators, on two pairs of modes (circles) and three markers
(squares), with filled symbols occupied. The upper patterns have no occupied marker and
carry the unknowns \(z_1\), \(v_1\) and \(z_2\). In them, from left to right, the wall lies
before both pairs, between them, and after both. The arrows show the supercharge, and their
labels give its action on the other modes, up to a common sign at each lower pattern. It
maps the lower patterns to zero, and it annihilates a combination of the upper patterns
exactly when the three equations hold. Figure~\ref{fig:clock-cell} shows all terms of the
clock.}
\label{fig:intro-clock}
\end{figure}

A chain of additional modes, the clock, then realizes this system on the line
(Section~\ref{sec:clock}). Figure~\ref{fig:intro-clock} shows it for two operators. The
clock consists of pairs of modes and of marker modes, one before the first pair and one
after each pair. In the states that encode the path, every pair holds one particle, and the
pairs with the particle in the second mode precede those with the particle in the first
mode. The position of the domain wall between these two groups is the position along the
path, and each position belongs to one of the unknowns \(z_1,v_1,z_2,\ldots,z_n\). If no
marker is occupied, the supercharge moves this wall by at most one step and occupies the
marker at the wall, so it raises the particle number by one. A term with \(L_j\) acts only
if there is a wall at the position of \(z_j\), and a further number operator in it ensures
that terms with neighboring \(L_j\) never act on the same occupation pattern. The \(L_j\)
that are farther apart commute. So no commutator of the \(L_j\) remains in the square of
this supercharge, and the other products cancel (Lemma~\ref{lem:clock-square}). Unlike the
clock of a history state, this clock orders the operators \(L_j\) and does not count the
gates of a circuit.

Since our energy bound covers the entire Fock space, all other occupations of the clock have
to be controlled as well. The remaining terms of the clock serve this purpose and give these
occupations a contracting homotopy of polynomially bounded norm. These occupations therefore
carry no cohomology, and together with the path complex this homotopy yields the energy
bound for NO instances. When the clock modes are interleaved with the other modes, every
term acts within a bounded window (Section~\ref{sec:geometry}). The analysis of the clock does
not use the origin of the \(L_j\), which gives the general statement of
Theorem~\ref{thm:general}.

The second construction uses supercharges with at most three operators per term. Up to sign,
the coefficients of the terms with three operators are then the structure constants of a
bracket, and \(D^2=0\) becomes the Jacobi identity of a Lie algebra, together with a
condition on the single creation operators. For Theorem~\ref{thm:intro-short}(i) we encode
the chain of projectors in the brackets of such an algebra, which we derive from one of
Aldi, Gharibian, and Rudolph~\cite{AldiGharibianRudolph2026} (Section~\ref{sec:cubic-hard}).

For the upper bound, we give a verifier with perfect completeness, for exact inputs and
without geometric locality (Section~\ref{sec:exact-complexity}). Since \(\QMAone\) equals
\(\mathrm{QMA}\), the problem of Theorem~\ref{thm:intro-cc}(i) also lies in \(\QMAone\) if
its constraints can be tested efficiently (Remark~\ref{rem:constraint-formats}). Our
verifier is direct and does not use this equality. A zero-energy state is a common solution
of \(D\psi=0\) and \(D^\dagger\psi=0\), a linear system of exponential size with few nonzero
entries in each row and column. Rudolph's verifier accepts solutions of such systems with
certainty and rejects every state of a NO instance with inverse-polynomial
probability~\cite{Rudolph2024gateset}. It requires, however, entries whose numerators and
denominators are bounded by a polynomial, whereas the denominator \(2^t\) of an exact
coefficient, whose exponent is given in binary, can have exponentially many digits. As in
Ref.~\cite{WangExactZero}, we therefore replace the multiplication by such a coefficient
with a chain of possibly exponentially many steps, which can be computed from their index
and whose coefficients come from a fixed finite set. All but polynomially many of these
steps are halvings, and since a halving also halves the effect of earlier errors, the loss
in the energy bound does not depend on \(t\).

The main ingredient that our proofs of \(\QMAone\)-hardness take from
Ref.~\cite{WangExactZero} is the chain of projectors with its energy bound
(Theorem~\ref{thm:source-chain}). That reference builds the chain on Nagaj's nearest-neighbor
construction. For the upper bound we use the multiplication by a coefficient through halving
steps and the common-kernel verification theorem
(Theorem~\ref{thm:exact-common-kernel-verification}) from there, and
Appendices~\ref{app:exact-implementation} and~\ref{app:verifier} prove both for the present
input model.

\section{Fermionic complexes and the decision problems}
\label{sec:model}

\subsection{Fock space, locality, and cohomology}\label{sec:fock}
All spaces in this paper are finite dimensional. The Fock space of \(M\) ordered
modes is \(\F_M=\bigoplus_{r=0}^M\F_M^r\), where
\(\F_M^r=\bigwedge^r\mathbb C^M\) is the subspace of \(r\)-particle states, which
we also call the degree-\(r\) subspace, and we put \(\F_M^r=0\) outside
\(0\le r\le M\). The annihilation and creation operators \(c_j,c_j^\dagger\) act
on it and satisfy the canonical anticommutation relations (CAR)
\[
 \{c_j,c_k\}=\{c_j^\dagger,c_k^\dagger\}=0,
 \qquad \{c_j,c_k^\dagger\}=\delta_{jk}I.
\]
Operators act from right to left. With a fixed normalized vacuum \(|0\rangle\) that
every \(c_j\) annihilates, the occupation ket for bits \(x_1,\ldots,x_M\) is
\[
 |x_1,\ldots,x_M\rangle
   =(c_1^\dagger)^{x_1}\cdots(c_M^\dagger)^{x_M}|0\rangle,
\]
a convention that fixes all fermionic signs relative to the stated mode order.
Write \(n_j=c_j^\dagger c_j\) and \(\mathcal N=\sum_j n_j\). An operator is even or
odd when it commutes or anticommutes with the fermion parity
\((-1)^{\mathcal N}\). Parity governs commutation on disjoint sets of modes, where an
even operator commutes with every operator, while two odd operators anticommute.

The operators in this paper are given as linear combinations of normal words
\[
 c_{u_1}^\dagger\cdots c_{u_a}^\dagger c_{v_1}\cdots c_{v_b},
 \qquad u_1<\cdots<u_a,\quad v_1<\cdots<v_b,
\]
whose creator and annihilator index sets may overlap. Such a word has charge \(a-b\),
factor count \(a+b\), and as support the union of the two index sets. Its diameter is
the largest supported index minus the smallest, or zero if the support is empty, and its
norm is at most one. A bound \(\rho\) on the diameter of all words is the geometric locality of
Section~\ref{sec:intro}, since it confines every word to a window of \(\rho+1\) consecutive
modes.

A differential is an operator \(D\) with \(D^2=0\) and \([\mathcal N,D]=D\), so that
it raises the degree by one. We write \(D_r\) for its restriction from degree \(r\)
to degree \(r+1\). The cohomology and the Laplacian of \(D\) are
\[
 H^r(D)=\ker D_r/\Ran D_{r-1},\qquad
 H^\bullet(D)=\bigoplus_r H^r(D),\qquad
 \Delta_D=DD^\dagger+D^\dagger D.
\]
They are related by a standard correspondence. Lim~\cite{Lim2020} proves it for real
matrices and notes that it holds over the complex numbers as well.

\begin{theorem}[Finite-dimensional Hodge correspondence]
\label{thm:discrete-hodge}
Let \((\mathcal H^\bullet,D)\) be a finite-dimensional cochain complex with an inner product
on each degree space \(\mathcal H^r\), let \(D_r\) be the component of \(D\) from degree
\(r\) to degree \(r+1\), and put \(\Delta_{D,r}=D_r^\dagger D_r+D_{r-1}D_{r-1}^\dagger\).
Then \(\ker\Delta_{D,r}=\ker D_r\cap\ker D_{r-1}^\dagger\), the space \(\mathcal H^r\)
decomposes orthogonally as
\(\Ran D_{r-1}\oplus\Ran D_r^\dagger\oplus\ker\Delta_{D,r}\), and
\(\ker D_r=\Ran D_{r-1}\oplus\ker\Delta_{D,r}\). So every class in
\(H^r(D)=\ker D_r/\Ran D_{r-1}\) has exactly one representative in the harmonic space
\(\ker\Delta_{D,r}\), which is thereby isomorphic to \(H^r(D)\).
\end{theorem}

A differential \(D\) on \(\F_M\) raises the particle number by one and \(D^\dagger\)
lowers it by one, so \(\Delta_D\) preserves it and restricts on \(\F_M^r\) to the
operator \(\Delta_{D,r}\) of Theorem~\ref{thm:discrete-hodge}. Hence \(H^r(D)\) is
isomorphic to the space of harmonic vectors with \(r\) particles, and
\(H^\bullet(D)\ne0\) if and only if \(\Delta_D\) has a nonzero kernel. In the language
of Section~\ref{sec:intro}, \(D\) is a supercharge whose terms are its words,
\(\Delta_D\) is its supersymmetric Hamiltonian, and the nonzero harmonic vectors, also
called zero modes, are its zero-energy states. The NO conditions below bound the energy
of a state, which for every \(\psi\in\F_M\) is
\begin{equation}\label{eq:energy}
 \langle\psi,\Delta_D\psi\rangle=\norm{D\psi}^2+\norm{D^\dagger\psi}^2 .
\end{equation}

A complex is contractible if it admits a contracting homotopy, also called a
contraction, that is, a degree-lowering map \(h\) with \(Dh+hD=I\). Such a map
makes every closed vector exact, so the cohomology vanishes. These notions and
Theorem~\ref{thm:discrete-hodge} apply equally to a two-term complex, that is, a
linear map from a space in one degree to a space in the next degree. For a linear
map \(R\), \(\sigma_{\min}(R)\) denotes the square root of the least eigenvalue of
\(R^\dagger R\), with value \(+\infty\) when the domain of \(R\) is zero.

\subsection{Exact inputs and the promise problems}
\label{sec:problems-inputs}

An input lists the terms of a differential one by one, as normal words with nonzero
coefficients. Each coefficient is represented exactly as
\begin{equation}\label{eq:coefficient}
 \alpha=\frac{a+b\sqrt2+i(c+d\sqrt2)}{2^t},
 \qquad a,b,c,d\in\mathbb Z,\quad t\in\mathbb Z_{\ge0},
 \qquad 0<|\alpha|\le1.
\end{equation}
These numbers lie in the dyadic subring \(\mathbb Z[1/2,\sqrt2,i]\) of the
coefficient field \(K_8=\mathbb Q(\zeta_8)=\mathbb Q(\sqrt2,i)\), where
\(\zeta_8=e^{\pi i/4}\). To fix the encoding, we write each of them in normalized
form, in which the four numerator coordinates are not all even when \(t>0\). This
does not restrict the coefficients, since every nonzero element of the subring has
exactly one normalized representation.

\begin{definition}[Exact list datum]\label{def:datum}
Fix an integer \(k\), the locality. An exact list datum consists of a mode
count \(M\ge0\) and an ordered list of occurrences
\(\alpha_1\mbword_1,\ldots,\alpha_T\mbword_T\) with \(T\ge0\), which
represents the operator
\[
 D=\sum_{e=1}^{T}\alpha_e\mbword_e
\]
on \(\F_M\). Each \(\mbword_e\) is a charge-one normal word on \(M\)
modes with support of at most \(k\) modes, and each \(\alpha_e\) is a
nonzero coefficient of the form \eqref{eq:coefficient} in normalized
form. Repeated words retain distinct list positions. The encoded length
\(\mbSdat\) of the datum is the length of its binary encoding in
Appendix~\ref{sec:canonical-syntax}. For an integer \(\rho\), the
datum has diameter at most \(\rho\) when every listed word has diameter
at most \(\rho\). For an integer \(f\), it has factor count at most \(f\)
when every listed word has factor count at most \(f\).
\end{definition}

Appendix~\ref{sec:canonical-syntax} defines when an input of one of the problems
below is valid and shows that this can be decided in deterministic polynomial time.
A valid input need not satisfy the promise of its problem. A YES instance or a NO
instance is an input that satisfies the promise together with the YES condition or
the NO condition.

\begin{definition}[Total-cohomology promise problem]\label{def:problem}
Fix nondecreasing integer polynomials \(p,g\ge1\) and integers \(k\) and \(\rho\). Here
and below, an integer polynomial is a polynomial with integer coefficients, and the
conditions on \(p\) and \(g\) mean that they are nondecreasing on the nonnegative
integers and take values at least one there. An input is an exact list datum of
Definition~\ref{def:datum} with locality \(k\) whose encoded length \(\mbSdat\) is at
most \(p(M)\) and whose listed words have diameter at most \(\rho\). For the operator
\(D\) that the datum represents, it is promised that \(D^2=0\) on \(\F_M\). The YES
condition is \(H^\bullet(D)\ne0\), and the NO condition is
\(\Delta_D\succeq g(M)^{-2}I\). The problem without the diameter bound is defined in the
same way, with the condition on the diameter omitted. For an integer \(f\), the
factor-count-\(f\) restriction of either problem has as inputs the inputs of that
problem whose listed words also have factor count at most \(f\), with the same promise
and the same YES and NO conditions.
\end{definition}

Inputs are written in a fixed self-delimiting binary encoding of integers and lists,
which Appendix~\ref{sec:canonical-syntax} specifies. In it the mode count is encoded in
unary as \(1^M0\), so that \(g(M)^{-2}\) is at least an inverse polynomial in the input
length, while coefficient coordinates, exponents, occurrence counts, and mode indices
are encoded in binary. We call inputs in this encoding, with every coefficient of the
form \eqref{eq:coefficient} in normalized form, exactly encoded, and we write
\(S_{\mathrm{in}}\) for the total length of an input, which the appendix specifies for
each problem.

The class \(\QMAone\) refers to a fixed gate set, and equalities between circuits are
exact in this paper, including their phases. The gates are the literal matrices
\[
 \mathcal G=\{\mbgH,\mbgT,\mathrm{CNOT}\},\qquad
 \mbgH=\frac1{\sqrt2}\begin{pmatrix}1&1\\1&-1\end{pmatrix},\qquad
 \mbgT=\operatorname{diag}(1,e^{i\pi/4})
 =\operatorname{diag}\Bigl(1,\frac{1+i}{\sqrt2}\Bigr),
\]
where the controlled-NOT gate acts by
\(\mathrm{CNOT}|z_1,z_2\rangle=|z_1,z_1\mathbin{\oplus}z_2\rangle\) for bits
\(z_1,z_2\), and \(\oplus\) denotes addition modulo two. Cade and Crichigno fix the same
gate set for \(\QMAone\)~\cite[App.~A]{Cade2024}, and so do Gosset and Nagaj, who use it
for exact projector measurements~\cite{Gosset2013}. Verifiers are polynomial-time
uniform circuits over \(\mathcal G\) with ancillary qubits that start in \(\ket0\) and
one output qubit that is measured in the computational basis. In the results of this
paper, a problem is in \(\QMAone\) if it has such a verifier with perfect completeness
that rejects every witness for a NO instance with probability bounded below by a
positive constant. Hardness refers to polynomial-time many-one reductions.

An inverse-polynomial soundness gap is enough for membership, since repetition on disjoint
witness registers or Marriott--Watrous amplification~\cite{MarriottWatrous2005} improves it
while preserving perfect completeness. For repetition, the conjunction of the outputs is
computed with Toffoli gates, which have exact circuits over \(\mathcal G\)
(Appendix~\ref{sec:hermitian-verifier}). In particular, every problem in \(\QMAone\) has a
verifier with perfect completeness that accepts every witness for a NO instance with
probability at most \(\tfrac12\)~\cite[Lemma~2.1]{WangExactZero}.

\begin{definition}[Specified-degree promise problem]\label{def:prescribed}
Fix \(p,g,k,\rho\) as in Definition~\ref{def:problem}. An input is an input of
Definition~\ref{def:problem} followed by a degree \(0\le\ell\le M\), given as the
codeword \(U(\ell)\) of Appendix~\ref{sec:canonical-syntax}, a self-delimiting binary
encoding of \(\ell\). The whole input, including \(U(\ell)\), has bit length at most
\(p(M)\), and it is promised that \(D^2=0\) on \(\F_M\). The YES condition is
\(H^\ell(D)\ne0\), and the NO condition is
\(\langle\psi,\Delta_D\psi\rangle\ge g(M)^{-2}\norm\psi^2\) for every
\(\psi\in\F_M^\ell\). The problem without the diameter bound and the factor-count-\(f\)
restrictions are defined as in Definition~\ref{def:problem}.
\end{definition}

The total-cohomology problem of Definition~\ref{def:problem} asks instead for nonzero
cohomology in some degree, and its NO condition imposes the bound in every degree,
since the Laplacian preserves the particle number. The two promises therefore differ. If
\(k\ge2\), \(\rho\ge1\) and \(p\) is large enough, the operator \(D=c_1^\dagger(1-n_2)\) of
Section~\ref{sec:intro} is a NO instance of Definition~\ref{def:prescribed} at \(\ell=0\)
and a YES instance of Definition~\ref{def:problem}. Here and below, a scalar in an operator
expression stands for that multiple of \(I\).

\subsection{Occupation constraints}
\label{sec:constraints}

Cade and Crichigno pose their cohomology problem, \(k\)-local Cohomology, for
supercharges given by efficiently computable local terms. The state space is the
subspace of the Fock space spanned by the occupation basis states that satisfy a list of
constraints~\cite[Sec.~4.1]{Cade2024}, so that the entire Fock space is the case of an
empty list. They proved that the problem is \(\QMAone\)-hard for four-local instances
and lies in \(\mathrm{QMA}\) (their Theorems~3 and~4). The proof of hardness counts locality
in sites of two modes each~\cite[Sec.~4.2]{Cade2024} and starts from quantum 3-SAT, which
is \(\QMAone\)-complete~\cite{Gosset2013}. Each word of the resulting supercharge acts only
on modes of the three sites of one clause and on one mode of an auxiliary site, hence on at
most 7 modes. The hard instances use occupation constraints and the highest degree in which
the constrained space is nonzero.

We now define a variant of this problem for exactly encoded inputs, in which a Boolean
circuit gives the constraints and the adjoint has two readings. An occupation word
\(z\in\{0,1\}^M\) labels the occupation ket \(\ket z=|z_1,\ldots,z_M\rangle\) of
Section~\ref{sec:fock}.

\begin{definition}[Constraint circuit]
\label{def:constraint-circuit}
A constraint circuit \(\mbcirc\) on \(M\) occupation bits is a Boolean circuit
with at least one gate, whose gates are the constants \(0\) and \(1\),
negations, and two-input conjunctions and disjunctions. Its value
\(\mbcirc(z)\in\{0,1\}\) on an occupation word \(z\) is that of its last gate,
and it is given by the list of its gates, encoded as in
Appendix~\ref{sec:canonical-syntax}. Put
\[
 V_{\mbcirc}=\operatorname{span}\{\ket z:\mbcirc(z)=1\},\qquad
 V_{\mbcirc}^\ell=V_{\mbcirc}\cap\F_M^\ell ,
\]
and let \(\mbP_{\mbcirc}\) and \(\mbP_{\mbcirc,\ell}\) be the orthogonal
projectors onto \(V_{\mbcirc}\) and \(V_{\mbcirc}^\ell\). Both projectors
are diagonal in the occupation basis and commute with \(\mathcal N\).
\end{definition}

For an operator \(D\) on \(\F_M\), write \(D_{\mbcirc}=\mbP_{\mbcirc}D\mbP_{\mbcirc}\).
Its adjoint \(D_{\mbcirc}^\dagger=\mbP_{\mbcirc}D^\dagger\mbP_{\mbcirc}\) is the
compression of \(D^\dagger\) to \(V_{\mbcirc}\), and it can differ from \(D^\dagger\) on
this space.

\begin{definition}[Constrained cohomology at a specified degree]
\label{def:constrained-degree}
Fix \(p,g,k,\rho\) as in Definition~\ref{def:problem}. An input consists of an
input \((D,\ell)\) of Definition~\ref{def:prescribed}, without its promise,
followed by the encoding of a constraint circuit \(\mbcirc\) on \(M\)
occupation bits, whose encoding has length at most \(p(M)\). It is promised that
\(DV_{\mbcirc}\subseteq V_{\mbcirc}\) and that \(D^2\psi=0\) for every
\(\psi\in V_{\mbcirc}\), and its YES and NO conditions are
\begin{align*}
 \textup{YES:}\quad &D\psi=0\text{ and }D^\dagger\psi=0
      \text{ for some nonzero }\psi\in V_{\mbcirc}^\ell,\\
 \textup{NO:}\quad &\norm{D\psi}^2+\norm{D^\dagger\psi}^2\ge g(M)^{-2}\norm\psi^2
      \quad\text{for every }\psi\in V_{\mbcirc}^\ell.
\end{align*}
Here \(D^\dagger\) is the adjoint on \(\F_M\), and we call this problem the
variant with the Fock adjoint. The variant with the restricted adjoint replaces
\(D^\dagger\) by \(D_{\mbcirc}^\dagger\) in both conditions. The problem
without the diameter bound and the factor-count-\(f\) restrictions of
either variant are defined as in Definition~\ref{def:problem}.
\end{definition}

The variant with the Fock adjoint takes the adjoint as the Hermitian conjugate on the
Fock space, as in eq.~(4.23) of Ref.~\cite{Cade2024}. Its NO condition is the one of
Cade and Crichigno, who state it as a lower bound on
\(\norm{(D\pm D^\dagger)\psi}\)~\cite[Sec.~4.1]{Cade2024}, because for
\(\psi\in V_{\mbcirc}^\ell\) the vectors \(D\psi\) and \(D^\dagger\psi\) have different
particle numbers, so that
\(\norm{(D\pm D^\dagger)\psi}^2=\norm{D\psi}^2+\norm{D^\dagger\psi}^2\). The variant
with the restricted adjoint, on the other hand, concerns cohomology on \(V_{\mbcirc}\).
Under the promise, the spaces \(V_{\mbcirc}^r=V_{\mbcirc}\cap\F_M^r\) form a cochain
complex with the restriction of \(D\), whose adjoint is the restriction of
\(D_{\mbcirc}^\dagger\), so by Theorem~\ref{thm:discrete-hodge} the YES condition says
that this complex has nonzero cohomology at degree \(\ell\).

The two variants have the same conditions if also
\(D^\dagger V_{\mbcirc}\subseteq V_{\mbcirc}\). This is the case for the trivial
constraint, the circuit \(\mbcirc_{\top}\) that consists of the constant gate \(1\) and
has an encoding of constant length. Then \(V_{\mbcirc_{\top}}=\F_M\), and both variants
coincide with the problem of Definition~\ref{def:prescribed}, in the promise and in
both conditions. In general they differ. For \(k\ge3\), \(\rho\ge2\) and \(p\) large enough, take
\(D=c_1^\dagger c_3^\dagger c_2\), \(\mbcirc(z)=1-z_2\) and \(\ell=2\) on three modes. Then
\(D\) vanishes on \(V_{\mbcirc}\), and \(V_{\mbcirc}^2\) is spanned by \(\ket{101}\), which
\(D^\dagger\) maps to a unit vector outside \(V_{\mbcirc}\). So this is a NO instance under
the Fock adjoint and a YES instance under the restricted adjoint.

\begin{remark}[Constraint formats and tests]
\label{rem:constraint-formats}
A Boolean formula or a list of local occupation constraints such as \(n_jn_{j'}=0\) is
converted into a constraint circuit in polynomial time. Cade and Crichigno also allow an
arithmetic circuit over the integers~\cite[Sec.~4.1]{Cade2024}, which we exclude because its
value can have exponentially many bits, while our verifiers test the constraints exactly. A
verifier must indeed test them, and not only the particle number. On two modes let
\(D=c_1^\dagger(1-n_2)\), \(\mbcirc(z)=1-z_2\) and \(\ell=1\). Then \(D\) preserves
\(V_{\mbcirc}\), and \(V_{\mbcirc}^1\) is spanned by \(\ket{10}\), which \(D^\dagger\) maps
to a unit vector in \(V_{\mbcirc}\), so this is a NO instance under either adjoint. But
\(\ket{01}\) outside \(V_{\mbcirc}\) has the same particle number and is annihilated by
\(D\) and \(D^\dagger\). In the proof of Theorem~4 of Ref.~\cite{Cade2024} the verifier
measures the particle number of the witness. Section~5.1 of that work takes a test of the
constraints to be efficient, and with this test and standard amplification the argument
gives membership in \(\mathrm{QMA}\).
\end{remark}

\subsection{Containment and completeness}
\label{sec:completeness-line}\label{sec:exact-complexity}

The problems defined above lie in \(\QMAone\), also without a bound on the diameter of the
words, and they are complete already for words of constant size and constant diameter.

\begin{theorem}[Containment]
\label{thm:containment}
For every integer \(k\) and all nondecreasing integer polynomials \(p,g\ge1\),
the problems of Definitions~\ref{def:problem} and~\ref{def:prescribed} and both
variants of the problem of Definition~\ref{def:constrained-degree}, without the
diameter bound, belong to \(\QMAone\) over the gate set \(\mathcal G\). So do
these problems for every integer \(\rho\) and the factor-count-\(f\)
restrictions of all of them for every integer \(f\).
\end{theorem}

Appendices~\ref{app:exact-implementation} and~\ref{app:verifier} prove this theorem along
the lines of Section~\ref{sec:overview}. They express the solutions of \(D\psi=0\) and
\(D^\dagger\psi=0\) as the kernel of a sparse Hermitian matrix whose entries have
polynomially bounded numerators and denominators, to which Rudolph's exact nullspace
verifier~\cite{Rudolph2024gateset} applies. Only the validity test of an input uses the
locality \(k\). For a constant \(k\) and without constraints, containment also follows from
Corollary~\ref{cor:qma}, because the problems are special cases of the positive-threshold
problems, which lie in \(\mathrm{QMA}\) (Section~\ref{sec:positive}). The direct proof also
covers words on any number of modes and the problems with constraints.

\begin{theorem}[Completeness on a line]\label{thm:main}
There are nondecreasing integer polynomials \(p,g\ge1\) for which, on
exactly encoded inputs with \(k=10\) and \(\rho=32\), the problems of
Definitions~\ref{def:problem} and~\ref{def:prescribed} and both variants of the
problem of Definition~\ref{def:constrained-degree} are \(\QMAone\)-complete
over the gate set \(\mathcal G\). They remain hard on inputs whose coefficients
all lie in one fixed finite set.
\end{theorem}

Appendix~\ref{app:completeness-proofs} proves this theorem. For hardness,
Sections~\ref{sec:source} to~\ref{sec:geometry} map each chain source of
Theorem~\ref{thm:source-chain}, which collects results of Ref.~\cite{WangExactZero}, to an
exact list datum whose operator \(\Dhat\) squares to zero. Theorem~\ref{thm:construction}
gives the cohomology of \(\Dhat\) and, for the source of a NO circuit
(Section~\ref{sec:source-gates}), a lower bound on its Laplacian. The same operator serves
all three problems, since its cohomology lies in two degrees, which the reduction computes,
and the trivial constraint suffices for the constrained problem.
Figure~\ref{fig:construction} summarizes the construction.

Completeness persists for all pointwise larger \(p\) and \(g\), since the hard instances
still satisfy both bounds and membership holds for all \(p\) and \(g\). The hard instances
of Theorems~\ref{thm:main} and~\ref{thm:five-modes} also fit the formulation of Cade and
Crichigno, since they use the entire Fock space and coefficients from a fixed finite set
(Remark~\ref{rem:output} and the proof of Theorem~\ref{thm:five-modes}). Their
\(\QMAone\)-hardness over \(\mathcal G\) at a specified degree therefore holds there as
well.

\begin{remark}[Checking nilpotency]\label{rem:check-nilpotency}
For an input without a constraint circuit and a constant \(k\), the promise \(D^2=0\)
can be checked in polynomial time. By the canonical anticommutation relations, a product
of two normal words on at most \(k\) modes each is a signed sum of at most \(2^k\)
normal words, and distinct normal words are linearly independent. So \(D^2=0\) exactly
when every coefficient of this expansion vanishes, which the zero test of
Appendix~\ref{sec:sparse-zero} decides without expanding a denominator. For the
specified-degree and total-cohomology problems, the completeness results of this paper
therefore also hold when \(D^2=0\) is checked instead of promised. On a subspace
\(V_{\mbcirc}\), however, the condition ranges over the occupation states that the circuit
selects, which can be exponentially many, so the three problems keep \(D^2=0\) as a promise.
\end{remark}

\section{From the chain source to a local path relation}
\label{sec:source}

This section turns the chain source of Ref.~\cite{WangExactZero} into a linear system
that carries its zero-energy space. Section~\ref{sec:selector} encodes the source by
fermions as the selector \(\Lsharp\), and Section~\ref{sec:grouping} groups the terms of
\(\Lsharp\) into local summands. With one auxiliary mode the selector already gives a
supercharge, but not a geometrically local one (Section~\ref{sec:five-modes}). This
supercharge is not used for the construction on a line, in which the summands become the
inputs to the two-term path complex of
Section~\ref{sec:typed}.

\subsection{The chain source}
\label{sec:source-gates}

For a promise problem in \(\QMAone\), take verifier circuits over the gate set
\(\mathcal G\) with perfect completeness that accept every witness on a NO
instance with probability at most \(\tfrac12\)
(Section~\ref{sec:problems-inputs}), and arrange their gates into ordered sweeps
on a line, with the output qubit on the last wire
(Appendix~\ref{app:source-chain}). We call the circuit for a YES instance a YES
circuit and the circuit for a NO instance a NO circuit, and we call the source
that the following theorem produces from it a YES source or a NO source.

\begin{theorem}[Exact chain source]
\label{thm:source-chain}
There is a polynomial-time map from these circuits to a chain of registers
\(B_1,\ldots,B_N\) of dimension eleven, with \(N\ge2\), and a list of Hermitian
projectors \(h_a\) with sum \(H_{\mathrm{src}}\) that has the following
properties.
\begin{enumerate}
\item[(i)] Each projector acts on one register or two adjacent registers, and
at most \(18\) of them act on any one register.
\item[(ii)] Every matrix entry has the form \eqref{eq:coefficient}, or is zero,
with an exponent and integer coordinates bounded by an absolute constant.
\item[(iii)] On a YES circuit, \(\ker H_{\mathrm{src}}\) is nonzero and spanned by the
history states of the witnesses that the circuit accepts with probability one, and its
dimension is the dimension of the space of these witnesses.
\item[(iv)] On a NO circuit \(H_{\mathrm{src}}\succeq\gamma I\) on the whole
register space, where \(0<\gamma\le1\) and \(\gamma^{-1}\) is bounded by a fixed
polynomial in \(N\).
\end{enumerate}
\end{theorem}

Appendix~\ref{app:source-chain} derives this theorem from Ref.~\cite{WangExactZero}, which
reconstructs Nagaj's history reduction~\cite{Nagaj2008} with explicit projectors, counts and
energy bound. The constructions and proofs below use only the properties stated in
Theorem~\ref{thm:source-chain}, and any polynomial bound on \(\gamma^{-1}\) in (iv) would
serve.

\subsection{The encoded Hamiltonian on the whole data Fock space}
\label{sec:selector}

We encode each register \(B_x\) by one particle in a data block \(C_x\) of eleven
modes \(b_{x,\alpha}\), \(1\le\alpha\le11\). In the original order the data modes come
block by block, in increasing \(x\) and then \(\alpha\), and their Fock space
\(W=\F_{11N}\) is the original Fock space. The ordered joint embedding of the
registers into \(W\) is
\[
 \mathcal E_{\mathrm{data}}\ket{\alpha_1,\ldots,\alpha_N}
 =b_{1,\alpha_1}^{\dagger}\cdots b_{N,\alpha_N}^{\dagger}\ket{0}.
\]
An operator \(A\) on \(\bigotimes_{x\in T}B_x\), where \(T\) is one register or two
adjacent registers, is lifted to \(W\) by
\[
 \Phi_T(A)=\sum_{\boldsymbol\alpha,\boldsymbol\beta}
 A_{\boldsymbol\alpha,\boldsymbol\beta}
 \prod_{x\in T}b_{x,\alpha_x}^{\dagger}b_{x,\beta_x},
 \qquad
 N_x=\sum_{\alpha=1}^{11}b_{x,\alpha}^{\dagger}b_{x,\alpha},
\]
with the product ordered by increasing block index. Here \(N_x\) counts the particles
in block \(x\), and we write \(\mathcal L\) for the joint eigenspace of
\(N_1,\ldots,N_N\) with all eigenvalues one. The map \(\mathcal E_{\mathrm{data}}\) is a
unitary from \(\bigotimes_xB_x\) onto \(\mathcal L\), because it sends the product
basis to the occupation basis of \(\mathcal L\).

\begin{lemma}[Encoded operators]\label{lem:encoded}
Let \(T\) be one register or two adjacent registers, and let \(A\) be an
operator on \(\bigotimes_{x\in T}B_x\).
\begin{enumerate}
\item[(a)] \(\Phi_T(A)\) has even fermionic parity and commutes with
every \(N_y\).
\item[(b)] \(\Phi_T\) is linear and \(\Phi_T(A)^\dagger=\Phi_T(A^\dagger)\).
\item[(c)] \(\Phi_T(A)\mathcal E_{\mathrm{data}}
=\mathcal E_{\mathrm{data}}(A\otimes I)\), where \(I\) acts on the
registers outside \(T\).
\item[(d)] If \(A\succeq0\), then \(\Phi_T(A)\succeq0\) on the entire
Fock space \(W\).
\end{enumerate}
\end{lemma}
\begin{proof}
Each factor \(b_{x,\alpha}^\dagger b_{x,\beta}\) is even and preserves
every block number, and factors from different blocks commute, which proves (a)
and (b). For (c), consider an occupation state with one particle in each block. The
factor of block \(x\) gives zero unless mode \(\beta_x\) of that block is occupied, and
then it replaces that mode by \(\alpha_x\). Being even, it passes the creators
of the other blocks without a sign.

For (d), by linearity it suffices to treat \(A=\ket v\bra v\) with an unnormalized
vector \(v\). For one register, \(\Phi_{\{x\}}(\ket v\bra v)=a_v^\dagger a_v\) with
\(a_v=\sum_\beta\overline{v_\beta}\,b_{x,\beta}\). For two adjacent registers \(x<y\),
the annihilator \(b_{x,\beta_x}\) anticommutes with both factors of the pair
\(b_{y,\alpha_y}^\dagger b_{y,\beta_y}\), so it commutes with the pair and
\[
 b_{x,\alpha_x}^\dagger b_{x,\beta_x}b_{y,\alpha_y}^\dagger b_{y,\beta_y}
 =b_{x,\alpha_x}^\dagger b_{y,\alpha_y}^\dagger
  b_{y,\beta_y}b_{x,\beta_x}.
\]
Hence \(\Phi_{\{x,y\}}(\ket v\bra v)=A_v^\dagger A_v\) with
\(A_v=\sum_{\boldsymbol\beta}\overline{v_{\boldsymbol\beta}}\,
b_{y,\beta_y}b_{x,\beta_x}\). Both forms are positive semidefinite on
every occupation of the blocks, including empty and multiply occupied
ones.
\end{proof}

Part~(c) concerns only the one-particle-per-block subspace. The selector adds to the lifted
source a penalty that excludes all other block occupations. With \(S_a\) for the one or two
registers on which the projector \(h_a\) of Theorem~\ref{thm:source-chain} acts, we define
it as
\begin{equation}\label{eq:selector}
 \Lsharp=\sum_a\Phi_{S_a}(h_a)+\sum_{x=1}^N(N_x-1)^2 .
\end{equation}

\begin{proposition}[Full-space selector relation]
\label{prop:source-selector}
The operator \(\Lsharp\) is Hermitian, positive semidefinite, and
commutes with every \(N_x\) and with the total number \(\mathcal N\). Moreover
\begin{equation}\label{eq:legal}
 \Lsharp\,\mathcal E_{\mathrm{data}}=\mathcal E_{\mathrm{data}}H_{\mathrm{src}},
 \qquad
 \Lsharp\succeq I\ \text{ on }\mathcal L^\perp.
\end{equation}
Consequently \(\ker\Lsharp=\mathcal E_{\mathrm{data}}(\ker H_{\mathrm{src}})\),
every vector in this kernel has total particle number \(N\), and on a NO source
\(\Lsharp\succeq\gamma I\) on all of \(W\).
\end{proposition}
\begin{proof}
By Lemma~\ref{lem:encoded}, every \(\Phi_{S_a}(h_a)\) is Hermitian, positive
semidefinite and commutes with all block numbers. On a joint eigenspace with
block numbers \(r_x\) the penalty equals \(\sum_x(r_x-1)^2\), which is at least
one unless the eigenspace is \(\mathcal L\), so \(\Lsharp\succeq I\) on
\(\mathcal L^\perp\). On \(\mathcal L\) the penalty vanishes, and
Lemma~\ref{lem:encoded}(c) gives the first relation of \eqref{eq:legal}. Since
\(\mathcal E_{\mathrm{data}}\) is unitary onto \(\mathcal L\), the kernel
statements follow, and on a NO source \(\Lsharp\succeq\gamma I\) on
\(\mathcal L\) and \(\Lsharp\succeq I\succeq\gamma I\) on \(\mathcal L^\perp\).
\end{proof}

\subsection{Local positive semidefinite inputs}
\label{sec:grouping}

The clock of Section~\ref{sec:clock} takes a sequence of bounded positive semidefinite
local operators as
inputs. To obtain them, we write \(\Lsharp\) as an explicit list of normal words and
group these by position. For a projector on one register \(x\), every nonzero entry
\((h_a)_{\alpha\beta}\) gives the occurrence
\((h_a)_{\alpha\beta}\,b_{x,\alpha}^\dagger b_{x,\beta}\). For a projector on the
registers \(x\) and \(x+1\), every nonzero entry
\((h_a)_{(\alpha,\alpha'),(\beta,\beta')}\) gives the occurrence
\[
 -(h_a)_{(\alpha,\alpha'),(\beta,\beta')}\;
 b_{x,\alpha}^\dagger b_{x+1,\alpha'}^\dagger b_{x,\beta}b_{x+1,\beta'},
\]
with a sign because \(b_{x,\beta}\) anticommutes with \(b_{x+1,\alpha'}^\dagger\).
The penalty of a block is
\[
 (N_x-1)^2=I-N_x-2\sum_{\alpha<\beta}
 b_{x,\alpha}^\dagger b_{x,\beta}^\dagger b_{x,\alpha}b_{x,\beta},
\]
which gives the identity word with coefficient one, the words
\(b_{x,\alpha}^\dagger b_{x,\alpha}\) with coefficient \(-1\), and two
occurrences of coefficient \(-1\) of each quartic word. Together these occurrences form
the list
\begin{equation}\label{eq:rawlist}
 \Lsharp=\sum_{e=1}^K\alpha_eW_e,\qquad K=O(N),
 \qquad|\alpha_e|\le1,\quad\norm{W_e}\le1,
\end{equation}
of words of charge zero on at most four modes and with at most four factors. Every
coefficient is an entry of a source projector up to sign, or it equals \(\pm1\), and
the bound on \(K\) holds because by Theorem~\ref{thm:source-chain}(i) there are at
most \(18N\) projectors, each with at most \(11^4\) entries.

A nonidentity word is supported in one block or in two adjacent blocks, and we say that
it belongs to the first of them, while the identity word of \((N_x-1)^2\) belongs to
block \(x\). The occurrences of each block make up one input. Put \(n=N\), let \(K_j\)
be the number of occurrences that belong to block \(j\), and put
\begin{equation}\label{eq:Lj}
 \kappa=2^{\lceil\log_2\max_jK_j\rceil},\qquad
 L_j=\frac1\kappa\Bigl(\sum_{\min S_a=j}\Phi_{S_a}(h_a)+(N_j-1)^2\Bigr)
 \quad(1\le j\le n).
\end{equation}
The scale \(\kappa\) normalizes the inputs, and since it is a power of two, the
coefficients of \(L_j\) remain dyadic. We also put \(C_{n+1}=\varnothing\).

\begin{lemma}[Local positive semidefinite inputs]\label{lem:grouping}
The operators \(L_j\) satisfy \(0\preceq L_j\preceq I\), they preserve every block
number and the total particle number, and \(L_j\) is supported on
\(C_j\cup C_{j+1}\). They satisfy
\begin{equation}\label{eq:sumLj}
 [L_j,L_k]=0\ (|j-k|>1),\qquad
 S:=\sum_{j=1}^nL_j=\Lsharp/\kappa.
\end{equation}
On NO source instances, \(S\succeq\delta I\) with \(\delta=\gamma/\kappa\).
Moreover \(\kappa\) is bounded by an absolute constant.
\end{lemma}
\begin{proof}
In \eqref{eq:Lj} the operators \(\Phi_{S_a}(h_a)\) are positive semidefinite by
Lemma~\ref{lem:encoded}(d), and so is \((N_j-1)^2\), as the square of a Hermitian operator.
Hence \(L_j\succeq0\). Moreover \(\norm{L_j}\le1\) by the choice of \(\kappa\), since
\(L_j\) is a sum of \(K_j\) occurrences of norm at most \(\kappa^{-1}\). The other statements before
\eqref{eq:sumLj} also follow from Lemma~\ref{lem:encoded}. For \(|j-k|>1\) the sets
\(C_j\cup C_{j+1}\) and
\(C_k\cup C_{k+1}\) are disjoint, and even operators on disjoint mode sets
commute. Every occurrence belongs to exactly one block, which gives the sum,
and Proposition~\ref{prop:source-selector} then gives the NO lower bound. Finally, at most
\(18\) projectors act on block \(j\), each with at most \(11^4\) nonzero
entries, and the penalty contributes \(122\) occurrences, so \(K_j\) is bounded
by an absolute constant.
\end{proof}

\subsection{Five modes without geometric locality}
\label{sec:five-modes}

Without a diameter bound, five modes per word suffice for hardness, because the selector then gives a
differential directly. Add one auxiliary mode with annihilation operator
\(c_{\mathrm{aux}}\), number it first, so that the mode count is \(M=11N+1\), and put
\begin{equation}\label{eq:aux-mode}
 D_{\mathrm{aux}}=c_{\mathrm{aux}}^\dagger\Lsharp .
\end{equation}
The occurrences \(\alpha_ec_{\mathrm{aux}}^\dagger W_e\) for the list
\eqref{eq:rawlist} of \(\Lsharp\) represent this operator, and their words are
normal words because the auxiliary mode comes first.

\begin{proposition}[The auxiliary-mode differential]
\label{prop:aux-mode}
The operator \(D_{\mathrm{aux}}\) is a differential on \(\F_M\) with
\(\Delta_{D_{\mathrm{aux}}}=\Lsharp^2\), and its words act on at most five modes.
Its cohomology is isomorphic to \(\ker H_{\mathrm{src}}\) in the degrees \(N\)
and \(N+1\) and vanishes in all others. On the source of every NO circuit,
\(\Delta_{D_{\mathrm{aux}}}\succeq\gamma^2I\) with \(\gamma\) as in
Theorem~\ref{thm:source-chain}.
\end{proposition}
\begin{proof}
The operator \(\Lsharp\) is Hermitian and even and preserves the particle number
(Lemma~\ref{lem:encoded} and Proposition~\ref{prop:source-selector}), and it does not
involve the auxiliary mode, so it commutes with \(c_{\mathrm{aux}}\) and
\(c_{\mathrm{aux}}^\dagger\). Hence \(D_{\mathrm{aux}}\) raises the particle number by
one, \(D_{\mathrm{aux}}^2=(c_{\mathrm{aux}}^\dagger)^2\Lsharp^2=0\), and
\(\Delta_{D_{\mathrm{aux}}}=\Lsharp^2
\{c_{\mathrm{aux}}^\dagger,c_{\mathrm{aux}}\}=\Lsharp^2\). To find the kernel of this
Laplacian, write every vector of \(\F_M\) in the unique form
\(\omega_0+c_{\mathrm{aux}}^\dagger\omega_1\) with the auxiliary mode empty in
\(\omega_0\) and \(\omega_1\), on which \(\Lsharp\) acts as on \(W\). So
Proposition~\ref{prop:source-selector} gives the NO bound and the kernel of
\(\Lsharp^2\), which consists of two copies of \(\ker H_{\mathrm{src}}\) with \(N\) and
\(N+1\) particles, and Theorem~\ref{thm:discrete-hodge} identifies the cohomology.
\end{proof}

\begin{theorem}[Five modes per word]
\label{thm:five-modes}
There are nondecreasing integer polynomials \(p,g\ge1\) for which, on exactly
encoded inputs with \(k=5\) and without the diameter bound, the problems of
Definitions~\ref{def:problem} and~\ref{def:prescribed} and both variants of the
problem of Definition~\ref{def:constrained-degree} are \(\QMAone\)-complete over
the gate set \(\mathcal G\).
\end{theorem}
\begin{proof}
Membership is Theorem~\ref{thm:containment}. For hardness, map a verifier circuit to its
source and to \(D_{\mathrm{aux}}\), with \(\ell=N\) for the problems at a specified
degree and with the circuit \(\mbcirc_{\top}\) of Section~\ref{sec:constraints} for
those with constraints. By Theorem~\ref{thm:source-chain}(iv) there is a nondecreasing
integer polynomial \(g\ge1\) with \(\gamma^{-1}\le g(N)\), and \(g(N)\le g(M)\). So
Proposition~\ref{prop:aux-mode} gives the YES conditions, and it gives the NO conditions
on all of \(\F_M\). The list has \(O(M)\) occurrences with coefficients from a fixed finite
set by Theorem~\ref{thm:source-chain}(ii), so \(p\) is chosen as in
Appendix~\ref{app:completeness-proofs}.
\end{proof}

No order of the modes makes this construction geometrically local. For any two modes
\(u<u'\) of one block, the word \(c_{\mathrm{aux}}^\dagger c_u^\dagger c_{u'}^\dagger
c_uc_{u'}\) has coefficient \(-2\) in \(D_{\mathrm{aux}}\), up to sign in every order, since
only the penalty \((N_x-1)^2\), expanded in Section~\ref{sec:grouping}, gives words with two
creators in one block. Every data mode lies in such a pair, so in every order some word has
diameter at least \((M-1)/2\).

\begin{remark}[Relation to the construction of Cade and Crichigno]
\label{rem:aux-attribution}
This is the construction in the proof of Theorem~2 of Ref.~\cite{Cade2024},
eqs.~(3.11)--(3.14), with \(\Lsharp\) in place of their operator \(B\) and one
auxiliary mode in place of their auxiliary pair. Like \(\Lsharp\), the operator
\(B\) is the sum of an encoded Hamiltonian and a penalty on incorrectly occupied
sites. They encode each qubit by one particle in two modes, and their penalty has
a coupling larger than the norm of the qubit Hamiltonian that \(B\) encodes,
whereas here coefficient one suffices by Lemma~\ref{lem:encoded}(d).

The route to hardness of the cohomology problem is also theirs. Their footnote~25 notes that
Kitaev's clock Hamiltonian with perfect completeness in place of \(B\) gives it, with a
supercharge that is then \(6\)-local. The footnote mentions neither the unit, a site of two
modes in the proof of their Theorem~3, nor occupation constraints. This route needs none, because
the proof of their Theorem~2 works on the entire Fock space, with a penalty on incorrectly
occupied sites in place of constraints.
\end{remark}

\subsection{An ordered two-term path complex}\label{sec:typed}
To obtain a supercharge on a line, we return to the inputs \(L_j\) of Section~\ref{sec:grouping} and
express the condition \(Su=0\) for their sum \(S\) through equations that contain at most one
input each. One group of equations identifies copies of \(u\) along a path, and the sum of the
other equations is the condition that \(S\) imposes on the common copy. Ordered
elimination will make this equivalence explicit without commuting adjacent inputs.

The construction works for any \(n\ge1\) operators \(L_1,\ldots,L_n\) on a
finite-dimensional Hilbert space \(W\). Set \(q=2n-1\). On two
copies of \(W^{\oplus q}\), write domain coordinates as
\((z_1,v_1,z_2,\ldots,v_{n-1},z_n)\) and output coordinates as
\((b_1,a_1,b_2,\ldots,a_{n-1},b_n)\). With \(v_0=v_n=0\), define
\begin{equation}\label{eq:typed}
 a_j=z_{j+1}-z_j\quad(1\le j<n),\qquad
 b_j=v_j-v_{j-1}+L_jz_j\quad(1\le j\le n).
\end{equation}
Denote this square matrix by \(M_{\mathrm{path}}\), and its two-term differential by
\(D_{\mathrm{path}}
=\left(\begin{smallmatrix}0&0\\M_{\mathrm{path}}&0\end{smallmatrix}\right)\). For \(n=2\),
the kernel of \(M_{\mathrm{path}}\) is given by the equations \(z_2-z_1=0\),
\(v_1+L_1z_1=0\) and \(-v_1+L_2z_2=0\) of Section~\ref{sec:overview}, whose solutions have
\(z_1=z_2=u\) and \((L_1+L_2)u=0\).

\begin{lemma}[Ordered elimination]\label{lem:elimination}
The matrix \(M_{\mathrm{path}}\) is equivalent under invertible domain and codomain
coordinate changes to \(I_W^{\oplus(2n-2)}\oplus S\), where
\(S=\sum_jL_j\). If \(S\) is Hermitian, the total cohomology of
\(D_{\mathrm{path}}\) has dimension \(2\dim\ker S\).
\end{lemma}
\begin{proof}
On the domain we use the coordinates
\[
 d_j=z_{j+1}-z_j,\qquad
 t_j=v_j+\sum_{k\le j}L_kz_k,\qquad u=z_1,
\]
with \(1\le j<n\), which determine the old ones successively. On the codomain we retain
\(a_j\), replace the first \(n-1\) remaining coordinates by \(\sum_{k\le j}b_k\), and use
the final coordinate
\[
 \sum_{j=1}^n b_j-\sum_{\ell=1}^{n-1}
              \left(\sum_{j>\ell}L_j\right)a_\ell.
\]
This change is also invertible, and substitution of \eqref{eq:typed} gives
\((d_1,\ldots,d_{n-1};t_1,\ldots,t_{n-1};Su)\), which is the asserted form. The
identity summands have zero cohomology, so the remaining cohomology is
\(\ker S\oplus\coker S\), and for Hermitian \(S\) the cokernel is canonically identified
with the kernel.
\end{proof}

This settles the cohomology. The NO condition also needs a norm bound on the inverse
path map, for which we assume that the inputs are positive semidefinite.

\begin{lemma}[Inverse bound]\label{lem:typed-inverse}
Suppose \(0\preceq L_j\preceq I\) for every \(j\) and \(S\succeq\delta I\) with
\(\delta>0\). Then
\begin{equation}\label{eq:inversebound}
 \norm{M_{\mathrm{path}}^{-1}}\le\frac n\delta+n^2 .
\end{equation}
\end{lemma}
\begin{proof}
On \(W=\{0\}\), the inverse is the unique map on the zero space and has norm zero, so
let \(W\) be nonzero. We solve \eqref{eq:typed} for a given output \((a,b)\). Put
\[
 a_{<j}=\sum_{\ell<j}a_\ell,\quad b_{\le j}=\sum_{k\le j}b_k,\quad
 S_{\le j}=\sum_{k\le j}L_k,\quad S_{>\ell}=\sum_{k>\ell}L_k,\quad
 S_{(\ell,j]}=\sum_{\ell<k\le j}L_k ,
\]
with an empty sum equal to zero. The equations for \(a\) say that \(z_j=u+a_{<j}\) with
\(u=z_1\), and the first \(n-1\) equations for \(b\) say that
\(v_j=b_{\le j}-\sum_{k\le j}L_kz_k\). With \(v_n=0\) the last one becomes
\(Su=b_{\le n}-\sum_{\ell<n}S_{>\ell}a_\ell\), which determines \(u\). So the solution
exists and is unique, and in grouped input order \((b;a)\) and output order \((z;v)\)
the inverse has blocks
\begin{align*}
 (N_{zb})_{jk}&=S^{-1},&
 (N_{za})_{j\ell}&=\mathbf1_{\ell<j}I-S^{-1}S_{>\ell},\\
 (N_{vb})_{jk}&=\mathbf1_{k\le j}I-S_{\le j}S^{-1},&
 (N_{va})_{j\ell}&=S_{\le j}S^{-1}S_{>\ell}-S_{(\ell,j]}.
\end{align*}
We bound the terms with \(S^{-1}\) and the other terms separately.

The terms with \(S^{-1}\) form the matrix \(CS^{-1}R\), where \(C\) is the column of
\(n\) blocks \(I\) and the blocks \(-S_{\le j}\) with \(j<n\), and \(R\) is the row of
\(n\) blocks \(I\) and the blocks \(-S_{>\ell}\) with \(1\le\ell<n\). Since the inputs are
positive semidefinite with norm at most one, \(S_{\le j}\preceq S\) and
\(S_{\le j}\preceq jI\), so \(S_{\le j}^2\preceq jS_{\le j}\preceq jS\) and
\[
 \norm{CS^{-1/2}}^2
 =\Bigl\lVert nS^{-1}+\sum_{j<n}S^{-1/2}S_{\le j}^2S^{-1/2}\Bigr\rVert
 \le\frac n\delta+\frac{n(n-1)}2 .
\]
In the same way \(S_{>\ell}^2\preceq(n-\ell)S\) gives this bound for
\(\norm{S^{-1/2}R}^2\), so \(\norm{CS^{-1}R}\) is at most \(n/\delta+n(n-1)/2\).

The other terms are \(T'=(\mathbf1_{\ell<j}I)\) in the block \(za\),
\(T''=(\mathbf1_{k\le j}I)\) in the block \(vb\) and
\(-(S_{(\ell,j]})=-T''\operatorname{diag}(L_1,\ldots,L_n)T'\) in the block \(va\). Both
\(T'\) and \(T''\) have \(n(n-1)/2\) blocks \(I\) and no other nonzero blocks, so their
norms are at most \((n(n-1)/2)^{1/2}\). Since \(T'\) and \(T''\) lie in different block rows
and in different block columns, the three terms together have norm at most
\((n(n-1)/2)^{1/2}+n(n-1)/2\). Adding both bounds proves \eqref{eq:inversebound}, because
\(n(n-1)+(n(n-1)/2)^{1/2}\le n^2\).
\end{proof}

\section{A fermionic clock on the full Fock space}\label{sec:clock}

We now realize the path complex by a supercharge with local fermionic terms. The
construction must both reproduce that complex on selected occupations and make every
additional occupation contractible. We therefore establish nilpotency and the
retained complex first, and then construct the complementary homotopies and
combine their norm bounds with the path inverse.

The inputs are positive semidefinite operators $L_1,\ldots,L_n$ on a finite-dimensional
Hilbert space $W$ such that
\begin{equation}\label{eq:clock-input}
 n\geq2,\qquad 0\preceq L_j\preceq I,\qquad
 [L_j,L_k]=0\quad\hbox{if }|j-k|>1.
\end{equation}
When $W$ is a fermionic Fock space, we also require every $L_j$ to
preserve particle number. Lemma~\ref{lem:grouping} supplies such a tuple
with $W=\F_{11N}$. Set
\begin{equation}\label{eq:clock-length}
 m=2n-2,\qquad q=m+1=2n-1.
\end{equation}
The clock has $3m+1$ modes in the order
\begin{equation}\label{eq:clock-order}
 o_0,a_1,b_1,o_1,\ldots,a_m,b_m,o_m,
\end{equation}
where we call $(a_j,b_j)$ the $j$th rail and $o_j$ the $j$th marker.
Each rail has four occupation states $0,A,B,D$, with respective
occupation pairs $(0,0),(1,0),(0,1),(1,1)$, and we call it empty in state $0$,
single in state $A$ or $B$, and double in state $D$. The projectors onto these
states are
\begin{equation}\label{eq:rail-projectors}
 E_j=(1-n_{a_j})(1-n_{b_j}),\quad
 A_j=n_{a_j}(1-n_{b_j}),\quad
 B_j=n_{b_j}(1-n_{a_j}),\quad
 F_j=n_{a_j}n_{b_j},
\end{equation}
so that $E_j$ and $F_j$ belong to the states $0$ and $D$, and we put $p_j=E_j+F_j$. We work
on $\mathcal A=\mathcal F_{\mathrm{clock}}\otimes W$, with the clock modes first in the
fermionic ordering, so that the inputs act as $I\otimes L_j$.

The rail word $B^tA^{m-t}$ encodes the path coordinate $t\in\{0,\ldots,m\}$ by its wall
between the $B$ and $A$ rails, which lies at $t$. With no occupied marker, this wall
represents a domain vector of the two-term complex, and occupying the marker $o_t$ at
that wall represents the corresponding target vector. The span of these states, tensored
with $W$, is the retained path complex (Section~\ref{sec:clock-legal}).

\subsection{Local formula and nilpotency}

\begin{figure}[!htbp]
\centering
\begin{tikzpicture}[
  tag/.style={font=\footnotesize,align=center,anchor=south}]
 \foreach \i/\lab in {0/o_0,1/a_1,2/b_1,3/o_1,4/a_2,5/b_2,6/o_2}{
  \pgfmathtruncatemacro{\r}{mod(\i,3)}
  \ifnum\r=0
   \draw (\i*1.5-4.5-0.13,-0.13) rectangle ++(0.26,0.26);
  \else
   \draw (\i*1.5-4.5,0) circle (0.14);
  \fi
  \node[font=\small] at (\i*1.5-4.5,-0.45) {$\lab$};}
 \draw[decorate,decoration={brace,mirror,amplitude=4pt}]
   (-3.2,-0.75)--(-1.3,-0.75) node[midway,below=4pt,font=\footnotesize] {rail 1};
 \draw[decorate,decoration={brace,mirror,amplitude=4pt}]
   (1.3,-0.75)--(3.2,-0.75) node[midway,below=4pt,font=\footnotesize] {rail 2};
 \node[tag] at (-4.5,0.3) {$P_{\mathrm{cl}}$: rail 1 is $0$ or $D$\\
   $J_\ell$: $AA$, $o_1$ occupied\\ $U$: $AA$, input $L_1$\\
   $T$: rail 1 $B\to A$};
 \node[tag] at (0,0.3) {$E$: $AB$ or $DD$\\ $Z$: $BA$, $o_0$ occupied\\
   $T$: rail 1 $A\to B$\\ or rail 2 $B\to A$};
 \node[tag] at (4.5,0.3) {$P_{\mathrm{cl}}$: rail 2 is $0$ or $D$\\
   $J_r$: $BB$, $o_1$ occupied\\ $V$: $BB$, input $L_2$\\
   $T$: rail 2 $A\to B$};
\end{tikzpicture}
\caption{The clock for $n=2$, which is the single cell of
\eqref{eq:clock-cell-pieces} on the modes $o_0,a_1,b_1,o_1,a_2,b_2,o_2$.
Squares are markers and circles are rail modes. Above each marker stand
the terms that create it, each with a tag. When all rails are single,
the tag gives the rail word, and the occupied marker, for which the term
acts. For $T$ it gives the rail flip, which moves the wall by one step
and requires the marker at the old wall to be empty. The term
$P_{\mathrm{cl}}$ acts only when its rail is empty or double, and $E$
also acts on two double rails.}
\label{fig:clock-cell}
\end{figure}
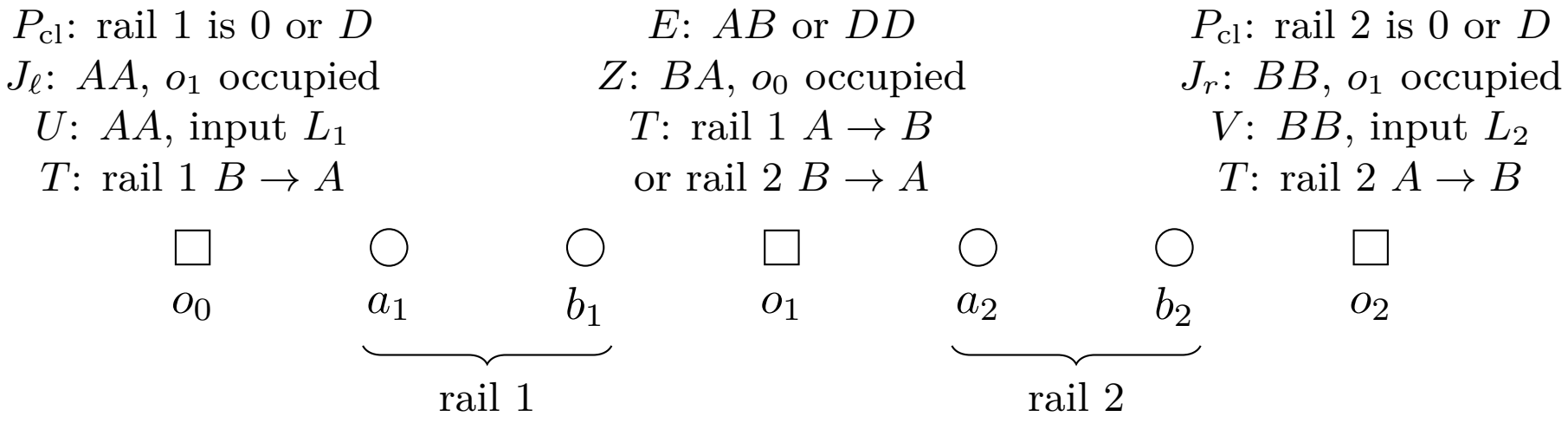

The clock is assembled from translated copies of one cell on modes
$0,\ldots,6$, whose markers are $0,3,6$ and whose two rails are $(1,2)$ and
$(4,5)$. Figure~\ref{fig:clock-cell} draws this cell, which is the whole clock
for $n=2$.

The only parts of the cell that act on the retained path complex are the transport $T$,
which flips one rail and creates a neighboring marker, and the factors $U,V$, which
couple the clock to the input operators. All other terms serve to make the additional
occupations contractible. Of these terms, $P_{\mathrm{cl}}$ and $E$ create markers according
to the rail occupations, $P_{\mathrm{cl}}$ on an empty or double rail and $E$ on two
adjacent rails $AB$ or $DD$. The bridge $\Xi_k$ of \eqref{eq:clock-full-cell} is the term
$E$ for the two rails on either side of the marker $o_{2k+2}$ that cells $k$ and $k+1$
share. The corrections $J_\ell,J_r,Z$ also depend on occupied markers. When the marker next
to the one they create is occupied, they supply diagonal coefficients, the endpoint masses
of Section~\ref{sec:clock-contraction}, which make the interval path matrices there
invertible at odd length. The factors $U,V$ have the same sign as these masses, so that
masses and inputs cannot cancel. In the formulas, the number factors act on the right and
weight the terms by occupation.

\noindent\textit{Rail occupation terms.}
\begin{align}\label{eq:clock-cell-pieces}
 P_{\mathrm{cl}}={}&2c_0^\dagger(1-n_1-n_2+2n_1n_2)
       +2c_6^\dagger(1-n_4-n_5+2n_4n_5),\notag\\
 E={}&c_3^\dagger n_1n_5(1-n_2-n_4),\notag\\
\shortintertext{\textit{Marker-dependent corrections.}}
 J_\ell={}&2c_0^\dagger n_1n_3(n_4-n_2),\qquad
 J_r=2c_6^\dagger n_5n_3(n_2-n_4),\notag\\
 Z={}&\tfrac12c_3^\dagger n_0n_2n_4(1-n_1),\notag\\
\shortintertext{\textit{Rail transports.}}
 T={}&c_2^\dagger c_3^\dagger c_1n_4(1-n_0)
       +c_0^\dagger c_1^\dagger c_2n_4(1-n_3)\notag\\
    &+c_3^\dagger c_4^\dagger c_5n_2(1-n_6)
       +c_5^\dagger c_6^\dagger c_4n_2(1-n_3),\notag\\
\shortintertext{\textit{Input coupling factors.}}
 U={}&c_0^\dagger n_1(1-n_2)n_4,\qquad
 V=c_6^\dagger n_5(1-n_4)n_2.
\end{align}
For $0\leq k\leq n-2$, translate this cell by $6k$, so that cell $k$
contains the rails $2k+1,2k+2$ and the markers $o_{2k},o_{2k+1},o_{2k+2}$.
The exterior guard projectors $\alpha_k,\beta_k$ select neighboring rail
occupations that permit the guarded terms to act.
These guards and the two input assignments are
\begin{align}\label{eq:clock-guards}
 \alpha_k&=\begin{cases}1,&k=0,\\B_{2k},&k>0,\end{cases}
 &\beta_k&=\begin{cases}A_{2k+3},&k<n-2,\\1,&k=n-2,\end{cases}\notag\\
 (L_{\ell,k},L_{r,k})&=
 \begin{cases}(L_1,L_2),&k=0,\\(0,L_{k+2}),&k>0.\end{cases}
\end{align}
The full cell operator and the bridge between two cells are
\begin{align}\label{eq:clock-full-cell}
 \Theta_k={}&P_{\mathrm{cl}}+E+\alpha_kJ_\ell+\beta_kJ_r
       +\alpha_k\beta_k(T+Z)+\alpha_kUL_{\ell,k}+\beta_kVL_{r,k},\notag\\
 \Xi_k={}&c_{6k+6}^\dagger n_{6k+4}n_{6k+8}
                      (1-n_{6k+5}-n_{6k+7}),
\end{align}
where the pieces in $\Theta_k$ are translated by $6k$. The transports and $Z$ carry both
guards, whereas each of $J_\ell$, $J_r$, $U$ and $V$ carries only the guard next to the
marker that it creates. The clock differential is the sum
\begin{equation}\label{eq:Qtau}
 Q=\sum_{k=0}^{n-2}\Theta_k+\sum_{k=0}^{n-3}\Xi_k,
\end{equation}
where the bridge sum is empty for $n=2$. Every term preserves each rail's particle
number and increases the marker number by one, so the full operator has charge $+1$.
\label{sec:clock-nilpotency}

\begin{lemma}[Nilpotency of the clock]\label{lem:clock-square}
For every $n\geq2$ and every tuple satisfying \eqref{eq:clock-input},
the operator in \eqref{eq:Qtau} satisfies $Q^2=0$ on
$\mathcal A$.
\end{lemma}
\begin{proof}[Proof overview]
In $Q^2$, pairs of terms within one cell, one bridge, or two adjacent cells and
their bridge cancel by the finite CAR identities
\[
 \Theta_k^2=\Xi_k^2=0,\qquad
 \{\Theta_k,\Theta_{k+1}\}+\{\Theta_k,\Xi_k\}+\{\Theta_{k+1},\Xi_k\}=0,
\]
which are proved in Appendix~\ref{app:clock-algebra}. They hold with the inner guards
$\beta_k$ and $\alpha_{k+1}$ between cells $k$ and $k+1$ kept as operators. The only
relation between inputs that they need is $[L_1,L_3]=0$, for the cells $0$ and $1$, and
otherwise the input coefficients are treated as noncommuting symbols. Terms from separated cells
anticommute because their odd clock factors have disjoint supports and their data
operators commute by \eqref{eq:clock-input}, and each bridge meets only its two adjacent
cells. The appendix gives the support bounds and input-label assignments that account
for every pair of terms in $Q^2$ for every $n$, including the single-cell case
$n=2$.
\end{proof}

\subsection{The retained two-term complex}\label{sec:clock-legal}

For $0\leq t\leq m$ let $w_t$ be the standard occupation ket
whose rail word is $B^tA^{m-t}$ and whose markers are all empty. These states carry the
domain of the path complex, and its target is carried by the states
\begin{equation}\label{eq:legal-y}
 y_t=c_{o_t}^\dagger w_t
     =(-1)^t|B^tA^{m-t};o_t\text{ occupied}\rangle,
\end{equation}
where the sign follows from the $t$ rail particles preceding marker $o_t$. We call $t$ the
wall position, separating the $B$ and $A$ rails, and $o_t$ its active marker, while other
occupied markers are passive markers. For $n=2$ the states $w_t$ and $y_t$ are the patterns
of Figure~\ref{fig:intro-clock}. Its upper row shows $w_0,w_1,w_2$, with the rail words
$AA$, $BA$ and $BB$, and its lower row shows $y_0,y_1,y_2$. The arrows show the action of
$Q$ on these states, and with the signs of \eqref{eq:legal-y} their labels are exact
(Lemma~\ref{lem:clock-chain}). Let
$\mathcal C= W^{\oplus q}\oplus W^{\oplus q}$ be the space of the path complex, and let
$\inc:\mathcal C\to\mathcal A$ be the isometry sending its two standard copies to
$w_t\otimes W$ and $y_t\otimes W$. Put $\ret=\inc^\dagger$ and $P=\inc\ret$.

To compare the two differentials, we use the domain and target coordinate orders
displayed before \eqref{eq:typed}, now indexed by $t=0,\ldots,m$. Thus
$x_{2j}=z_{j+1}$ and $x_{2j+1}=v_{j+1}$ in the domain, and the target coordinate at
$t$ is entry $t+1$ of the output order $(b_1,a_1,b_2,\ldots,a_{n-1},b_n)$. In these
coordinates $D_{\mathrm{path}}$ vanishes on the second copy
and has the matrix $M_{\mathrm{path}}$ from the first copy to the second, with
\begin{equation}\label{eq:typed-clock-matrix}
 (M_{\mathrm{path}}x)_t=x_{t+1}-x_{t-1}
       +\begin{cases}L_{j+1}x_t,&t=2j,\\0,&t\text{ odd},\end{cases}
 \qquad x_{-1}=x_{m+1}=0.
\end{equation}
The domain and target copies have clock degrees $m$ and $m+1$.

\begin{lemma}[Chain identities]\label{lem:clock-chain}
The identities $Q\inc=\inc D_{\mathrm{path}}$, $\ret Q=D_{\mathrm{path}}\ret$, and
$\ret\inc=I$ hold on their full domains.
\end{lemma}
\begin{proof}
For the first identity we compute $Q$ on $w_t$ and $y_t$. On both, the terms
$P_{\mathrm{cl}},E,\Xi_k$ in the local formula vanish by their rail occupations. On
$w_t$ the terms $J_\ell,J_r,Z$ also vanish, by their marker factors, so only transports
and inputs remain there. The guarded transport terms can act only in a cell containing
the wall, and their nonzero actions, with amplitudes relative to the signed $y$ basis,
are
\begin{center}
\begin{tabular}{c|c|c|r}
Transport&Initial wall&Final wall&Amplitude\\\hline
$c_2^\dagger c_3^\dagger c_1$&$2k$&$2k+1$&$-1$\\
$c_0^\dagger c_1^\dagger c_2$&$2k+1$&$2k$&$+1$\\
$c_3^\dagger c_4^\dagger c_5$&$2k+2$&$2k+1$&$+1$\\
$c_5^\dagger c_6^\dagger c_4$&$2k+1$&$2k+2$&$-1$
\end{tabular}
\end{center}
The input terms create the marker at the unchanged even wall with
coefficient $L_{j+1}$. Thus
\[
 Q(w_t\otimes v)=y_{t-1}\otimes v-y_{t+1}\otimes v
       +\begin{cases}
          y_t\otimes L_{t/2+1}v,&t\text{ even},\\
          0,&t\text{ odd},
        \end{cases}
\]
where the endpoint vectors outside $0,\ldots,m$ are zero.
On $y_t$ a potential transport is killed by the vacancy guard
at its old active marker, the diagonal input attempts to create that
same occupied marker, and the remaining marker corrections vanish by the
$AA$, $BA$, or $BB$ rail pattern at the wall. Hence $Qy_t=0$,
which proves $Q\inc=\inc D_{\mathrm{path}}$.

For the second identity we determine which states can map into $\Ran\inc$. Every term
increases marker number and preserves each rail count, so no state can map into $w_t$,
and a state that maps into $y_t$ must initially have no markers and one particle on
every rail. The rail-diagonal terms require the same rail word as
the target, and on this word their occupation factors eliminate every
contribution except the input term assigned to the target wall, when
present. A transport flips precisely one rail, and
the four rows of the displayed table exhaust the possibilities for
creating a marker at the final wall. The immediate neighboring
rail conditions and the exterior guards then force the initial word to
be the corresponding $w_{t-1}$ or $w_{t+1}$. Thus no vector orthogonal
to $\Ran\inc$ has an incoming component in that image, so
$\ret Q(I-\inc\ret)=0$. The identity $\ret\inc=I$ follows from
orthonormality, and with the first identity it gives
$\ret Q\inc\ret=D_{\mathrm{path}}\ret$. This proves $\ret Q=D_{\mathrm{path}}\ret$.
\end{proof}

\subsection{Contraction of every additional clock occupation}
\label{sec:clock-contraction}

All other occupations must carry no cohomology. By Lemma~\ref{lem:clock-chain}, the
complement $\mathcal J=(I-P)\mathcal A$ of the retained complex is invariant under $Q$.
On $\mathcal J$ we construct a degree-lowering map $h$ with
$Qh+hQ=I$, and we extend this map by zero to the retained complex.

The construction distinguishes occupations by patterns of rails that $Q$ cannot
change. An $AB$ pair consists of rails $j$ and $j+1$ in the states $A$ and $B$, a $DD$
pair consists of two adjacent double rails, and a double rail is isolated if neither
neighboring rail is double. Under $Q$, every rail count is invariant. So are the
indicators $A_jB_{j+1}$, also in the presence of empty or double rails: for odd $j$,
either rail flip that could create or destroy $AB$ violates the required occupation on
the other rail, and for even $j$ it violates the exterior guard $A_{j+1}$ or $B_j$. The
input terms do not change the rails at all. By its factor and its guard, an input term
creates a marker only if the rail to the left of this marker is in state $B$ and the rail to
its right in state $A$, where these rails exist. The
space $\mathcal J$ therefore splits into three classes of occupations, which
Appendix~\ref{app:clock-contractions} contracts one after another.
\begin{enumerate}
\item States with an empty rail, an $AB$ pair or a $DD$ pair. Select the first
empty rail or, if there is none, the first $AB$ pair or, if there is none
either, the first $DD$ pair. On each selected invariant subspace the occupation
terms $P_{\mathrm{cl}},E$ and the bridges $\Xi_k$ make a marker
annihilator obey $\{Q,c_{o_v}\}=\Lambda$, where $\Lambda$ is an invertible
diagonal operator that commutes with $Q$ and $c_{o_v}$ and has
$\|\Lambda^{-1}\|\le1$. No input term creates the marker $o_v$ on this subspace, because
the states of the rails next to it rule this out. The map $\Lambda^{-1}c_{o_v}$
therefore contracts the
subspace with norm at most one (Appendix~\ref{app:clock-obstructions}).
\item Remaining states without double rails. The rail word is $B^tA^{m-t}$, and
the set of passive markers is nonempty, since otherwise the state is retained. The wall
cannot move onto a passive marker, because each transport creates the marker at the new
wall position. The wall positions without a passive marker therefore split into
intervals. On each of them the differential is a tridiagonal path matrix
$\mathcal M_\ell(d_L,d_R)$ with off-diagonal entries $\pm1$, to which the input
$L_{t/2+1}$ is added on the diagonal at every even wall position $t$. Without diagonal
entries this matrix is skew-symmetric,
and at odd length singular. The corrections $J_\ell,J_r,Z$ produce nonnegative diagonal
entries $d_L,d_R$ at its ends, called endpoint masses, for
which $\mathcal M_\ell(d_L,d_R)$ is invertible with
$\|\mathcal M_\ell(d_L,d_R)^{-1}\|\le2\ell$. Since the inputs are positive semidefinite,
they preserve the invertibility, and with them the
norm of the inverse is at most $2\ell+4\ell^2$
(Appendices~\ref{sec:mass-path} and~\ref{sec:monotone-sector}).
\item Remaining states, with isolated double rails. Each double rail has an
anchor marker, which no input term creates. If some double rail is not blocked by its
neighboring occupations,
annihilation at the anchor marker of the first such rail, scaled by $1/2$, gives a
contraction of norm at most $1/2$. If all are blocked, they leave a single interval of
possible walls, which the passive markers divide into intervals with the same path
matrices and the same bound (Appendix~\ref{sec:isolated-sector}).
\end{enumerate}
The orthogonal sum of these contractions, extended by zero to the retained complex, is an
operator $h$ on $\mathcal A$. Its norm is at most $4q^2$, because the intervals have length
$\ell\le m$ and $2m+4m^2\le4q^2$. Each contraction lowers the marker number by one and keeps
the particle number of every rail. If the inputs preserve the particle number in $W$, then so
do the interval matrices and their inverses, and $h$ lowers the total particle number by one.
Together with
Lemmas~\ref{lem:clock-square} and~\ref{lem:clock-chain} this proves the
next theorem. In the terminology of~\cite{Crainic2004}, its identities
make $(\inc,\ret,h)$ a special deformation retract, up to the sign
of $h$.

\begin{theorem}[Full-space deformation retract]\label{thm:clock-sdr}
For the operator \eqref{eq:Qtau} and the maps $\inc,\ret$ of
Section~\ref{sec:clock-legal} there is an operator $h$ on $\mathcal A$ such that
\begin{gather}
 Q^2=0,\quad Q\inc=\inc D_{\mathrm{path}},\quad \ret Q=D_{\mathrm{path}}\ret,
 \quad \ret\inc=I,\notag\\
 Qh+hQ=I-\inc\ret,\quad h^2=0,\quad h\inc=0,\quad \ret h=0,
 \qquad \|h\|\leq4q^2.\label{eq:full-clock-sdr}
\end{gather}
These statements hold uniformly in the dimension of $W$ and for
every tuple of positive semidefinite operators \(L_1,\ldots,L_n\) on \(W\) that
satisfies \eqref{eq:clock-input}.
For number-preserving fermionic inputs, grade $\mathcal A$ by total
particle number and $\mathcal C$ by adding the clock degrees $m$ and $m+1$
of its two copies to the particle number in $W$. Then $\inc$ and $\ret$
preserve degree, $Q$ and $D_{\mathrm{path}}$ raise it by one, and $h$ lowers it
by one.
\end{theorem}

The positivity of the inputs cannot be dropped. For $n=3$ and $L_1=L_2=L_3=-I$, consider
the walls $2,3,4$ with the marker $o_1$ occupied. There the mass $d_L=2$ and the inputs
$L_2$ and $L_3$ add up to zero, and $c_{o_1}^\dagger(w_2-w_3+w_4)$, tensored with any
nonzero vector of $W$, is a zero-energy state in $\mathcal J$, although $L_1+L_2+L_3$ is
invertible.

\subsection{A spectral bound on the entire Fock space}\label{sec:gap}
What remains is the retained path complex, which on NO instances has a contraction of its
own. Let $\inc$, $\ret$, and $h$ be as in
Theorem~\ref{thm:clock-sdr}. When \(S=\sum_jL_j\) satisfies
\(S\succeq\delta I\) with \(\delta>0\), as in a NO source instance with
\(\delta=\gamma/\kappa\) (Lemma~\ref{lem:grouping}),
Lemma~\ref{lem:typed-inverse} supplies the contraction
\[
 h_{\mathcal C}=\begin{pmatrix}0&M_{\mathrm{path}}^{-1}\\0&0\end{pmatrix},\qquad
 D_{\mathrm{path}} h_{\mathcal C}+h_{\mathcal C}D_{\mathrm{path}}=I,\qquad
 h_{\mathcal C}^2=0,
\]
of the retained path complex. Together with $h$ it contracts the entire space.

\begin{lemma}[Orthogonal composition]\label{lem:compose}
Suppose \(S\succeq\delta I\) with \(\delta>0\), and let \(h_{\mathcal C}\) be as
above. The full-space operator \(G=h+\inc h_{\mathcal C}\ret\) satisfies
\[
 QG+GQ=I,\qquad G^2=0,\qquad
 \norm G=\max\{\norm h,\norm{h_{\mathcal C}}\}\le\frac n\delta+4q^2.
\]
\end{lemma}
\begin{proof}
Recall \(P=\inc\ret=\inc\inc^\dagger\). The chain-map identities give
\(PQ=QP\), so \(\Ran\inc\) and \(\ker\ret\) are orthogonal reducing
subspaces for \(Q\), and the side conditions give \(hP=Ph=0\). Direct
composition now yields
\[
 QG+GQ=I-P+\inc(D_{\mathrm{path}} h_{\mathcal C}+h_{\mathcal C}D_{\mathrm{path}})\ret=I,
 \qquad G^2=\inc h_{\mathcal C}^2\ret=0.
\]
On the two orthogonal subspaces, \(G\) acts as \(h_{\mathcal C}\) and \(h\), respectively,
so its norm is the maximum of their norms, which are at most \(n/\delta+n^2\) by
Lemma~\ref{lem:typed-inverse} and at most \(4q^2\) by Theorem~\ref{thm:clock-sdr}.
\end{proof}

A contracting homotopy of bounded norm gives a lower bound on the Laplacian, and the
following lemma makes this relation exact.

\begin{lemma}[Least norm of a contracting homotopy]\label{lem:least-norm}
Let \(D\) be an operator with \(D^2=0\) on a nonzero finite-dimensional
Hilbert space, and let \(\lambda\) be the least eigenvalue of
\(\Delta_D=DD^\dagger+D^\dagger D\). A linear map \(h\) with \(Dh+hD=I\) exists if
and only if \(\lambda>0\), and every such \(h\) satisfies
\(\norm h\ge\lambda^{-1/2}\). If \(\lambda>0\), the map
\(D^\dagger\Delta_D^{-1}\) is such an \(h\), has square zero and has norm
\(\lambda^{-1/2}\), and if \(D\) is a differential on \(\F_M\), it lowers the
particle number by one.
\end{lemma}
\begin{proof}
Since \(D^2=0\), both \(D\) and \(D^\dagger\) commute with \(\Delta_D\). To bound the
norm from below, let \(\Delta_D\psi=\lambda\psi\) with \(\psi\ne0\), and put
\(\omega=D\psi\) if \(D\psi\ne0\) and \(\omega=\psi\) otherwise. Then \(\omega\ne0\),
\(D\omega=0\) and \(\Delta_D\omega=\lambda\omega\), so
\(\norm{D^\dagger\omega}^2=\lambda\norm\omega^2\). If \(Dh+hD=I\), then
\(\omega=Dh\omega\), and hence
\[
 \norm\omega^2=\langle D^\dagger\omega,h\omega\rangle
 \le\lambda^{1/2}\norm h\,\norm\omega^2 ,
\]
so \(\lambda>0\) and \(\norm h\ge\lambda^{-1/2}\). Conversely, if \(\lambda>0\), then
for \(h=D^\dagger\Delta_D^{-1}\) we have
\(Dh+hD=(DD^\dagger+D^\dagger D)\Delta_D^{-1}=I\), \(h^2=(D^\dagger)^2\Delta_D^{-2}=0\)
and \(h^\dagger h=\Delta_D^{-1}DD^\dagger\Delta_D^{-1}\preceq\Delta_D^{-1}
\preceq\lambda^{-1}I\).
\end{proof}

Every \(h\) with \(Dh+hD=I\) satisfies \(DhD=D\), so it is a generalized inverse of \(D\),
and \(D^\dagger\Delta_D^{-1}\) is the Moore--Penrose inverse, which has the least operator
norm among all generalized inverses~\cite[Theorem~4.1]{DokmanicGribonval2017}.

For the clock, Lemmas~\ref{lem:compose} and~\ref{lem:least-norm} show that on NO source
instances the unscaled estimate
\begin{equation}\label{eq:unscaledgap}
 \Delta_Q\succeq\Bigl(\frac n\delta+4q^2\Bigr)^{-2}I
\end{equation}
holds on all of \(\mathcal A\). By \eqref{eq:clock-cell-pieces} to \eqref{eq:Qtau}, \(L_j\) occurs
in one term, whose clock factor acts only on the marker \(o_{2j-2}\) and on rails from
\(2j-3\) to \(2j\), so the terms with \(L_j\) and \(L_k\) share no clock mode if \(|j-k|>1\).
This section and Lemma~\ref{lem:elimination} do not use the origin of the \(L_j\), so they
prove the following statement.

\begin{theorem}[Local supercharges from chains of positive semidefinite
operators]\label{thm:general}
Let \(n\ge2\), and let \(L_1,\ldots,L_n\) be positive semidefinite operators of norm at
most one on
a Fock space that preserve the particle number and satisfy \([L_j,L_k]=0\) whenever
\(|j-k|>1\). The operator \eqref{eq:Qtau} is a supercharge with \(6n-5\) additional
modes. It is a sum of terms, each the product of an operator on at most \(11\) additional
modes that are consecutive in the order \eqref{eq:clock-order} and of either the identity or
one \(L_j\). Each additional mode occurs together with at most two of the \(L_j\), which are
neighbors. The cohomology of this supercharge is isomorphic to two copies of
\(\ker(L_1+\cdots+L_n)\). If
\(L_1+\cdots+L_n\succeq\delta I\) with \(\delta>0\), then its
Laplacian is at least \((n/\delta+4(2n-1)^2)^{-2}\) times the identity.
\end{theorem}

\section{Physical ordering and coefficient scaling}\label{sec:geometry}
The preceding section fixes the cohomology and spectral properties in an order with all
clock modes first, where a data input can lie far from its clock cell. We now interleave
clock and data modes to obtain the diameter bound, then rescale the differential to meet
the coefficient convention. The mode permutation \(U_\pi\) of \eqref{eq:permsign} and
the positive rescaling carry the established identities to the output \(\Dhat\) of \eqref{eq:scaling}.

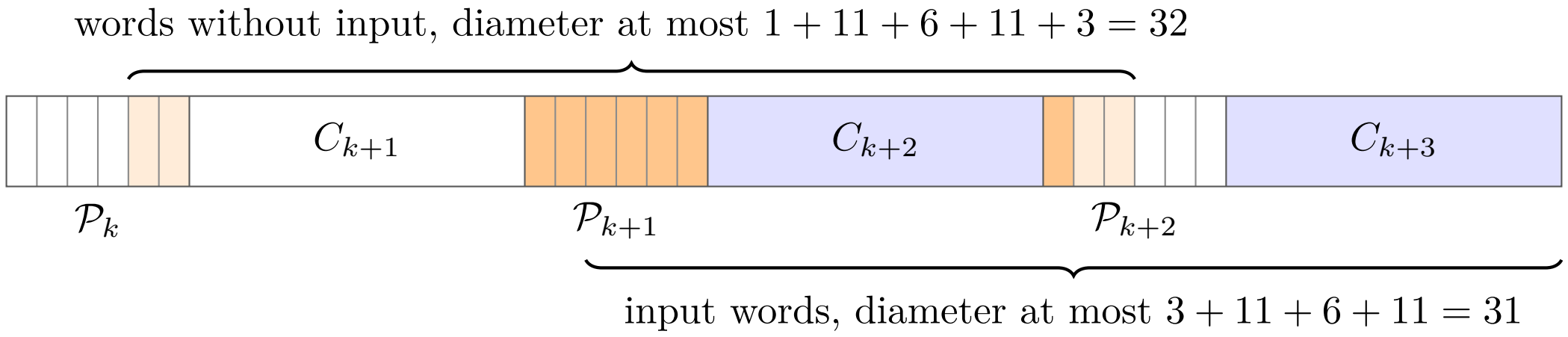
\begin{figure}[!htbp]
\centering
\begin{tikzpicture}[x=0.27cm,y=1cm,
  window/.style={decorate,decoration={brace,amplitude=4pt},thick},
  underneath/.style={decorate,decoration={brace,mirror,amplitude=4pt},thick}]
 \fill[orange!15] (4,0) rectangle (6,0.8) (35,0) rectangle (37,0.8);
 \fill[orange!45] (17,0) rectangle (23,0.8) (34,0) rectangle (35,0.8);
 \fill[blue!12] (23,0) rectangle (34,0.8) (40,0) rectangle (51,0.8);
 \foreach \x in {1,...,5,18,19,...,22,35,36,...,39} \draw[black!45] (\x,0)--(\x,0.8);
 \draw[black!65] (0,0) rectangle (51,0.8);
 \foreach \x in {6,17,23,34,40} \draw[black!65] (\x,0)--(\x,0.8);
 \foreach \x/\name in {3/\mathcal P_k,20/\mathcal P_{k+1},37/\mathcal P_{k+2}}
   \node[font=\small] at (\x,-0.3) {$\name$};
 \foreach \x/\name in {11.5/C_{k+1},28.5/C_{k+2},45.5/C_{k+3}}
   \node[font=\small] at (\x,0.4) {$\name$};
 \draw[window] (4,0.95)--(37,0.95) node[midway,above=5pt,font=\small]
   {words without input, diameter at most $1+11+6+11+3=32$};
 \draw[underneath] (19,-0.65)--(51,-0.65) node[midway,below=5pt,font=\small]
   {input words, diameter at most $3+11+6+11=31$};
\end{tikzpicture}
\caption{The physical order \eqref{eq:physorder} around an interior cell $k$. The displayed
packets $\mathcal P_j$ have six clock modes each, which are drawn separately, and the blocks
$C_j$ have eleven data modes each. Dark orange marks the seven modes of the cell, light orange the
rails of its two exterior guards, and blue the data blocks on which its input $L_{k+2}$ acts.
The braces mark the windows that contain the words of the cell.}
\label{fig:geometry}
\end{figure}

For \(j<n\), let \(\mathcal P_j\) contain the six consecutive clock modes
with indices \(6j-6,\ldots,6j-1\) in the order \eqref{eq:clock-order},
and let \(\mathcal P_n\) contain the last marker \(o_{2n-2}\).
Place the data blocks and clock packets in the single physical order
\begin{equation}\label{eq:physorder}
 C_1,\mathcal P_1,C_2,\mathcal P_2,\ldots,C_n,\mathcal P_n,
\end{equation}
in which each combined packet \(C_j,\mathcal P_j\) occupies at most 17 positions.
Figure~\ref{fig:geometry} shows how a clock cell and its data input fit into this order.
In an interior cell the words without input reach from the left guard to the right guard. An
input word contains no left guard, so it begins only inside the cell, but it can reach the
end of the data block that follows the right guard.
\begin{lemma}[Uniform geometric resources]\label{lem:geometry}
Expand \(Q\) into normal words, writing each input \(L_j\) of
\eqref{eq:Lj} as its list of occurrences from \eqref{eq:rawlist}, and order the
modes by \eqref{eq:physorder}. The result is a list of \(O(N)\) occurrences whose
words have support of at most 10 modes and diameter at most 32.
\end{lemma}
Appendix~\ref{app:geometry-proofs} proves this lemma by following the
words of each cell and bridge through the order \eqref{eq:physorder}.

We now transport the results of Section~\ref{sec:clock} to this order. Let \(\pi\) send
the order used there, with all clock modes before all data modes, to
\eqref{eq:physorder}. The mode permutation is the unitary
\begin{equation}\label{eq:permsign}
 U_\pi\ket{x}=(-1)^{\sum_{u<v,\ \pi(u)>\pi(v)}x_ux_v}
                 \ket{\pi(x)}.
\end{equation}
Reordering occupied creators proves
\(U_\pi c_u^\dagger U_\pi^\dagger=c_{\pi(u)}^\dagger\), and the annihilator identity
follows by taking adjoints. Relabeling the modes in every term of \(Q\) therefore
gives the physical differential \(Q_{\rm phys}=U_\pi QU_\pi^\dagger\) on the
entire Fock space. The permutation preserves total number, and the relabeling introduces
no parity operators into the terms.

Some coefficients of \(Q_{\rm phys}\) exceed one in modulus, but none exceeds four. We
therefore set
\begin{equation}\label{eq:scaling}
 \Dhat=\tfrac14Q_{\rm phys}.
\end{equation}
Multiplying every coefficient of the
expanded list of Lemma~\ref{lem:geometry} by \(\tfrac14\) and putting it in normalized
form gives the output list of \(\Dhat\). The factors \(U\) and \(V\) and the
guards expand into words with coefficients \(\pm1\), and normal ordering a
product of words on disjoint modes only contributes a sign. A word from an
occurrence \(\alpha_eW_e\) of \eqref{eq:rawlist} therefore has coefficient
\(\pm\alpha_e/(4\kappa)\), and a word without input has coefficient \(c/4\) with
\(c\in\{\pm\tfrac12,\pm1,\pm2,\pm4\}\). Since \(\kappa\) is a power of
two, all coefficients have the form
\eqref{eq:coefficient}, with modulus at most one. Moreover
\(\Dhat=\tfrac14U_\pi QU_\pi^\dagger\) is a differential by
Theorem~\ref{thm:clock-sdr}, because by Lemma~\ref{lem:grouping} the inputs \(L_j\)
satisfy \eqref{eq:clock-input} and preserve the particle number, and so does \(U_\pi\).

\begin{theorem}[The output on a line]\label{thm:construction}
The construction of Sections~\ref{sec:source} to~\ref{sec:geometry} maps
every source of Theorem~\ref{thm:source-chain} in polynomial time to the
output list \(\Dhat\) on \(17N-5\) modes. With \(n=N\) and \(m=2n-2\), the
output satisfies
\begin{equation}\label{eq:maincohom}
 H^{m+N}(\Dhat)\simeq H^{m+N+1}(\Dhat)\simeq\ker H_{\mathrm{src}},
\end{equation}
and all other degrees have zero cohomology. For the source of every NO circuit,
with \(\gamma\) as in Theorem~\ref{thm:source-chain} and \(\kappa\) as in
\eqref{eq:Lj},
\begin{equation}\label{eq:maingap}
 \Delta_{\Dhat}\succeq
 \Bigl(\frac{4\kappa n}\gamma+16(2n-1)^2\Bigr)^{-2}I .
\end{equation}
\end{theorem}

\begin{proof}
Transporting \eqref{eq:full-clock-sdr} by \(U_\pi\) and scaling the differential
by \(\tfrac14\) transports the homotopy to \(4U_\pi hU_\pi^\dagger\). Hence
\(\Dhat\) retracts onto \(\tfrac14D_{\mathrm{path}}\), so the two have isomorphic cohomology.
Lemma~\ref{lem:elimination} identifies the cohomology of \(D_{\mathrm{path}}\) with
\(\ker S\oplus\coker S\), where \(\coker S\simeq\ker S\) since \(S\) is
Hermitian, and \(\ker S=\ker\Lsharp\simeq\ker H_{\mathrm{src}}\) by
Proposition~\ref{prop:source-selector}.

For the degrees, the kernel of \(M_{\mathrm{path}}\) lies in the domain copy of the retained
complex and its cokernel in the target copy, whose clock degrees are \(m\) and \(m+1\)
by Theorem~\ref{thm:clock-sdr}. The degree also counts the particles in \(W\). Every
\(L_j\) preserves their number, so \(M_{\mathrm{path}}\) and the coordinate changes of
Lemma~\ref{lem:elimination} preserve it as well, and the identification of
Lemma~\ref{lem:elimination} holds within each sector of fixed particle number in \(W\).
Every vector of \(\ker S\) has particle number \(N\) by
Proposition~\ref{prop:source-selector}. Since the retraction preserves degree and
\(U_\pi\) preserves particle number, this gives \eqref{eq:maincohom}.

On NO source instances, \eqref{eq:scaling} and \eqref{eq:unscaledgap} with
\(\delta=\gamma/\kappa\) give
\[
 \Delta_{\Dhat}=\tfrac1{16}U_\pi\Delta_QU_\pi^\dagger
 \succeq\tfrac1{16}\Bigl(\frac{\kappa n}\gamma+4q^2\Bigr)^{-2}I.
\]
The output has \(11N\) data modes and \(3m+1=6N-5\) clock modes, and its list is
computed in polynomial time.
\end{proof}

In Appendix~\ref{app:source-chain} the number of wires times the number of sweeps is
\((N-1)/2\), so the quantity \(L_h\) there is \(O(N^2)\), and the formula for
\(G_{\mathrm{gap}}\) gives \(\gamma^{-1}=O(N^6)\). Since \(n=N\) and \(\kappa\) is
bounded by an absolute constant, the bound \eqref{eq:maingap} is \(\Omega(N^{-14})\).

\begin{remark}[Size and locality of the output]\label{rem:output}
The coefficients of all outputs lie in one fixed finite set. Indeed,
the exponents and integer coordinates of the source entries and the scale
\(\kappa\) are bounded by absolute constants (Theorem~\ref{thm:source-chain}(ii)
and Lemma~\ref{lem:grouping}), so the numbers \(\alpha_e/(4\kappa)\) take finitely many
values for all sources together, and so do the numbers \(c/4\). The hard instances
therefore need neither the binary
encoding of \(t\) nor coefficients that decrease with the length of the chain.

The Laplacian of the output is itself geometrically local. Every word \(\mbword_e\) of
\(\Dhat\) has charge one and is therefore odd, so \(\{\mbword_e,\mbword_f^\dagger\}=0\)
unless the supports of \(\mbword_e\) and \(\mbword_f\) meet. Hence \(\Delta_{\Dhat}\) is a
sum of terms on at most \(19\) modes, each within \(64\) consecutive modes. Indeed, by
Lemma~\ref{lem:geometry} two words whose supports meet lie within \(65\) consecutive modes,
and they need all \(65\) only if both have diameter \(32\) and the last mode of one is the
first mode of the other. By the proof of Lemma~\ref{lem:geometry}, only a word without input
of a cell \(k\) with \(1\le k\le n-3\) can have diameter \(32\), and then its first and last
modes are the clock positions \(6k-2\) and \(6k+8\). Since \(6k+8\ne6k'-2\) for all integers
\(k\) and \(k'\), the last mode of such a word is never the first mode of another one. If we
take as sites the \(n\) combined packets \(C_j,\mathcal P_j\) of \eqref{eq:physorder}, each
of at most 17 modes, then by the proof of Lemma~\ref{lem:geometry} every word lies within
three consecutive sites, so every term of \(\Delta_{\Dhat}\) lies within five. Since these
terms are even, the Jordan--Wigner transformation in the physical order of the modes
preserves this locality. Cade and Crichigno define the locality \(k\) of a Hamiltonian by
the number of modes on which a term acts~\cite[Sections~2.3 and~3.1]{Cade2024}, while their
proof of hardness counts sites of two modes~\cite[Section~3.2]{Cade2024}. A term on at most
\(19\) modes meets at most \(19\) sites however the modes are grouped, so \(\Delta_{\Dhat}\)
is \(k\)-local for every \(k\ge19\) in either counting.
\end{remark}

\section{Positive thresholds and contracting homotopies}
\label{sec:positive}

The problems considered so far ask for a state of energy exactly zero. This section records
what the equality of \(\QMAone\) and \(\mathrm{QMA}\) gives for them and replaces zero
energy by a small positive energy. The problems then stay hard even when all cohomology
vanishes. Deciding whether a contracting homotopy of a special form has the least norm or
can be improved by a given factor is again \(\QMAone\)-complete
(Proposition~\ref{prop:optimal}).

\begin{corollary}[Completeness for \(\mathrm{QMA}\)]\label{cor:qma}
Over the gate set \(\mathcal G\), \(\QMAone=\mathrm{QMA}\). The problems that
Theorems~\ref{thm:main} and~\ref{thm:five-modes} prove \(\QMAone\)-complete over
\(\mathcal G\) are therefore \(\mathrm{QMA}\)-complete.
\end{corollary}
\begin{proof}
Grewal and Rudolph prove \(\QMAone=\mathrm{QMA}\) for every gate set that
implements \(\mbgX\), \(\mathrm{CX}\), \(\mathrm{CCX}\) and
\(\mbgH\otimes\mbgH\) exactly, with ancillas that start and end in
\(\ket0\)~\cite[Theorem~1.1 and Corollary~1.2]{GrewalRudolph2026}. The gate set
\(\mathcal G\) does so without ancillas, since \(\mbgX=\mbgH\mbgT^4\mbgH\) and
the Toffoli gate \(\mathrm{CCX}\) has an exact circuit over \(\mathcal G\)
(Appendix~\ref{sec:hermitian-verifier}). Liu and Vidick prove
\(\QMAone=\mathrm{QMA}\) for the gate set
\(\{\mbgH,\mbgX,\mathrm{CCX},\mathrm S\}\) with
\(\mathrm S=\operatorname{diag}(1,i)=\mbgT^2\)~\cite[Theorem~1.3]{LiuVidick2026},
which gives the same conclusion.
\end{proof}

Hardness for \(\mathrm{QMA}\) can therefore start from the hard instances constructed
above, also for positive thresholds.

\begin{definition}[Positive-threshold problems]\label{def:positive}
Fix \(p,g,k,\rho\) as in Definition~\ref{def:problem}. The
positive-threshold problem has the inputs and the promise \(D^2=0\) of
Definition~\ref{def:problem}. With \(\lambda\) the least eigenvalue of
\(\Delta_D\) on \(\F_M\), its conditions are
\[
 \textup{YES:}\quad\lambda\le\tfrac18\,g(M)^{-2},\qquad\qquad
 \textup{NO:}\quad\lambda\ge g(M)^{-2}.
\]
The positive-threshold problem at a specified degree has the inputs and the
promise of Definition~\ref{def:prescribed} and the same two conditions, with
\(\lambda\) the least eigenvalue of \(\Delta_D\) on \(\F_M^\ell\). The
problems without the diameter bound and the factor-count-\(f\) restrictions
are defined as in Definition~\ref{def:problem}.
\end{definition}

These problems contain the zero-energy problems, since the NO conditions are those of
Definitions~\ref{def:problem} and~\ref{def:prescribed} and an instance with a zero mode
satisfies the YES condition. On the entire Fock space and without geometric locality,
\(\mathrm{QMA}\)-completeness with two positive thresholds is Theorem~1 of
Ref.~\cite{Cade2024}, up to the input format and the ratio of the thresholds, and the
supercharges of its hard instances consist of charge-one words on at most five modes.

\begin{proposition}[Completeness with a positive threshold]
\label{prop:positive}
For every integer \(k\) and all nondecreasing integer polynomials \(p,g\ge1\),
both problems of Definition~\ref{def:positive} without the diameter bound belong
to \(\mathrm{QMA}\). There are such polynomials for which both problems with
\(k=10\) and \(\rho=32\) are \(\mathrm{QMA}\)-complete, and there are such
polynomials for which both problems with \(k=5\) and without the diameter bound
are \(\mathrm{QMA}\)-complete. All of them stay \(\mathrm{QMA}\)-hard on inputs
with \(H^\bullet(D)=0\) for which no linear combination of
\(c_1,\ldots,c_M\) is a contracting homotopy.
\end{proposition}
Appendix~\ref{app:positive-proofs} proves this proposition. The inputs for the last
assertion are constructed like the hard instances of
Theorems~\ref{thm:main} and~\ref{thm:five-modes}, with \(\Lsharp+\mu_0I\) for a
small scale \(\mu_0>0\) in place of the selector \(\Lsharp\). They show that the hardness
does not depend on a mode that is not coupled to the others, as in
Remark~\ref{rem:end-mode} below. Without geometric
locality, hardness on inputs with zero cohomology is implicit in the proof of
Theorem~2 of Ref.~\cite{Cade2024}, since the operator \(B\) of eq.~(3.13) there
can be taken positive semidefinite, and a small positive multiple of the identity
can be added to it.

\begin{remark}[A contracting homotopy on one mode]\label{rem:end-mode}
One additional mode makes every complex contractible and shifts its Laplacian by a
constant. Let \(D_0\) be a differential on \(\F_{M-1}\), let the same words define
\(D_0\) on \(\F_M\), and let \(\mu>0\). Since \(D_0\) and \(D_0^\dagger\) are odd, they
anticommute with \(c_M\) and \(c_M^\dagger\), so
\begin{equation}\label{eq:end-mode}
 D=D_0+\mu c_M^\dagger\quad\text{on }\F_M
\end{equation}
is a differential with \(\Delta_D=\Delta_{D_0}+\mu^2I\) and
\(D(c_M/\mu)+(c_M/\mu)D=I\). In particular \(c_M/\mu\) is a contracting
homotopy. The spectrum of \(\Delta_{D_0}\) is not affected by the new mode, because the
states of \(\F_M\) with mode \(M\) empty, and those with mode
\(M\) occupied, form copies of \(\F_{M-1}\) on which \(\Delta_{D_0}\) acts as on
\(\F_{M-1}\).

\emph{Positive thresholds.} Let \(D_0\) be a hard instance of
Theorem~\ref{thm:main} or of Theorem~\ref{thm:five-modes}, let \(g\) be the
polynomial of the respective proof or a larger one, and put
\(\mu=2^{-\lceil\log_2(4g(M))\rceil}\). On a YES
instance \(D_0\) has a zero mode with \(\ell\) particles, so the least eigenvalue
of \(\Delta_D\), both on \(\F_M\) and on \(\F_M^\ell\), is
\(\mu^2\le\tfrac1{16}g(M)^{-2}\). On a NO instance
\(\Delta_{D_0}\succeq g(M-1)^{-2}I\) on all of \(\F_{M-1}\), so this eigenvalue is at
least \(g(M-1)^{-2}\ge g(M)^{-2}\). By Corollary~\ref{cor:qma}, the problems of
Proposition~\ref{prop:positive} therefore stay \(\mathrm{QMA}\)-hard on inputs of
the form \eqref{eq:end-mode} with this scale, for every sufficiently large \(p\).
Since \(g\) may also be enlarged in the proof of Proposition~\ref{prop:positive},
one pair \(p,g\) serves both statements.

\emph{Isomorphic complexes.} All inputs of the form \eqref{eq:end-mode} with the same
\(M\) and \(\mu\) are isomorphic as complexes, so the hardness lies in the inner
product. Indeed, \(B=D_0c_M/\mu\) preserves the particle number and satisfies
\(B^2=0\) and \((I+B)\,\mu c_M^\dagger\,(I-B)=D\).
\end{remark}

The same inputs show that it is hard to decide whether a given contracting homotopy has
the least norm.

\begin{definition}[Optimality of the homotopy on one mode]\label{def:optimal}
Fix \(p,g,k,\rho\) as in Definition~\ref{def:problem} and a nondecreasing integer
polynomial \(R\ge2\), and put \(\nu=2^{-\lceil\log_2(R(M)g(M))\rceil}\). An input is an
input of Definition~\ref{def:problem} on \(M\ge2\) modes whose last occurrence is
\(\nu c_M^\dagger\) and whose other occurrences do not involve mode \(M\), so that
\(D=D_0+\nu c_M^\dagger\), and it is promised that \(D^2=0\). The YES condition is that
\(c_M/\nu\) has the least norm among the contracting homotopies of \(D\), and the NO
condition is that some contracting homotopy of \(D\) has norm at most
\(\norm{c_M/\nu}/R(M)\).
\end{definition}

\begin{proposition}[Optimality of the homotopy on one mode]\label{prop:optimal}
For every nondecreasing integer polynomial \(R\ge2\) there are nondecreasing integer
polynomials \(p,g\ge1\) for which the problem of Definition~\ref{def:optimal} is
\(\QMAone\)-complete over \(\mathcal G\), with \(k=10\) and \(\rho=32\), and also with
\(k=5\) and without the diameter bound.
\end{proposition}
\begin{proof}
Let \(E\) be the least eigenvalue of \(\Delta_{D_0}\) on \(\F_{M-1}\). As in
Remark~\ref{rem:end-mode}, \(\Delta_D=\Delta_{D_0}+\nu^2I\) and \(c_M/\nu\) is a
contracting homotopy of \(D\). By Lemma~\ref{lem:least-norm} the least norm of a
contracting homotopy of \(D\) is \((\nu^2+E)^{-1/2}\), so \(c_M/\nu\) has the least norm
exactly when \(E=0\), that is, when \(D_0\) has a zero mode. The NO condition says that
\(E\ge(R(M)^2-1)\nu^2\). Since \(\nu\) lies between \(1/(2R(M)g(M))\) and
\(1/(R(M)g(M))\) and \(R\ge2\), this bound lies between \(\tfrac3{16}g(M)^{-2}\) and
\(g(M)^{-2}\). So the map \(D\mapsto D_0\), with \(D_0\) read as a datum on \(M-1\) modes, whose
encoded length is at most that of \(D\), reduces the problem to the total-cohomology
problem with the polynomials \(p(x+1)\) and \(4g(x+1)\), which gives membership by
Theorem~\ref{thm:containment}. Conversely, let \(D_0\) be a hard instance of
Theorem~\ref{thm:main} or of Theorem~\ref{thm:five-modes} on \(M-1\) modes, with its
polynomial \(g\) or a larger one, and let \(p\) be large enough that \(D_0+\nu c_M^\dagger\)
is an input. It is a YES instance of Definition~\ref{def:optimal} when \(D_0\) has a zero
mode, and a NO instance when \(E\ge g(M-1)^{-2}\ge g(M)^{-2}\). The word \(c_M^\dagger\)
acts on one mode at the end of the line, so the locality bounds are preserved.
\end{proof}

\section{Words on two and on three modes}\label{sec:cubic}
We now ask how small the words can be. For words on at most two modes and of constant
diameter, nilpotency forces a decomposition that yields every Betti number in polynomial time
and the least eigenvalue of the Laplacian to within \(2^{-q}\) in time polynomial in \(q\) and
the encoded length (Section~\ref{sec:two-modes}). For words on three modes, the problems at a
specified degree are again \(\QMAone\)-complete (Section~\ref{sec:cubic-hard}), already for
cubic operators, by which we mean operators whose words have factor count at most three.

\subsection{Words on two modes}\label{sec:two-modes}

A normal word of charge one on at most two modes has at most two creation operators and
hence at most one annihilation operator, so up to sign it is \(c_x^\dagger\) or
\(c_x^\dagger n_y\) with \(x\ne y\). A charge-one operator \(D\) on \(\F_M\) whose words act
on at most two modes therefore has the unique form
\begin{equation}\label{eq:cubic-form}
 D=\sum_{x=1}^Mc_x^\dagger T_x,\qquad T_x=a_x+\sum_{y\ne x}w_{xy}n_y .
\end{equation}
For an exact list datum, each of the coefficients \(a_x\) and \(w_{xy}\) is a signed sum of
the coefficients of the occurrences of one word, and Appendix~\ref{sec:sparse-zero} tests
such sums for zero without expanding their denominators.

\begin{theorem}[Words on two modes]\label{thm:cubic}
Let \(D\) have the form \eqref{eq:cubic-form} with arbitrary complex coefficients. Then
\(D^2=0\) if and only if
\begin{equation}\label{eq:cubic-nil}
 w_{xx'}a_{x'}=w_{x'x}a_x,\qquad w_{xx'}w_{x'y}=w_{x'x}w_{xy}
\end{equation}
for all \(x\ne x'\) and all \(y\ne x,x'\). For every constant \(\rho\) there is an algorithm
that computes all Betti numbers \(\dim H^r(D)\) for the exact list data of
Definition~\ref{def:datum} with \(D^2=0\) whose words act on at most two modes and have
diameter at most \(\rho\), in time polynomial in the encoded length of the datum. In
particular, for these inputs it can be decided in polynomial time whether
\(H^\bullet(D)\ne0\) and whether \(H^\ell(D)\ne0\) for a given \(\ell\), without any promise on
the least eigenvalue of \(\Delta_D\). So the problems of Definitions~\ref{def:problem}
and~\ref{def:prescribed} with \(k=2\) are in \(\mathrm P\) for all \(p\), \(g\) and \(\rho\).
\end{theorem}
Appendix~\ref{app:cubic-proof} proves Theorem~\ref{thm:cubic}.

\begin{remark}[The least eigenvalue]\label{rem:cubic-least}
For the data of Theorem~\ref{thm:cubic} the least eigenvalue of \(\Delta_D\) on
\(\F_M\), and on \(\F_M^\ell\) for every \(\ell\), can be computed to within \(2^{-q}\)
in time polynomial in \(q\) and the encoded length (Appendix~\ref{app:cubic-least}). For
such inputs the problems of Definition~\ref{def:positive} are therefore in \(\mathrm P\),
and so is the problem of Definition~\ref{def:optimal}, since it asks whether \(D_0\) has a
zero mode.
\end{remark}

\begin{remark}[Two modes without geometric locality]\label{rem:two-nonlocal}
The bound on the diameter cannot be dropped, unless \(\mathrm P=\mathrm{NP}\). Let
\(\varphi\) be a Boolean formula that is a conjunction of clauses with three literals each.
Take one mode for every variable and three modes \(t_j,t_j',x_j\) for the \(j\)th clause, and
put
\[
 D=\sum_jc_{x_j}^\dagger\bigl(l_{j1}+l_{j2}+l_{j3}-1-n_{t_j}-n_{t_j'}\bigr),
\]
where a literal \(l_{ji}\) stands for \(n_y\) or \(1-n_y\) with \(y\) the mode of its
variable. We multiply out the literals and list every resulting summand as one occurrence. The
coefficients are then \(\pm1\), and a word can occur several times, as
Definition~\ref{def:datum} allows. This operator has the form \eqref{eq:cubic-form}, and
\(D^2=0\) because the modes
\(x_j\) occur in no \(T_x\). Its Laplacian is
\(\sum_j(l_{j1}+l_{j2}+l_{j3}-1-n_{t_j}-n_{t_j'})^2\). For an assignment that satisfies
\(\varphi\), between one and three literals of each clause are true, and suitable occupations
of the modes \(t_j,t_j'\) give energy zero. If \(\varphi\) is not satisfiable, every state has
energy at least \(1\). So the total-cohomology problem with \(k=2\) and without the diameter
bound is \(\mathrm{NP}\)-hard for every \(g\) and every sufficiently large \(p\). The same
holds at a specified degree. To see this, let \(\ell\) be the number of the modes for the
variables and the \(t_j,t_j'\), and add \(\ell\) further modes on which no word acts, so that
every zero-energy state above can be completed to one with \(\ell\) particles.
\end{remark}

If all \(a_x\) vanish, the criterion \eqref{eq:cubic-nil} is the Jacobi identity of the
bracket \([e_x,e_y]=w_{yx}e_x-w_{xy}e_y\), by the identification of
Section~\ref{sec:cubic-hard}. Carriazo, Fern\'andez, and N\'u\~nez study Lie algebras with
such a bracket by means of the digraph on the basis vectors that has an edge from \(e_y\) to
\(e_x\) whenever \(e_x\) occurs in \([e_x,e_y]\). They determine the digraphs without
triangles that occur~\cite[Theorem~3.2]{CarriazoFernandezNunez2004}. For digraphs with
triangles they state conditions that allow at most three vertices pairwise joined by edges
in both directions~\cite[Theorem~3.6]{CarriazoFernandezNunez2004}. Larger sets of such
vertices also occur, for example when \([e_x,e_y]=e_x-e_y\) for all \(x\ne y\).
Appendix~\ref{sec:cubic-components} gives the decomposition in general, in the form that the
computation of the cohomology needs.

\subsection{Three factors at a specified degree}\label{sec:cubic-hard}
With words on three modes the problems at a specified degree become hard. To show
this, we use the relation of cubic
differentials to Lie algebras in general. Every cubic charge-one operator has the form
\begin{equation}\label{eq:ce-form}
 D=\sum_wa_wc_w^\dagger-\sum_{u<v}\sum_wf^w_{uv}\,c_u^\dagger c_v^\dagger c_w .
\end{equation}
Let \(\mathfrak g\) be the vector space with basis \(e_1,\ldots,e_M\), put
\([e_u,e_v]=\sum_wf^w_{uv}e_w\) for \(u<v\), and let \(\alpha=\sum_wa_we^w\).
If we identify \(\F_M\) with \(\Lambda\mathfrak g^*\), with \(c_u^\dagger\) acting as
multiplication by the dual basis vector \(e^u\), then \(D\) is the
Chevalley--Eilenberg differential of this bracket twisted by \(\alpha\). It
satisfies \(D^2=0\) exactly when the bracket obeys the Jacobi identity and
\(\alpha\) vanishes on \([\mathfrak g,\mathfrak g]\), and then \(H^r(D)\) is
the cohomology of the Lie algebra \(\mathfrak g\) in degree \(r\) with
coefficients in the one-dimensional module defined by \(\alpha\).

We encode a sum of projectors on a chain in such an algebra. Let registers
\(B_1,\ldots,B_N\) with \(N\ge2\) and Hermitian projectors \(P_1,\ldots,P_m\) be given,
each acting on two adjacent registers, and put \(H=\sum_aP_a\). For a projector \(P_a\)
on \(B_j\otimes B_{j+1}\) and each basis vector \(\varepsilon_k\) of this space with
\(P_a\varepsilon_k\ne0\), let \(u_{a,k}=P_a\varepsilon_k\), so that
\(\sum_ku_{a,k}u_{a,k}^\dagger=P_a\). The modes are \(h_j\) for each register,
\(y_{j,s}\) for each basis vector of \(B_j\), and \(z_{a,k}\) for each vector
\(u_{a,k}\). They are ordered in blocks, where block \(j\) consists, in this order, of
\(h_j\), the modes \(y_{j,s}\) and the modes \(z_{a,k}\) of the projectors on
\(B_j\otimes B_{j+1}\). With basis vectors named after their modes, the nonzero brackets
of basis vectors are
\begin{equation}\label{eq:agr-bracket}
 [y_{j,s},y_{j+1,t}]=\sum_{a,k}u_{a,k}(s,t)\,z_{a,k},\qquad
 [h_j,y_{j,s}]=y_{j,s},\qquad
 [h_j,z_{a,k}]=[h_{j+1},z_{a,k}]=z_{a,k},
\end{equation}
where \(a\) runs over the projectors on \(B_j\otimes B_{j+1}\). The first bracket is the
algebra of Aldi, Gharibian and Rudolph~\cite[Theorem~31]{AldiGharibianRudolph2026}, with
the vectors \(u_{a,k}\) as clauses and without its cliques, and the \(h_j\) act on it as
diagonal derivations, as in Refs.~\cite{GrantcharovGrantcharovIliev2017,AldiEtAl2025}.
Let \(D_H\) be the operator \eqref{eq:ce-form} of this bracket with
\(\alpha=\sum_jh_j^*\), where \(h_j^*\) is the dual basis vector of \(h_j\). This twist
selects the states with one unit of weight on each register, and those with \(2N\)
particles correspond to the product basis of the registers.

\begin{theorem}[Three factors at a specified degree]\label{thm:cubic-hard}
The operator \(D_H\) is a cubic differential. Its cohomology at the particle
number \(2N\) is isomorphic to \(\ker H\), and the spectrum of
\(\Delta_{D_H}\) on \(\F_M^{2N}\) consists of the spectrum of \(H\) and of
eigenvalues that are at least one. There are nondecreasing integer
polynomials \(p,g\ge1\) and a constant \(\rho\) for which the
factor-count-\(3\) restrictions, with \(k=3\), of the problem of
Definition~\ref{def:prescribed} and of the constrained problem of
Definition~\ref{def:constrained-degree} in either variant are
\(\QMAone\)-complete over \(\mathcal G\), and the positive-threshold problem at
a specified degree of Definition~\ref{def:positive} with the same
restrictions is \(\mathrm{QMA}\)-complete.
\end{theorem}
Appendix~\ref{app:cubic-hard} proves Theorem~\ref{thm:cubic-hard}, with the
chain source of Theorem~\ref{thm:source-chain} as input. The theorem concerns a specified
degree, because at smaller particle numbers the cohomology of \(D_H\) need not vanish
in a NO instance, for example with the projectors \(I\) and \(\ket{01}\bra{01}\)
on two qubit registers.

Aldi, Gharibian, and Rudolph leave open the complexity of the full cohomology of two-step
nilpotent Lie algebras with trivial coefficients. The algebra used here, by contrast, contains the
derivations \(h_j\) in addition to a two-step nilpotent ideal, and its coefficients are
twisted by \(\alpha\). The derivations \(h_j\) cannot be omitted from the construction. If the
Lie algebra of a cubic differential \(D\) is nilpotent, then by theorems of Dixmier the
cohomology of \(D\), which is that
of the algebra with coefficients in the one-dimensional module defined by \(\alpha\), vanishes
in every degree when \(\alpha\ne0\) and is nonzero in every degree from \(0\) to \(M\) when
\(\alpha=0\)~\cite[Theorems~1 and~2]{Dixmier1955}.
On inputs with a nilpotent algebra the zero test of Appendix~\ref{sec:sparse-zero}, applied to
the coefficients of \(\alpha\), therefore decides the problems of
Definitions~\ref{def:problem} and~\ref{def:prescribed} in polynomial time, and for the question
of Aldi, Gharibian, and Rudolph any hardness can lie only in computing the Betti numbers, not
in deciding whether they vanish.

\Needspace{8\baselineskip}

\section{Consequences for supersymmetric chains}\label{sec:consequences}
The hardness results bear on three questions about supersymmetric lattice models. How
many supersymmetric ground states are there, can broken supersymmetry be certified
efficiently, and do supersymmetric ground states have efficient classical descriptions?

For the first question, Crichigno proved that computing the Witten index of a local
supercharge on a subspace selected by occupation constraints is \(\#\mathrm
P\)-complete~\cite[arXiv v2, Theorem~1]{Crichigno2020}, and Cade and Crichigno proved that
computing a Betti number of such a supercharge is \(\#\mathrm
P\)-hard~\cite[Theorem~5]{Cade2024}. On a line and without constraints, we reduce from
counting the satisfying assignments of a Boolean formula, for which we use the description
of the kernel of the source on YES circuits in Theorem~\ref{thm:source-chain}(iii).

\begin{corollary}[Counting supersymmetric ground states]\label{cor:counting}
For exact list data with \(D^2=0\) whose words act on at most \(10\) modes and have
diameter at most \(32\), computing \(\dim H^\ell(D)\) for a given \(\ell\) and computing
\(\dim H^\bullet(D)\) are \(\#\mathrm P\)-hard under polynomial-time Turing reductions.
So is computing \(\dim H^\ell(D)\) for a given \(\ell\) for exact list data with
\(D^2=0\) whose words have factor count at most three and diameter at most the constant
\(\rho\) of Theorem~\ref{thm:cubic-hard}. For exact list data with \(D^2=0\) whose words
act on at most two modes and have diameter at most a fixed constant, all Betti numbers can be
computed in polynomial time.
\end{corollary}
\begin{proof}
The last assertion is Theorem~\ref{thm:cubic}. For the others, let \(\varphi\) be a Boolean
formula in the variables \(x_1,\ldots,x_v\), and let \(\#\varphi\) be the number of its
satisfying assignments. With a new variable \(y\), the formula \(\varphi'=\varphi\vee y\) is
satisfiable and has \(\#\varphi'=\#\varphi+2^v\) satisfying assignments. A formula is
evaluated on the witness by a circuit of \(\mbgX\), \(\mathrm{CNOT}\) and Toffoli gates with
ancillas in \(\ket0\), and these gates have exact circuits over \(\mathcal G\)
(Appendix~\ref{sec:hermitian-verifier}). Accepting when the result is one gives a verifier
that with certainty accepts every satisfying assignment and rejects every other one, so the
satisfiability problem lies in \(\QMAone\) over \(\mathcal G\). For \(\varphi'\) this is a
YES circuit, and it accepts a witness \(\psi\) with probability
\(\sum_{x,y}\varphi'(x,y)\abs{\langle x,y|\psi\rangle}^2\). So the witnesses accepted with
probability one form the span of the basis states of the satisfying assignments, which has
dimension \(\#\varphi'\), and Theorem~\ref{thm:source-chain}(iii) gives \(\dim\ker
H_{\mathrm{src}}=\#\varphi'\) for the source of this circuit. From this source,
Theorem~\ref{thm:construction} computes in polynomial time an exact list datum \(\Dhat\)
within the locality bounds of Theorem~\ref{thm:main}, with \(\dim H^{m+N}(\Dhat)=\dim\ker
H_{\mathrm{src}}\) and \(\dim H^\bullet(\Dhat)=2\dim\ker H_{\mathrm{src}}\) by
\eqref{eq:maincohom}, where \(m=2N-2\). The operator \(D_H\) built from the same source in
the proof of Theorem~\ref{thm:cubic-hard} has \(\dim H^{2N}(D_H)=\dim\ker
H_{\mathrm{src}}\). So \(\#\varphi\) equals \(\dim H^{m+N}(\Dhat)-2^v\), \(\dim
H^\bullet(\Dhat)/2-2^v\) and \(\dim H^{2N}(D_H)-2^v\). Thus counting the satisfying
assignments of a Boolean formula, which is \(\#\mathrm{P}\)-complete, reduces to each of
these problems by a polynomial-time reduction that makes one oracle call and applies an
affine map to its answer. This proves the first two assertions.
\end{proof}

The second question concerns certificates. For the extended Nicolai model with a positive
parameter on a finite periodic chain, Sannomiya, Katsura, and Nakayama give an operator on
five consecutive modes whose anticommutator with the supercharge equals this parameter,
and they conclude that there is no zero-energy
state~\cite[eqs.~(14) and~(15)]{SannomiyaKatsuraNakayama2016}. Their supercharge lowers
the particle number, so the adjoint of this operator, divided by the parameter, is a
contracting homotopy of the adjoint of their supercharge. Such a certificate has few
words and is checked efficiently. Unless \(\mathrm{NP}=\mathrm{coNP}\), such certificates
do not exist in general.

\begin{corollary}[Certificates of broken supersymmetry]\label{cor:certificate}
Let \(p,g\) be polynomials for which Theorem~\ref{thm:main} holds, and suppose that there is
a polynomial \(r\) such that every NO instance \(D\) of the problem of
Definition~\ref{def:problem} with \(k=10\) and \(\rho=32\) has a contracting homotopy that
is a linear combination of at most \(r(M)\) normal words, with coefficients in
\(\mathbb Z[1/2,\sqrt2,i]\) whose normalized forms have encoding length at most \(r(M)\).
Then
\(\mathrm{NP}=\mathrm{coNP}\).
\end{corollary}
\begin{proof}
For a linear combination \(h\) of this kind, the identity \(Dh+hD=I\) is checked in
polynomial time as in Remark~\ref{rem:check-nilpotency}. The product of a word of \(D\),
which acts on at most \(10\) modes, and a word of \(h\), in either order, is a signed sum of
at most \(2^{10}\) normal words, and the zero test of Appendix~\ref{sec:sparse-zero} does
not use the bound \(|\alpha|\le1\), which the coefficients of \(h\) need not satisfy. On a
YES instance no linear map \(h\) satisfies \(Dh+hD=I\), by Lemma~\ref{lem:least-norm}. Under
the assumption, the NO instances therefore have certificates that are checked in polynomial
time, and the YES instances have none. Every promise problem in \(\QMAone\) over \(\mathcal
G\) reduces to this problem by Theorem~\ref{thm:main}, so its NO instances would have such
certificates as well. For the satisfiability problem, which lies in \(\QMAone\) over
\(\mathcal G\) by the proof of Corollary~\ref{cor:counting}, this places unsatisfiability in
\(\mathrm{NP}\), so \(\mathrm{NP}=\mathrm{coNP}\).
\end{proof}

For the third question we use the usual argument for Hamiltonians on a line whose ground
energy is hard to estimate. Call \(\varphi\in\F_M\) a matrix product state of bond dimension
\(\chi\) and size \(s\) if
\[
 \varphi=\sum_{x\in\{0,1\}^M}A_1^{(x_1)}\cdots A_M^{(x_M)}\,|x_1,\ldots,x_M\rangle,
\]
where \(A_1^{(x)}\) is a row, \(A_M^{(x)}\) is a column, and the other \(A_j^{(x)}\) are
square matrices, all of dimension at most \(\chi\), whose entries have the form
\(2^{-t}(a+b\sqrt2+i(c+d\sqrt2))\) with integers \(\abs a,\abs b,\abs c,\abs d\le2^s\) and
\(0\le t\le s\).

\begin{corollary}[Matrix product states]\label{cor:mps}
Let \(g\) be the polynomial of the proof of Theorem~\ref{thm:main} in
Appendix~\ref{app:completeness-proofs}. Unless
\(\mathrm{QMA}=\mathrm{NP}\), there is no polynomial \(r\) such that, for every YES circuit,
the output \(\Dhat\) of Theorem~\ref{thm:construction} has a nonzero matrix product state
\(\varphi\) of bond dimension and size at most \(r(M)\) with
\(\langle\varphi,\Delta_{\Dhat}\varphi\rangle<g(M)^{-2}\norm\varphi^2\).
\end{corollary}
\begin{proof}
Suppose that such a polynomial \(r\) exists, and take a promise problem in \(\QMAone\) over
\(\mathcal G\). On an input, compute the output \(\Dhat\) of its circuit, guess a matrix
product state \(\varphi\) of bond dimension and size at most \(r(M)\), and accept if
\(\varphi\ne0\) and \(\langle\varphi,\Delta_{\Dhat}\varphi\rangle<g(M)^{-2}\norm\varphi^2\). A
creation or annihilation operator acts on one mode, with the sign \((-1)^m\), where \(m\) is
the number of occupied earlier modes, so it maps a matrix product state to one of the same
bond dimension whose matrices agree with the old ones up to sign or vanish. Hence
\(\Dhat\varphi\) and \(\Dhat^\dagger\varphi\) are sums of polynomially many such states, and
\(\langle\varphi,\Delta_{\Dhat}\varphi\rangle=\norm{\Dhat\varphi}^2+\norm{\Dhat^\dagger\varphi}^2\)
and \(\norm\varphi^2\) are sums of polynomially many inner products of such states, each a
product of transfer matrices. The coefficients of \(\Dhat\) lie in a fixed finite set by
Remark~\ref{rem:output}, so all these numbers lie in \(K_8\), have polynomial encoding
length, and are computed and compared exactly. On a YES input the assumption gives a state
that is accepted. On a NO input \(\Delta_{\Dhat}\succeq g(M)^{-2}I\)
(Appendix~\ref{app:completeness-proofs}), so no state is accepted. Hence \(\QMAone\) over
\(\mathcal G\) is contained in \(\mathrm{NP}\), and by Corollary~\ref{cor:qma} so is
\(\mathrm{QMA}\).
\end{proof}

So, unless \(\mathrm{QMA}=\mathrm{NP}\), for every polynomial \(r\) there are YES circuits
whose outputs have no zero-energy state of norm one within distance
\(\epsilon=\min\{1/2,(2g(M)\norm{\Delta_{\Dhat}}^{1/2})^{-1}\}\) of a matrix product state of
bond dimension and size at most \(r(M)\). Indeed, if \(\psi\) is a zero-energy state with
\(\norm\psi=1\) and \(\norm{\psi-\varphi}<\epsilon\), then \(\norm\varphi\ge1/2\) and
\(\langle\varphi,\Delta_{\Dhat}\varphi\rangle=\langle\varphi-\psi,\Delta_{\Dhat}(\varphi-\psi)\rangle
<g(M)^{-2}/4\le g(M)^{-2}\norm\varphi^2\). Since \(\norm{\Delta_{\Dhat}}\le2\norm{\Dhat}^2\)
and \(\norm{\Dhat}\) is at most the number of occurrences, \(\epsilon\) is an inverse
polynomial.

\section{Discussion}\label{sec:discussion}
The condition that the supercharge squares to zero does not make the zero-energy question
easier than quantum satisfiability, even when all terms are local on a line. It does help
when every term acts on at most two modes in a bounded window and there are no occupation
constraints. It then forces a decomposition that yields the dimension of the cohomology at
every particle number in polynomial time (Theorem~\ref{thm:cubic}). In physical terms, a YES
instance of the total-cohomology problem has a supersymmetric ground state, and in a NO
instance supersymmetry is broken in the finite-volume sense of
Ref.~\cite{SannomiyaKatsuraNakayama2016}, although the ground energy per site need not stay
bounded away from zero as \(M\) grows. Unless \(\mathrm{QMA}=\mathrm{NP}\), some
supersymmetric ground states on a line cannot be approximated to within an inverse
polynomial by matrix product states of polynomial bond dimension and size, and unless
\(\mathrm{NP}=\mathrm{coNP}\), broken supersymmetry cannot always be certified by a
polynomial-size contracting homotopy (Section~\ref{sec:consequences}).

Cade and Crichigno asked whether the hardness of estimating the ground energy survives
geometric locality of the Hamiltonian~\cite[Section~3.2]{Cade2024}. On a chain it
does~\cite[Proposition~8.1]{WangExactZero}. Theorem~\ref{thm:main} and
Proposition~\ref{prop:positive} show that hardness persists when the terms of the
supercharge are geometrically local as well, for zero energy and for positive thresholds.
The terms of the Hamiltonian then act on at most \(19\) modes, so these Hamiltonians are
\(k\)-local for every \(k\ge19\) (Remark~\ref{rem:output}). The bound \(k\ge26\) stated in
Ref.~\cite{WangExactZero} is counted differently, as twice the number of modes of a term of
the supercharge~\cite[Remark~8.2]{WangExactZero}. With positive thresholds, hardness
persists even if supersymmetry is broken in every instance. The question is then only how
large the ground energy is, which by Lemma~\ref{lem:least-norm} is the same as asking for
the least norm of a contracting homotopy.

Our verifiers with perfect completeness require exactly encoded inputs, although for the
input model of Cade and Crichigno, Theorem~4 of Ref.~\cite{Cade2024} together with
Corollary~\ref{cor:qma} gives membership in \(\QMAone\) when the constraints can be tested
efficiently (Remark~\ref{rem:constraint-formats}). The bounds of 10 modes per term and 33
consecutive modes are not optimized.

The hard instances of the constrained problem use the trivial constraint, and none of the
hard instances is translation invariant. This leaves open whether hardness on a line
persists under a hard-core constraint or for translation-invariant supercharges. Without
supersymmetry, estimating the ground energy is hard even on translation-invariant chains
with a fixed nearest-neighbor interaction. With the length of the chain, written in binary,
as the only input, it is complete for \(\mathrm{QMA}_{\mathrm{EXP}}\), the analogue of
\(\mathrm{QMA}\) with exponential-time
verification~\cite[arXiv v2, Theorem~2.5]{GottesmanIrani2013}.

Two further questions concern supercharges on a line without occupation constraints whose
terms contain at most three creation and annihilation operators. The first is whether the
problems on the entire Fock space are hard for such supercharges, namely whether
supersymmetry is broken, how large the ground energy is, and whether a given contracting
homotopy has the least norm (Definitions~\ref{def:problem}, \ref{def:positive}
and~\ref{def:optimal}). Theorem~\ref{thm:cubic-hard} leaves this open, since \(D_H\) can
have cohomology at smaller particle numbers in NO instances. The second concerns the length
of the windows at a specified particle number. By Theorem~\ref{thm:cubic} terms on two modes
do not suffice for hardness unless \(\mathrm P=\mathrm{NP}\), so the smallest case that
Theorems~\ref{thm:cubic} and~\ref{thm:cubic-hard} leave open is that of terms on three
consecutive modes. Up to
taking the adjoint, it contains the original Nicolai chain, whose cohomology La, Schoutens,
and Shadrin determined by a recursion~\cite{LaSchoutensShadrin2019}.

\section*{Author contributions}
Yibin Wang is the sole author. OpenAI Codex (GPT-5.6) assisted with checking consistency, formatting, and coding for numerical experiments and counterexample searches. In preparing the present paper,
Codex (GPT-6) was also used to reorganize the text, including
proofs, and to review the proofs in separate sessions. The author has checked all proofs and takes
responsibility for the content of the paper.

\appendix
\numberwithin{equation}{section}

\section{The exact chain source}
\label{app:source-chain}

\begin{proof}[Proof of Theorem~\ref{thm:source-chain}]
We arrange the circuit on a line, turn it into a sum of projectors on a chain by the
construction of~\cite{WangExactZero}, and restrict this sum to encoded states.

Add idle wires, as ancillas in \(\ket0\), so that the number \(\nu\) of wires exceeds
one, and use
nearest-neighbor SWAPs, each equal to three CNOTs, to put the circuit into
\(r\ge2\) ordered sweeps on a line, with the output qubit on the last wire. In
each sweep every pair of adjacent wires carries the identity or one of the
operations \(\mbgH\otimes I_2\), \(I_2\otimes\mbgH\), \(\mbgT\otimes I_2\),
\(I_2\otimes\mbgT\) and the two CNOTs. Each gate of the circuit, together with the
at most \(2\nu\) SWAPs that bring its wires next to each other and back, can be
placed in sweeps of its own, and so can the at most \(\nu-1\) SWAPs that move the
output qubit to the last wire. So the arranged circuit is computed in polynomial time,
and, since each SWAP equals three CNOTs and the added wires are ancillas in \(\ket0\),
it accepts every witness with the same probability as the given circuit.

The construction of~\cite[App.~B.1]{WangExactZero} turns this circuit into a chain
of \(N=2\nu r+1\) sites with eleven basis states each, and a sum of projectors, each
on one site or two adjacent sites. Each bond carries at most eight of them, and the
left and the right end of the chain carry two and one
more~\cite[Lemma~B.1 and its proof]{WangExactZero}, so at most \(8+8+2=18\) act on
any one site. Each of them is diagonal in the product basis or has the form
\(\tfrac12(P_{\mathcal D}+P_{\mathcal I}-V-V^\dagger)\) with an isometry \(V\) from
the span \(\mathcal D\) of some basis states onto the span \(\mathcal I\) of others,
whose nonzero matrix entries are ones or entries of one of the operations above.
This gives (i) and (ii).

Reference~\cite{WangExactZero} encodes the eleven states of a site by elements of
\(\{0,1\}^5\), extends the projectors by zero to the other \(21\) elements, and adds
to one of the diagonal projectors, for every site, the projector onto the span of
these \(21\) elements. All projectors in the sum therefore preserve the space spanned
by the encoded states, and we take for \(h_a\) their restrictions to this space,
which is \(\bigotimes_xB_x\) with registers of dimension eleven. The energy
statements of~\cite[Proposition~B.2]{WangExactZero} hold for the restriction. On a
YES circuit the kernel of the sum is spanned by the history states of the
witnesses that are accepted with probability one~\cite[Proposition~B.2]{WangExactZero}.
These history states are superpositions of encoded states, so they also span the kernel of
the restriction. A history state is a uniform superposition of the states of the circuit at its time
steps, carried by orthogonal clock configurations~\cite[App.~B.1 and the proof of
Proposition~B.2]{WangExactZero}, and each of these states has the norm of the witness.
So the map from witnesses to history states is injective,
and since there is such a witness, this gives (iii). On a NO
circuit the sum is at least \(G_{\mathrm{gap}}^{-1}\) times the identity on the
whole space, where
\[
 G_{\mathrm{gap}}=1+28Nm_*+2m_*^2+4(L_h+1)^3,\qquad m_*=16(N+1)^3,\qquad
 L_h=(r-1)\nu(4\nu+6)+2\nu .
\]
Since \(\nu,r\le N\), this gives (iv) with \(\gamma=G_{\mathrm{gap}}^{-1}\).
\end{proof}

\section{Local CAR identities for the clock}
\label{app:clock-algebra}

This appendix proves Lemma~\ref{lem:clock-square} by expressing each local term through
rail matrices and marker occupations. When a permutation of the fermionic modes moves
the markers before the rails, the signs below follow from the CAR relations, without a
choice of occupation-vector phases. On one rail use the basis $(0,A,B,D)$ and the
matrices
\begin{equation}\label{eq:rail-matrices}
\begin{aligned}
 &u=\operatorname{diag}(0,1,0,1),\quad
 v=\operatorname{diag}(0,0,1,1),\quad
 p=\operatorname{diag}(1,0,0,1),\\
 &H^+=|B\rangle\langle A|,\quad H^-=|A\rangle\langle B|.
\end{aligned}
\end{equation}
Thus $H^+=c_{b_j}^\dagger c_{a_j}$ and $H^-=c_{a_j}^\dagger c_{b_j}$ on
rail $j$. Use subscripts $\ell,r$ for the two rail factors, and let
$z_0,z_1,z_2$ denote marker occupations. For scalar values
$a,b\in\{0,1\}$ of the exterior guards $\alpha_k,\beta_k$,
and formal, freely ordered coefficients $X,Y$, the
rail-operator coefficient $K_j(z)$ of the $j$th marker creator is given by
\begin{align}\label{eq:cell-K}
 K_0(z)={}&2p_\ell+2a u_\ell z_1(u_r-v_\ell)
       +ab H^-_\ell u_r(1-z_1)+a u_\ell(1-v_\ell)u_rX,\notag\\
 K_1(z)={}&u_\ell v_r(1-v_\ell-u_r)\notag\\
 &+ab\bigl[-H^+_\ell u_r(1-z_0)
       +H^-_r v_\ell(1-z_2)
       +\tfrac12z_0v_\ell u_r(1-u_\ell)\bigr],\notag\\
 K_2(z)={}&2p_r+2b v_rz_1(v_\ell-u_r)
       -ab H^+_r v_\ell(1-z_1)+b v_r(1-u_r)v_\ell Y.
\end{align}
For example, the first transport in \eqref{eq:clock-cell-pieces}
equals $-c_3^\dagger H^+_\ell u_r(1-z_0)$, which explains its minus
sign in \eqref{eq:cell-K}. The assignments $X=L_{\ell,k}$ and
$Y=L_{r,k}$ reproduce the input terms.

In the square of a cell, two distinct markers are created in both orders. For any
such coefficient family, we therefore compare these orders through the residue
\begin{equation}\label{eq:local-residue}
 R_{ij}(z)=K_j(z+e_i)K_i(z)-K_i(z+e_j)K_j(z),
 \qquad i<j,\quad z_i=z_j=0.
\end{equation}
The notation $z+e_i$ means that marker $i$ is occupied after the
first creation.

Two consecutive cells share a marker, and we treat them together, with four rail
factors, five markers and one more coefficient $Y'$, for which we assume the relation
$[X,Y']=0$ and no other. The first cell uses
marker variables $(z_0,z_1,z_2)$, and the second uses $(z_2,z_3,z_4)$. Write
$K_j^{12}(a,b;X,Y)$ and $K_j^{34}(a,b;X,Y)$ for the coefficients \eqref{eq:cell-K} on
rails $1,2$ and on rails $3,4$, with the two guards and the two input coefficients as
arguments. The guards $\beta_k$ and $\alpha_{k+1}$ lie between cells $k$ and $k+1$, and
we call them the inner guards of the pair. For $k=0$ they are $A_3=u_3(1-v_3)$ and
$B_2=v_2(1-u_2)$. Each of them acts on a rail of the other cell, so they remain matrices
whose order in products is retained. At the shared marker, the two cell coefficients and
the bridge coefficient add, giving the coefficient family
\begin{align}\label{eq:pair-K}
 (\widetilde K_0,\widetilde K_1,\widetilde K_2,
       \widetilde K_3,\widetilde K_4)
 =(&K_0^{12}(a,A_3;X,Y),\ K_1^{12}(a,A_3;X,Y),\notag\\
   &K_2^{12}(a,A_3;X,Y)+K_0^{34}(B_2,b;0,Y')
           +u_2v_3(1-v_2-u_3),\notag\\
   &K_1^{34}(B_2,b;0,Y'),\ K_2^{34}(B_2,b;0,Y')).
\end{align}
\begin{center}
\begin{tabular}{c|l|c}
Coefficient family&Pairs $(i,j)$&Residue \eqref{eq:local-residue}\\\hline
\eqref{eq:cell-K}&$(0,1),(0,2),(1,2)$&$0$\\
\eqref{eq:pair-K}&$(0,1),(0,2),(0,3),(0,4),(1,2)$&$0$\\
\eqref{eq:pair-K}&$(1,3),(1,4),(2,3),(2,4),(3,4)$&$0$
\end{tabular}
\end{center}
Each row holds for $a,b\in\{0,1\}$ and all remaining marker bits, the first row as an
identity in freely ordered $X,Y$ and the other two under the relation $[X,Y']=0$. To verify
the table by explicit multiplication, write
$A=u(1-v)$ and $B=v(1-u)$ for the single-rail projectors. The only nondiagonal factors
are $H^\pm$, and their complete action is
\begin{equation}\label{eq:rail-mult}
 H^+A=B H^+=H^+,\quad H^-B=A H^-=H^-,\quad
 H^-H^+=A,\quad H^+H^-=B,
\end{equation}
with $(H^\pm)^2=0$. A diagonal matrix $d$ with entries $d(0),d(A),d(B),d(D)$ satisfies
$dH^+=d(B)H^+$ and $H^+d=d(A)H^+$, and likewise with $A,B$ exchanged for $H^-$. These
rules, together with $z^2=z$, give the table by substitution in
\eqref{eq:local-residue}, since each coefficient is a sum of products of the displayed
four-dimensional matrices and Boolean polynomials. The constant, one-letter, and ordered
two-letter coefficients cancel separately, except for the pair $(0,4)$, whose residue is
\[
 R_{04}(z)=ab\,u_1(1-v_1)u_2\,v_3v_4(1-u_4)\,[Y',X] .
\]
This is the only place where the relation is used.

\begin{proof}[Proof of Lemma~\ref{lem:clock-square}]
Two successive marker creations at different positions have opposite
CAR signs, with unsigned rail coefficients given by the two products in
\eqref{eq:local-residue}, and creation twice at the same marker vanishes.
The first row of the table therefore proves the single-cell identity,
and the last two rows prove the two-cell identity with its bridge.
The exterior guards of an individual cell commute with that cell, so
their four joint eigenspaces reduce the square to the scalar cases
$a,b\in\{0,1\}$. This proves $\Theta_k^2=0$, and $\Xi_k^2=0$
follows directly from the single marker creator of $\Xi_k$.

It remains to cancel the products of different terms. The fully guarded support of
$\Theta_k$ lies in $[6k-2,6k+8]$, with missing endpoint guards omitted, and a bridge has
support $[6k+4,6k+8]$. Consequently two cells separated by at least one cell have
disjoint clock supports, so their odd clock factors anticommute. The input labels in
$\Theta_0$ are $1,2$, and the only nonconstant label in $\Theta_k$, for $k\geq1$, is
$k+2$, so labels in separated cells differ by at least two. For their input terms, with
odd clock factors $\Gamma,\Gamma'$, the anticommutator is
\[
 (\Gamma\otimes L_i)(\Gamma'\otimes L_j)+(\Gamma'\otimes L_j)(\Gamma\otimes L_i)
   =\Gamma\Gamma'\otimes[L_i,L_j]=0.
\]
Terms having an identity coefficient satisfy the same cancellation
without an input condition. Distinct bridges have disjoint supports, and
a bridge $\Xi_k$ can overlap only $\Theta_k$ and $\Theta_{k+1}$. This leaves
the pairs of adjacent cells, each with its bridge.

For such a pair the exterior guards $\alpha_k$ and
$\beta_{k+1}$ commute with the entire pair, and the inner guards are exactly
the matrices retained in \eqref{eq:pair-K}. The input coefficients $(X,Y,Y')$ are
$(L_1,L_2,L_3)$ at $k=0$ and $(0,L_{k+2},L_{k+3})$ at $k>0$. Both choices satisfy
$[X,Y']=0$, the first by \eqref{eq:clock-input}, so the table gives
\[
 \{\Theta_k,\Theta_{k+1}\}+\{\Theta_k,\Xi_k\}+\{\Theta_{k+1},\Xi_k\}=0.
\]
Every term in the full square belongs to one of these cases.
For $n=2$ there is one cell and no bridge, so the single-cell identity
already completes the proof.
\end{proof}

\section{Explicit contractions of the complementary occupations}
\label{app:clock-contractions}

This appendix constructs the components of the homotopy $h$ of
Theorem~\ref{thm:clock-sdr}. Throughout, every clock
sector is tensored with the full data space $W$, and the rail and
marker conventions are those of Section~\ref{sec:clock}. Let $Q_0$ be the sum of the terms
of $Q$ without input. Collecting the other terms gives
\begin{equation}\label{eq:input-terms}
\begin{gathered}
 Q=Q_0+\sum_{j=1}^nc_{o_{2j-2}}^\dagger G_j\otimes L_j,\qquad
 G_1=A_1n_{a_2},\\
 G_j=n_{b_{2j-3}}B_{2j-2}A_{2j-1}\quad(2\le j\le n),
\end{gathered}
\end{equation}
where $A_{m+1}$, which occurs for $j=n$, is omitted, since there is no rail $m+1$. So an input
term creates only markers with even index, contains no other marker operator, does not
change the rails, and acts only if the rail to the left of the created marker is $B$ and
the rail to its right is $A$, where these rails exist.

We first remove empty rails and adjacent obstructions by marker
annihilation, and a common path inverse then treats the monotone and
isolated-double sectors. The priority projectors make these branches
orthogonal, so their individual bounds give the full homotopy bound.

\subsection{Empty rails and adjacent obstructions}\label{app:clock-obstructions}

First consider states with an empty rail, an adjacent single-rail
pair $AB$, or an adjacent double-rail pair $DD$. A state can contain several of these
obstructions, and one of them is selected by the mutually orthogonal
projectors
\begin{align}\label{eq:bad-selectors}
 \Pi_{E,r}&=E_r\prod_{s<r}(1-E_s),\notag\\
 \Pi_{AB,j}&=A_jB_{j+1}\prod_{\ell<j}(1-A_\ell B_{\ell+1})
                            \prod_r(1-E_r),\notag\\
 \Pi_{DD,j}&=F_jF_{j+1}\prod_{\ell<j}(1-F_\ell F_{\ell+1})
                    \prod_r(1-E_r)\prod_\ell(1-A_\ell B_{\ell+1}).
\end{align}
They commute with $Q$ and with marker annihilation.

On each selected subspace there is a marker $o_v$ for which
\begin{equation}\label{eq:pivot-identity}
 Q=\Lambda c_{o_v}^\dagger+Q_{\mathrm{rest}},
 \qquad \{Q,c_{o_v}\}=\Lambda.
\end{equation}
Here $Q_{\mathrm{rest}}$ contains no operator on marker $o_v$, and
the choices and coefficients are
\begin{center}
\begin{tabular}{c|c|c}
Selected obstruction&Marker index $v$&$\Lambda$\\\hline
empty rail $r$, $r$ odd&$r-1$&$2(1+p_{r-1})$\\
empty rail $r$, $r$ even&$r$&$2(1+p_{r+1})$\\
$AB$ at $j,j+1$&$j$&$1$\\
$DD$ at $j,j+1$, $j$ odd&$j$&$-1$\\
$DD$ at $j,j+1$, $j$ even&$j$&$3$
\end{tabular}
\end{center}
where $p_0=p_{m+1}=0$ for absent rails. No input term creates the marker $o_v$. This is
clear for odd $v$. For even $v$ one of the rails $v$ and $v+1$ next to $o_v$ is empty in
the first two rows, and rail $v$ is $A$ or $D$ in the others, so the condition stated
after \eqref{eq:input-terms} fails. It remains to consider $Q_0$. For an empty rail, the incident transport needs
an occupied mode of that rail, the neighboring cell has a zero exterior guard, and all
other dependence on the selected marker vanishes for the same reason. The two possible
terms of $P_{\mathrm{cl}}$ at $o_v$ therefore leave exactly the coefficient $2(1+p_s)$
displayed above, where $s=r-1$ for odd $r$ and $s=r+1$ for even $r$.

The substitutions below use the local labels of Section~\ref{sec:clock}: in cell $k$,
the local modes $1,2$ and $4,5$ are the rails $2k+1$ and $2k+2$, and the local modes
$0,3,6$ are the markers $o_{2k},o_{2k+1},o_{2k+2}$. For an odd $AB$ pair, substitution
$(n_1,n_2,n_4,n_5)=(1,0,0,1)$ leaves only $c_3^\dagger$ at the middle marker. At an even
$AB$ pair, both inner guards vanish and the bridge coefficient is $1$. For an odd $DD$
pair, transport is Pauli-blocked, the two $J$ differences vanish, and the middle
coefficient is $1(1)(1-1-1)=-1$. At an even $DD$ pair, the two coefficients from
$P_{\mathrm{cl}}$ sum to $4$ and the bridge contributes $-1$. These substitutions prove
\eqref{eq:pivot-identity} for arbitrary occupations of every other mode.

Define the homotopy on each selected branch by $\Lambda^{-1}c_{o_v}$, with diagonal
factor $\tfrac12-\tfrac14p_s$ in the empty-rail case. Summing with the projectors
\eqref{eq:bad-selectors} gives an operator $h_{\mathrm{bad}}$ supported on the
orthogonal sum of the selected subspaces. Let
$\Pi_{\mathrm{bad}}=\sum_r\Pi_{E,r}+\sum_j\Pi_{AB,j}+\sum_j\Pi_{DD,j}$ be the sum of the
selection projectors in \eqref{eq:bad-selectors}. Then
\begin{equation}\label{eq:bad-homotopy}
 Qh_{\mathrm{bad}}+h_{\mathrm{bad}}Q=\Pi_{\mathrm{bad}},
 \qquad h_{\mathrm{bad}}^2=0,\qquad
 \|h_{\mathrm{bad}}\|\leq1.
\end{equation}
The square vanishes on each branch because $c_{o_v}^2=0$.
Different branches are orthogonal and are preserved by their
annihilators, so the bound is the maximum of their individual bounds.

\subsection{A path inverse with endpoint masses}\label{sec:mass-path}

The remaining sectors will use one elementary inverse, which we derive first. Let
$\mathcal M_\ell(d_L,d_R)$ be the $\ell$-by-$\ell$ tridiagonal matrix with superdiagonal
$+1$, subdiagonal $-1$, endpoint diagonal entries $d_L,d_R$, and all remaining entries
zero. For $\ell=1$, its sole entry is $d_L+d_R$. Suppose
\begin{equation}\label{eq:path-mass-values}
 d_L\in\{0,\tfrac12,2\},\qquad d_R\in\{0,2\},
 \qquad d_L+d_R>0\quad\hbox{if }\ell\text{ is odd}.
\end{equation}
To exhibit the inverse of this matrix, solve $\mathcal M_\ell x=y$ by writing
$Y_e=\sum_{j\text{ even}}y_j$ and $Y_o=\sum_{j\text{ odd}}y_j$,
with indices beginning at zero, and setting
\begin{equation}\label{eq:path-inverse}
 x_0=\begin{cases}
 (Y_e-d_RY_o)/(d_L+d_R),&\ell\text{ odd},\\
 (d_RY_e-Y_o)/(1+d_Ld_R),&\ell\text{ even}.
 \end{cases}
\end{equation}
For $\ell\geq2$, complete the solution by $x_1=y_0-d_Lx_0$ and $x_{j+1}=y_j+x_{j-1}$ for
$1\leq j\leq\ell-2$. For $\ell=1$, simply use $x_0=y_0/(d_L+d_R)$. These recurrences
solve every interior row, and the stated value of $x_0$ solves the final boundary row,
so these formulas give a two-sided inverse.

Every inverse entry has absolute value at most $2$. Indeed, for odd $\ell$ the
same-parity coefficients have magnitudes $1/(d_L+d_R)$ or $d_Ld_R/(d_L+d_R)$, which the
allowed values in \eqref{eq:path-mass-values} bound by $2$, and mixed-parity entries
have magnitude at most $1$. For even $\ell$ the same-parity magnitudes are
$d_L/(1+d_Ld_R)$ or $d_R/(1+d_Ld_R)$, and mixed-parity entries again have magnitude at
most $1$. The absolute row and column sums are thus at most $2\ell$, giving
\begin{equation}\label{eq:path-inverse-bound}
 \|\mathcal M_\ell(d_L,d_R)^{-1}\|\leq2\ell.
\end{equation}

The inputs add a positive semidefinite diagonal part, which the following lemma controls.

\begin{lemma}[Positive perturbation]\label{lem:positive}
Let $\mathcal M$ be an invertible operator on a finite-dimensional Hilbert space with
$\operatorname{Re}\langle x,\mathcal Mx\rangle\ge0$ for all $x$, and let $R\succeq0$. Then
$\mathcal M+R$ is invertible and
$\|(\mathcal M+R)^{-1}\|\le\|\mathcal M^{-1}\|+\|R\|\,\|\mathcal M^{-1}\|^2$.
\end{lemma}
\begin{proof}
Put $K=R^{1/2}\mathcal M^{-1}R^{1/2}$. For a vector $y$ and $x=\mathcal M^{-1}R^{1/2}y$ we
have $\operatorname{Re}\langle y,Ky\rangle=\operatorname{Re}\langle\mathcal Mx,x\rangle\ge0$,
so $\|(I+K)y\|\ge\|y\|$. Hence $I+K$ is invertible with $\|(I+K)^{-1}\|\le1$. Multiplying
out shows that
\[
 (\mathcal M+R)\bigl(\mathcal M^{-1}
   -\mathcal M^{-1}R^{1/2}(I+K)^{-1}R^{1/2}\mathcal M^{-1}\bigr)
 =I+R^{1/2}\bigl(I-(I+K)(I+K)^{-1}\bigr)R^{1/2}\mathcal M^{-1}=I ,
\]
which gives the inverse and its bound.
\end{proof}

The matrix $\mathcal M_\ell(d_L,d_R)$ is the sum of a real skew-symmetric matrix and of its
nonnegative diagonal part, so the lemma applies to $\mathcal M_\ell(d_L,d_R)\otimes I_W$. For
every $R$ on $\mathbb C^\ell\otimes W$ with $0\preceq R\preceq I$ it gives, with
\eqref{eq:path-inverse-bound},
\begin{equation}\label{eq:interval-bound}
 \bigl\|\bigl(\mathcal M_\ell(d_L,d_R)\otimes I_W+R\bigr)^{-1}\bigr\|\le2\ell+4\ell^2 .
\end{equation}

\subsection{Monotone single rails and passive markers}
\label{sec:monotone-sector}

If every rail is single and no $AB$ occurs, its word is uniquely
$B^tA^{m-t}$. For a set $S\subseteq\{0,\ldots,m\}\setminus\{t\}$,
put
\begin{equation}\label{eq:passive-basis}
 X_{t,S}=c_S^\dagger w_t,\qquad
 Y_{t,S}=c_{o_t}^\dagger c_S^\dagger w_t,
 \qquad c_S^\dagger=\prod_{s\in S}^{\text{in increasing order}}
 c_{o_s}^\dagger.
\end{equation}
These vectors form a signed orthonormal basis of the entire sector, since
the wall determines $t$, and its active marker is either empty or
occupied. Relative to standard occupation kets, the signs are
\begin{equation}\label{eq:passive-signs}
 \operatorname{sgn}X_{t,S}=(-1)^{\sum_{s\in S}s},\qquad
 \operatorname{sgn}Y_{t,S}
   =(-1)^{\sum_{s\in S}s+t+|\{s\in S:s<t\}|}.
\end{equation}

Substitution in the local formula shows that $QY_{t,S}=0$. On an $X$ vector each
transport moves the wall by one and creates the new active marker, so it vanishes if
that marker belongs to $S$. Otherwise its coefficient is $+1$ for a decreasing wall and
$-1$ for an increasing wall. The passive creators do not change it, since the odd word
of the transport crosses them once, and placing the newly created marker at the front of
\eqref{eq:passive-basis} contributes the same sign once more, so the two signs cancel.

The surviving diagonal coefficient on $X_{t,S}\to Y_{t,S}$ is $d_t+L_{t/2+1}$ for even $t$ and
$d_t$ for odd $t$, with
\begin{equation}\label{eq:passive-diagonal}
 d_t=\begin{cases}
 2\bigl(\mathbf1_{t-1\in S}+\mathbf1_{t+1\in S}\bigr),&t\text{ even},\\
 \tfrac12\mathbf1_{t-1\in S},&t\text{ odd},
 \end{cases}
\end{equation}
where nonexistent physical neighbors are omitted. Indeed, an $AA$ cell at
the wall contributes $2c_{o_t}^\dagger n_{o_{t+1}}$, a $BB$ cell
contributes $2c_{o_t}^\dagger n_{o_{t-1}}$, and a $BA$ cell contributes
$\tfrac12c_{o_t}^\dagger n_{o_{t-1}}$. In \eqref{eq:input-terms} the factor $G_j$ is one on the
rail word $B^tA^{m-t}$ if $t=2j-2$, and it vanishes otherwise.

For fixed $S$, the allowed wall positions split into maximal consecutive
intervals $[a,b]$ in $\{0,\ldots,m\}\setminus S$.
On each interval the $X$-to-$Y$ block is, with $\ell=b-a+1$ and in the notation of
Appendix~\ref{sec:mass-path},
\begin{equation}\label{eq:interval-block}
 \mathcal M^{[a,b]}=\mathcal M_\ell(d_L,d_R)\otimes I_W
   +\operatorname{diag}(R_a,\ldots,R_b),\qquad
 R_t=\begin{cases}L_{t/2+1},&t\text{ even},\\0,&t\text{ odd},\end{cases}
\end{equation}
where
\begin{equation}\label{eq:endpoint-masses}
 d_L=\begin{cases}0,&a=0,\\2,&a>0\text{ even},\\\tfrac12,&a\text{ odd},\end{cases}
 \qquad
 d_R=\begin{cases}2,&b<m\text{ even},\\0,&\text{otherwise}.
 \end{cases}
\end{equation}
When $S$ is nonempty and $\ell$ is odd, either $a>0$, so $d_L>0$, or $a=0$ and $b<m$ is
even, so $d_R=2$. Hence these masses satisfy \eqref{eq:path-mass-values}, and
\eqref{eq:interval-bound} bounds the inverse of every such block. The
case $S=\varnothing$ is exactly $\Ran\inc$.

For $S\ne\varnothing$, define
\begin{equation}\label{eq:interval-h}
 h_{\mathrm{int}}(X_{t,S}\otimes v)=0,\qquad
 h_{\mathrm{int}}(Y_{t,S}\otimes v)
 =\sum_{u=a}^bX_{u,S}\otimes\bigl((\mathcal M^{[a,b]})^{-1}\bigr)_{u-a,t-a}v .
\end{equation}
Set $h_{\mathrm{int}}=0$ for $S=\varnothing$. Then block multiplication proves the
identities and side conditions of \eqref{eq:full-clock-sdr} for $h_{\mathrm{int}}$ on the
entire monotone single-rail sector, and \eqref{eq:interval-bound} gives
$\|h_{\mathrm{int}}\|\leq2m+4m^2\le4q^2$, since $S\ne\varnothing$ implies $\ell\le m$.

\subsection{Isolated double rails}\label{sec:isolated-sector}

It remains to treat words with no empty rail, no $AB$ pair, no adjacent $DD$, and at
least one $D$. Fixing the positions of the double rails gives invariant orthogonal
subspaces, and between the double rails every single-rail interval has the form
$B^*A^*$. We contract these subspaces by annihilating a marker next to a double rail
and, where every double rail is blocked, by the path inverse. For each double rail $j$,
define its even anchor index and blocking projector by
\begin{align}\label{eq:isolated-projector}
 v_j&=\begin{cases}j-1,&j\text{ odd},\\j,&j\text{ even},\end{cases}\notag\\
 P_j&=\begin{cases}
 B_{j-1}n_{o_j}B_{j+1},&j\text{ odd},\\
 A_{j-1}n_{o_{j-1}}A_{j+1},&j\text{ even}.
 \end{cases}
\end{align}
An absent boundary factor $B_0$ or $A_{m+1}$ means $1$.
On each subspace with fixed double positions, the identities needed are
\begin{equation}\label{eq:isolated-anchor}
 \{Q,c_{o_{v_j}}\}=2(I-P_j),\qquad [Q,P_j]=0.
\end{equation}
The input terms contribute to neither identity. The double rail $j$ is one of the two rails
next to its anchor, so no input term creates the anchor, and the input terms anticommute with
$c_{o_{v_j}}$. Moreover, $P_j$ depends only on rails and on a marker with odd index, so it
commutes with the input terms. It remains to prove \eqref{eq:isolated-anchor} with $Q_0$ in
place of $Q$.

We begin with the anticommutators. For odd $j$, the incident cell has rail pattern
$(D,A)$ or $(D,B)$. Its term in $P_{\mathrm{cl}}$ supplies $2c_{o_{j-1}}^\dagger$, from
which the left correction subtracts $2B_{j-1}c_{o_{j-1}}^\dagger n_{o_j}$ in the $(D,B)$
case, and all transports flipping the double rail vanish. The preceding cell's right
guard is zero, removing its dependence on this anchor, and the remaining middle and
bridge terms vanish at that interface. Thus the anchor's creator coefficient is exactly
$2(I-P_j)$, with no other dependence on that marker. For even $j$ the same substitution
gives $2[1-A_{j+1}n_{o_{j-1}}A_{j-1}]$ at the anchor $o_j$, where the following cell's
left guard is zero and any surviving $Z$ term uses the other even endpoint. This proves
the anticommutators.

For the commutators at odd $j$, the preceding $B$ rail is frozen by the zero exterior
guard. A flip of the following $B$ to $A$ creates $o_j$ and is impossible when that
marker is already occupied, while the reverse flip requires it empty. Whenever creation
at $o_j$ occurs through this flip, it removes the factor $B_{j+1}$, and thus
$n_{o_j}B_{j+1}$ remains invariant. For even $j$ the orientation is reversed, and the
additional $Z$ term requires $B_{j-1}$, so it cannot change $n_{o_{j-1}}A_{j-1}$. This
proves the commutator identities.

All $P_j$ commute with each other and with all anchor annihilators, so the first
double rail that is not blocked can be selected by projectors.
Order the double positions increasingly and set
\begin{equation}\label{eq:isolated-priority}
 \Pi_j=(I-P_j)\prod_{k<j,\ k\text{ double}}P_k,
 \qquad \Pi_\infty=\prod_{j\text{ double}}P_j.
\end{equation}
These orthogonal invariant projectors sum to the identity on the
fixed-double-position space. On $\Pi_j$ the homotopy is
$\tfrac12\Pi_jc_{o_{v_j}}$, with norm at most $1/2$.
Its square vanishes and its anticommutator with $Q$ is $\Pi_j$.

We now describe the fully blocked subspace $\Pi_\infty$.
An odd double rail forces its single neighbors to be $B$ and the
marker to its right to be occupied, and an even double rail forces its
single neighbors to be $A$ and the marker to its left to be occupied.
An even double followed by an odd double would therefore force an
intervening single interval to begin with $A$ and end with $B$,
contrary to its form $B^*A^*$. Hence the parities of the double
positions occur as a sequence of odd positions followed by even
positions, all singles between two odd doubles are $B$, and all singles between
two even doubles are $A$.

Let $j_-$ be the last odd double position, when present, and $j_+$ the
first even double position, when present. There is a single interval
of possible moving walls,
\begin{equation}\label{eq:isolated-active}
 [a,b]=\begin{cases}
 [j_-+1,j_+-2],&j_-,j_+\text{ both present},\\
 [j_-+1,m],&\text{only odd doubles present},\\
 [0,j_+-2],&\text{only even doubles present}.
 \end{cases}
\end{equation}
Both endpoints are even and $a\leq b$, and all rails outside the moving interval are
fixed. If $j_-$ is present, the neighboring marker $o_{a-1}=o_{j_-}$ is forced to be
occupied, and if $j_+$ is present, $o_{b+1}=o_{j_+-1}$ is forced to be occupied. At
least one of these forced neighbors exists.

For a wall $t\in[a,b]$, let $w_t$ now include all fixed double and single rails, and use
the signed basis \eqref{eq:passive-basis}. The passive set $S$ includes every forced
marker and may include arbitrary other occupied markers. With
$d(s)=|\{j\leq s:j\text{ is a double position}\}|$, the occupation signs are
\begin{align}\label{eq:double-signs}
 \operatorname{sgn}X_{t,S}&=(-1)^{\sum_{s\in S}(s+d(s))},\notag\\
 \operatorname{sgn}Y_{t,S}&=\operatorname{sgn}X_{t,S}
          (-1)^{t+d(t)+|\{s\in S:s<t\}|}.
\end{align}
The extra $d(s)$ counts the second particles in double rails.
Every fully blocked state appears exactly once as $X$ or $Y$.

On these vectors $Q$ acts as in Appendix~\ref{sec:monotone-sector}, with the surviving
transports inside $[a,b]$. In this signed basis their coefficients are again $+1$ and
$-1$ in the two directions, since the passive signs cancel as before, and every $Y$
column is zero. To identify the diagonal coefficient of $Q_0$, substitution in the cell $k$
containing a blocked odd double rail $j$ leaves $2\beta_kc_{o_{j+1}}^\dagger$, and in
the cell $k$ containing a blocked even double rail $j$ it leaves
$2\alpha_kc_{o_{j-2}}^\dagger$. Outside the active interval these vanish by their
exterior guard. The last odd double, when present, contributes $2$ at $t=a$, and the
first even double, when present, contributes $2$ at $t=b$. The corresponding forced
neighbors supply these contributions in \eqref{eq:passive-diagonal}, each counted once
even when $a=b$, so the diagonal coefficient of $Q_0$ is given by that formula throughout the
interval. For the inputs, every single rail before the last odd double rail is $B$, because
its interval has the form $B^*A^*$ and ends next to a blocked odd double rail. In the same way
every single rail after the first even double rail is $A$. So all rails up to the wall $t$ are
$B$ or $D$ and all rails after it
are $A$ or $D$, and $G_j$ in \eqref{eq:input-terms} can be nonzero only for $t=2j-2$. It is then
equal to one. Indeed, where these rails exist, rail $t$ is $B$ and rail $t+1$ is $A$, because
$a\le t\le b$, rail $t-1$ is $B$ or $D$, and for $t=0$ rail $2$ is $A$ or $D$.

For each fixed $S$, divide $[a,b]\setminus S$ into maximal consecutive intervals
$[a',b']$ and use \eqref{eq:endpoint-masses} with $a,b$ there replaced by $a',b'$. If an
interval has odd length and $a'>0$, then $d_L>0$. If an odd-length interval starts at
$a'=0$, no odd double is present, the forced right neighbor gives $b'\le b<m$, and the
odd length makes $b'$ even, so $d_R=2$. All blocks are therefore invertible, and we
define their homotopies by \eqref{eq:interval-block} and \eqref{eq:interval-h}, with
\(a,b,\ell\) there replaced by
\(a',b',b'-a'+1\). Since $S$ contains a forced marker, the lengths of these intervals are
again at most $m$, so the bound is $4q^2$, and the orthogonal sum with the unblocked anchor
contractions obeys the same bound on the entire isolated-double sector.

\section{Exact input encoding and coefficient multiplication}\label{app:exact-implementation}
Appendices~\ref{app:exact-implementation} and~\ref{app:verifier} prove
Theorem~\ref{thm:containment}. This appendix fixes the encoding of the inputs, computes the
matrix elements of their words, and shows how to multiply exactly by their coefficients.
Appendix~\ref{app:verifier} builds the fixed-gate verifier on this.

\subsection{Input encoding, modulus test and membership test}
\label{sec:canonical-syntax}

A nonnegative integer \(v\) is encoded by the self-delimiting codeword
\(U(v)=1^{|\operatorname{bin}(v)|}0\operatorname{bin}(v)\), where
\(\operatorname{bin}(v)\) is its binary expansion without leading zeros and
\(\operatorname{bin}(0)=0\), and a signed integer \(v\) by a sign bit followed by
\(U(|v|)\), without negative zero. A datum begins with \(1^M0\) and \(U(T)\), followed
by its \(T\) occurrences. Each occurrence gives the four signed coordinates and the
exponent of its coefficient, the number of its factors, and the factors in normal
order, each by one bit for its type and its mode index. An input at a specified degree
appends \(U(\ell)\) to the datum. A constrained input appends \(U(\ell)\) and then the
number of gates of \(\mbcirc\) and the list of its gates, each with a type code and,
for each operand, one bit that says whether it is an input bit or an earlier gate,
and its index.

An input is valid when it has this form for its problem, with all indices and the degree
in range, its words are normal words of charge one with support of at most \(k\) modes,
its coefficients are nonzero, normalized and of modulus at most one, and it satisfies
the bit-length bounds. We write \(S_{\mathrm{in}}\) for its total length, so that
\(M,T\le S_{\mathrm{in}}\). Validity tests neither the promises nor a bound on diameters
or factor counts, so it refers to the problems without these bounds, and for an invalid
input the verifier of
Appendix~\ref{sec:hermitian-verifier} uses the identity matrix.

Validity is decided in polynomial time. The only test that needs care is
\(|\alpha|\le1\), because \(2^t\) can have exponentially many bits. Write
\[
 |2^t\alpha|^2=\mbmodA+\mbmodB\sqrt2,\qquad
 \mbmodA=a^2+2b^2+c^2+2d^2,\quad \mbmodB=2(ab+cd),
\]
where \(\mbmodA\) and \(\mbmodB\) are integers with \(O(S_{\mathrm{in}})\) bits. Let
\(j=O(S_{\mathrm{in}})\) be an integer with \(\mbmodA+\mbmodB\sqrt2<2^j\). If
\(2t\ge j\), then \(|\alpha|<1\). Otherwise \(t=O(S_{\mathrm{in}})\), and the sign of
\((\mbmodA-2^{2t})+\mbmodB\sqrt2\) is found by comparing the squares of its two
terms when they have opposite signs.

The verifier also has to test the constraints exactly.
For a constrained input put \(\mbmem(z)=1\) when \(z\) has exactly \(\ell\) ones and
\(\mbcirc(z)=1\), and \(\mbmem(z)=0\) otherwise. In time polynomial in
\(S_{\mathrm{in}}\) one can construct circuits over \(\mathcal G\) that add
\(\mbmem(z)\), or \(\mbcirc(z)\), to an output qubit and return all other qubits to
their initial states. They evaluate the gates of \(\mbcirc\) and the number of ones
of \(z\) into ancillary qubits with the \(\mbgX\), \(\mathrm{CNOT}\) and Toffoli
gates, which have exact circuits over \(\mathcal G\)
(Appendix~\ref{sec:hermitian-verifier}), copy the result and undo the evaluation.

\subsection{Fermionic matrix elements and exact coefficient multiplication}

Each listed word sends an occupation basis vector either to zero or to one signed
occupation basis vector. The nonzero matrix entries of the occurrences, which we call
incidences, can therefore be labeled by basis vectors. For a listed word \(\mbword_e\)
and an occupation word \(z\) with \(\mbword_e\ket z\ne0\), the vector
\(\mbword_e\ket z\) equals \(\pm\ket{z'}\) for a unique occupation word \(z'\), and we
call \((e,z)\) a forward incidence of \(\mbword_e\) with source \(z\) and target \(z'\).
Adjoint incidences are defined in the same way with \(\mbword_e^\dagger\) in place of
\(\mbword_e\), and repeated words are handled as separate incidences.

\begin{lemma}[Enumeration of fermionic matrix elements]
\label{lem:car-incidence-enumeration}
For each listed word \(\mbword_e\) and occupation word \(z\), one can
determine in polynomial time whether \(\mbword_e\ket z\) vanishes and, if
it does not, compute its unique target and CAR sign. The adjoint word
inverts the incidence, so incidences can be enumerated from their sources
and from their targets independently, and the matrices of \(D\) and
\(D^\dagger\) in the occupation basis have polynomially bounded row and
column sparsity.
\end{lemma}

\begin{proof}
Apply the factors of \(\mbword_e\) from right to left, in the order in which the
operator word acts on a ket. Creating on an occupied mode or annihilating on an empty
mode gives zero, and every other operation flips one occupation bit, with the parity of
the occupied prefix preceding that mode as its sign. A word has at most \(2M\) factors,
and the occupation word has \(M\le S_{\mathrm{in}}\) bits, so all tests and prefix
parities are exact polynomial-time computations. To enumerate incidences from a target,
apply the adjoint word \(\mbword_e^\dagger\) in the same way to obtain the unique
incidence of \(\mbword_e\) with that target, if there is one. For a fixed source or
target, each of the \(T\le S_{\mathrm{in}}\) occurrences contributes at most one matrix
element.
\end{proof}

To multiply by the coefficients, whose denominator exponents are binary encoded, we use
the stable multiplier~\cite{WangExactZero} with the explicit bounds below. It replaces
the multiplication of a scalar \(x\) by a system of linear equations with auxiliary
scalar amplitudes. The vector of these amplitudes, including the output $y$ but
excluding the input $x$, is the multiplier's history, and the relation residual
\(\epsilon\) lists the values of the linear equations. The estimates control how errors
in the equations affect the endpoint and the history.

\Needspace{12\baselineskip}
\begin{lemma}[A multiplier with exponent-independent access]
\label{lem:ver-multiplier}
Let \(\alpha\) have the form \eqref{eq:coefficient}, not necessarily normalized, with
\(0<|\alpha|\le1\), and let its signed coordinates and binary exponent occupy at most
\(S_{\mathrm{in}}\) bits. There is an exact sparse linear relation
\((x,h)\mapsto\epsilon\) representing \(y=\alpha x\), with coefficients in a fixed
finite subset of \(K_8\), whose history \(h\) consists of Horner variables
\(s_1,\ldots,s_{m_0}\) and factor variables \(q_1,\ldots,q_{L_0}\) with
\(m_0\le3S_{\mathrm{in}}+5\) and \(L_0\le t+4S_{\mathrm{in}}+7\). The Horner equations
start from the constant \(s_0=0\), the first factor equation reads \(s_{m_0}\) as
\(q_0\), and the endpoint is \(y=q_{L_0}\). Every coefficient has modulus at most two,
and its representation as in \eqref{eq:coefficient}, without the modulus condition, has
denominator \(1\) or \(2\). Every row has at most three nonzero entries, the column of
\(x\) meets at most \(3S_{\mathrm{in}}+5\) rows, and every history column meets at most
two rows. For each \(x\) there is a unique history with zero relation residual, and its
endpoint is \(y=\alpha x\). For every \(x\) and every history \(h\), with output entry
\(y\) and relation residual \(\epsilon\),
\[
 |y-\alpha x|\le20(S_{\mathrm{in}}+1)\|\epsilon\|,\qquad
 \|h\|\le100(S_{\mathrm{in}}+1)(|x|+\|\epsilon\|).
\]
The rows and history columns carry binary stage labels. Row, column,
exact-value, and adjoint-value queries use circuits and labels of size
polynomial in \(S_{\mathrm{in}}\), independently of the numerical value of
the exponent \(t\).
\end{lemma}
\begin{proof}
The multiplication has two stages. Horner steps first multiply \(x\) by a number
\(\alpha_H\) formed from the coordinates of \(\alpha\), and a word of factors
\(\sqrt2-1\), \(2\) and \(1/2\) then multiplies by the quotient \(\alpha/\alpha_H\),
which contains the power of two.

To control the Horner endpoint \(\alpha_H\) defined below and the partial multipliers,
first align the signs within each nonzero coordinate pair. Put \(\beta_0=1+\sqrt2\),
\(\theta=\sqrt2-1=\beta_0^{-1}\), and \(k_0=S_{\mathrm{in}}+2\). Apply the integer map
\(T_0(\mu,\nu)=(\mu+2\nu,\mu+\nu)\) exactly \(k_0\) times to the two coordinate pairs,
obtaining \((\mbmA,\mbmB)\) and \((\mbmC,\mbmE)\). Then
\[
 \mbmA+\mbmB\sqrt2=\beta_0^{k_0}(a+b\sqrt2),\qquad
 \mbmC+\mbmE\sqrt2=\beta_0^{k_0}(c+d\sqrt2).
\]
For \(\mbmz=a+b\sqrt2\ne0\), its conjugate \(\mbmzc=a-b\sqrt2\) satisfies
\(|\mbmzc|<3\cdot2^{S_{\mathrm{in}}}\) and \(|\mbmz|>(3\cdot2^{S_{\mathrm{in}}})^{-1}\),
because \(\mbmz\mbmzc\) is a nonzero integer. Consequently
\(\beta_0^{-2k_0}|\mbmzc/\mbmz|<1\), and the sum and difference of
\(\beta_0^{k_0}\mbmz\) and \((-\theta)^{k_0}\mbmzc\) show that \(\mbmA\) and \(\mbmB\)
have the same nonzero sign. The same holds for \(\mbmC,\mbmE\) when that pair is
nonzero, and a zero pair stays zero.

Let \(m_0\) be the largest bit length among the four new coordinates.
Each integer step multiplies their maximum magnitude by at most three,
so \(1\le m_0\le3S_{\mathrm{in}}+5\). For bit position \(j\), form
\[
 \mbdig_j=\operatorname{sgn}(\mbmA)\mbmA_j+
     \operatorname{sgn}(\mbmB)\mbmB_j\sqrt2+
 i\bigl(\operatorname{sgn}(\mbmC)\mbmC_j+
     \operatorname{sgn}(\mbmE)\mbmE_j\sqrt2\bigr),
\]
where the subscript denotes a bit of the absolute value. Fix \(s_0=0\)
and use the Horner residuals
\[
 \epsilon_j^H=s_{j+1}-\tfrac12(s_j+\mbdig_jx),\qquad 0\le j<m_0.
\]
The exact endpoint is \(s_{m_0}=\alpha_Hx\), where
\[
 \alpha_H=2^{-m_0}(\mbmA+\mbmB\sqrt2+i(\mbmC+\mbmE\sqrt2)).
\]
Sign alignment gives \(|\alpha_H|\ge1/2\) and bounds every exact partial
Horner multiplier by four. The lower-bidiagonal residual matrix has
inverse norm at most two, as follows by summing the geometric series
in the backward shift. Hence
\[
 \|s\|\le4\sqrt{m_0}|x|+2\|\epsilon^H\|.
\]

The second stage multiplies by \(\gamma_0=2^{m_0-t}\theta^{k_0}\in(0,2]\), for which
\(\alpha=\alpha_H\gamma_0\). We order the factors so that all contiguous products are
bounded, since these control the inverse of the recurrence below. If \(m_0-t<0\), use
\(k_0\) factors \(\theta\) followed by \(t-m_0\) factors \(1/2\). If \(m_0-t\ge0\),
interleave the \(m_0-t\) doublings with the \(k_0\) factors \(\theta\): before a
doubling, insert a \(\theta\) factor whenever the current prefix product exceeds one,
then append the unused \(\theta\) factors at the end. A requested \(\theta\) factor is
always available, since otherwise the remaining doublings would make the final product
exceed two. During the interleaved portion every prefix lies between \(\theta\) and two,
and the appended \(\theta\) factors only decrease a product, so every contiguous factor
product of the complete word is less than \(2/\theta<5\). The active part, obtained by
removing any final tail of halving factors from the factor word, has length at most
\(4S_{\mathrm{in}}+7\). Only the geometric \(1/2\)-tail can be longer. A tail occurs
only when \(m_0-t<0\) and then consists of \(t-m_0<t\) factors, so the factor word has
length \(L_0\le t+4S_{\mathrm{in}}+7\).

For this factor word \(\mbfac_1,\ldots,\mbfac_{L_0}\), identify \(q_0=s_{m_0}\)
and impose
\[
 \epsilon_j^F=q_j-\mbfac_jq_{j-1},\qquad 1\le j\le L_0,
 \qquad y=q_{L_0}.
\]
Forward substitution determines a unique exact history and endpoint. Write
\(q=(q_1,\ldots,q_{L_0})\) and \(\epsilon=(\epsilon^H,\epsilon^F)\). The Horner
residuals change \(q_0\) by at most \(2\|\epsilon^H\|\), so
\(|q_0|\le4|x|+2\|\epsilon^H\|\). For \(m_0-t\ge0\), the prefix products are at most two
and \(L_0\le4S_{\mathrm{in}}+7\). The inverse of the factor residual matrix has entries
of modulus at most five, by the contiguous-product bound, so its norm is at most
\(5L_0\), and its last row has norm at most \(5\sqrt{L_0}\). Using the prefix products
for the contribution of \(q_0\) gives
\begin{align*}
 |y-\alpha x|&\le4\|\epsilon^H\|+5\sqrt{L_0}\|\epsilon^F\|,\\
 \|q\|&\le2\sqrt{L_0}\bigl(4|x|+2\|\epsilon^H\|\bigr)+5L_0\|\epsilon^F\|.
\end{align*}
For \(m_0-t<0\), every factor has modulus at most \(1/2\).
Geometric summation gives inverse norm at most two and a response
to a unit initial value of norm at most \(1/\sqrt3\). Thus
\begin{align*}
 |y-\alpha x|&\le2\|\epsilon^H\|+2\|\epsilon^F\|,\\
 \|q\|&\le(4|x|+2\|\epsilon^H\|)/\sqrt3+2\|\epsilon^F\|.
\end{align*}
In both branches the endpoint estimate is at most \(20(S_{\mathrm{in}}+1)\|\epsilon\|\).
Adding the bound on \(\|s\|\) to that on \(\|q\|\) and using
\(m_0\le3S_{\mathrm{in}}+5\) gives the history estimate
\(100(S_{\mathrm{in}}+1)(|x|+\|\epsilon\|)\).

Finally, all row coefficients belong to the finite alphabet consisting of signs of
\(1,2,\theta,1/2\) and \((v_1+v_2\sqrt2+i(v_3+v_4\sqrt2))/2\) with
\(v_1,\ldots,v_4\in\{-1,0,1\}\). Every element of this alphabet has modulus at most two
and denominator \(1\) or \(2\). Horner rows have at most three entries, and factor rows
have at most two. The input \(x\) occurs only in the Horner rows, so its column meets at
most \(m_0\le3S_{\mathrm{in}}+5\) rows. Each history variable occurs in at most two
consecutive recurrence rows. For \(1\le j<m_0\), the variable \(s_j\) occurs in the
Horner rows of indices \(j-1\) and \(j\). For \(1\le j\le L_0\), the variable \(q_j\)
occurs in the factor row of index \(j\) and, when \(j<L_0\), in the factor row of index
\(j+1\). The variable \(q_0=s_{m_0}\) occurs in the last Horner row and the first factor
row. Hence a history column meets at most two rows. Column access for \(x\) computes the
\(m_0\le3S_{\mathrm{in}}+5\) digits, whereas a history column only needs its adjacent
rows. Tail stage indices are binary, so the predecessor, the successor and the last
stage are found without counting to \(t\). The variable \(q_0=s_{m_0}\) has one
canonical label, and \(s_0\) is not a variable, so no duplicate label adds kernel
directions. Exact conjugation supplies adjoint-value access.
\end{proof}

\section{Residual relations and the fixed-gate verifier}\label{app:verifier}

We express harmonicity as a sparse common-kernel problem and use two results of
Ref.~\cite{WangExactZero}, the coefficient-multiplication relation of
Lemma~\ref{lem:ver-multiplier} and the common-kernel verification theorem,
Theorem~\ref{thm:exact-common-kernel-verification}, which is proved below. The relations
involved may have dimension exponential in \(S_{\mathrm{in}}\). They are therefore
represented by polynomial-length labels and exact access circuits, with each access query
taking polynomial time, and we first make this precise.

\subsection{Uniform exact access}
\label{app:uniform-access}

An ancillary qubit is \emph{clean} when it is initialized in \(\ket0\) and
returned to \(\ket0\). Every access circuit below has the form
\(V^{-1}CV\), where \(V\) computes the answer into ancillary qubits and
\(C\) adds it to the output register, so its ancillary qubits are clean.

\begin{definition}[Uniform exact access]
\label{def:uniform-access}
An exact sparse relation \(R\) is a finite sparse linear map with exactly represented
coefficients, given for each valid input, where an input is valid when a fixed
deterministic test accepts it and invalid otherwise. Each row and column of \(R\) has a
unique canonical label of fixed length. Row and column access enumerate the nonzero
entries of a row or a column, and value and adjoint-value access return a coefficient
and its complex conjugate. The encoded coordinate size of \(R\) is the largest bit
length of a coefficient coordinate or denominator. The relation has uniform exact access
when the following three conditions hold.
\begin{itemize}
\item[(i)] The test is defined on every input, and all ancillary qubits of
the access circuits are clean.
\item[(ii)] One deterministic polynomial-time algorithm performs the test and
constructs the access circuits from the input. The encoded coordinate size, the
sparsity, the label length, the cost of the arithmetic, and the resources of the
access circuits are bounded by one fixed polynomial in \(S_{\mathrm{in}}\).
\item[(iii)] For every valid input, all entries of \(R\) share one positive
common denominator \(\mbcden\) and have the form
\(\mbcden^{-1}(v_0+v_1\zeta_8+v_2\zeta_8^2+v_3\zeta_8^3)\) with
\(\zeta_8=e^{i\pi/4}\) and integers \(v_0,\ldots,v_3\), where
\(\mbcden\) and every \(|v_0|,\ldots,|v_3|\) are bounded numerically by
one fixed polynomial in \(S_{\mathrm{in}}\).
\end{itemize}
\end{definition}

\subsection{The residual relation}
\label{app:residual-relation}

One construction covers all four problems, which differ only in two diagonal projectors.
For an input of one of them, let \(\mbP\) and \(\mbP'\) be the projectors of its row in
the following table, where \(\mbP_\ell\) is the orthogonal projector onto \(\F_M^\ell\),
and define the residual map
\begin{equation}\label{eq:residual-map}
 R:\F_M\to\F_M^{\oplus3},\qquad
 R\psi=\bigl((I-\mbP)\psi,\ \mbP'D\mbP\psi,\ \mbP'D^\dagger\mbP\psi\bigr).
\end{equation}
\begin{center}
\begin{tabular}{@{}l|c|c@{}}
Problem&\(\mbP\)&\(\mbP'\)\\\hline
total cohomology&\(I\)&\(I\)\\
specified degree \(\ell\)&\(\mbP_\ell\)&\(I\)\\
constrained, Fock adjoint&\(\mbP_{\mbcirc,\ell}\)&\(I\)\\
constrained, restricted adjoint&\(\mbP_{\mbcirc,\ell}\)&\(\mbP_{\mbcirc}\)
\end{tabular}
\end{center}

\begin{lemma}[Residual map]
\label{lem:residual-map}
Suppose that the input satisfies the promise of its problem. Then \(\ker R\ne0\)
exactly on YES instances, and on NO instances
\(\norm{R\psi}\ge g(M)^{-1}\norm\psi\) for every \(\psi\in\F_M\).
\end{lemma}
\begin{proof}
The kernel consists of the vectors \(\psi\in\Ran\mbP\) with
\(\mbP'D\psi=\mbP'D^\dagger\psi=0\). In the first two rows these are the harmonic
vectors, of degree \(\ell\) in the second row, and
Theorem~\ref{thm:discrete-hodge} applies. In the third row they are zero and the
vectors of the YES condition. In the last row the promise
\(DV_{\mbcirc}\subseteq V_{\mbcirc}\) gives \(\mbP_{\mbcirc}D\psi=D\psi\) for
\(\psi\in V_{\mbcirc}\), and \(\mbP_{\mbcirc}D^\dagger\psi=D_{\mbcirc}^\dagger\psi\)
there, so they are again zero and the vectors of the YES condition.

By these identities, and by \eqref{eq:energy} in the first two rows, the NO condition
says that
\(\norm{\mbP'D\mbvec}^2+\norm{\mbP'D^\dagger\mbvec}^2 \ge g(M)^{-2}\norm\mbvec^2\) for
every \(\mbvec\in\Ran\mbP\). For \(\mbvec=\mbP\psi\) this gives
\(\norm{R\psi}^2\ge\norm{(I-\mbP)\psi}^2+g(M)^{-2}\norm{\mbP\psi}^2 \ge
g(M)^{-2}\norm\psi^2\), since \(g(M)\ge1\).
\end{proof}

The entries of \(R\) can have large denominators, so we now replace every product with
an input coefficient in it by the relation of Lemma~\ref{lem:ver-multiplier}. Such a
product belongs to an incidence whose source is fixed by \(\mbP\) and whose target is
fixed by \(\mbP'\), which we call active. For an active forward or adjoint incidence
\(\mbinc\) with source \(z_{\mbinc}\), take a multiplier with input
\(\psi_{z_{\mbinc}}\), the coordinate of \(\psi\) at \(z_{\mbinc}\), and with the
coefficient of the listed word, conjugated for an adjoint incidence. Denote its
residual, history and endpoint by \(\epsilon_{\mbinc}\), \(h_{\mbinc}\) and
\(y_{\mbinc}\). The endpoints of the forward incidences and those of the adjoint
incidences, summed by target with their CAR signs, form vectors \(\mbagg_+\) and
\(\mbagg_-\), which take the place of the last two components of \(R\psi\). With
\(\epsilon=(\epsilon_{\mbinc})_{\mbinc}\) and \(h=(h_{\mbinc})_{\mbinc}\), we define
\[
 \widetilde R(\psi,h)=\bigl(\epsilon,(I-\mbP)\psi,\mbagg_+,\mbagg_-\bigr)
\]
and call the coordinates of \(\psi\) the core amplitudes. For the bounds, let \(T\) be
the number of occurrences, and put \(u=S_{\mathrm{in}}+1\) and
\begin{equation}
\label{eq:total-conditioning-polynomial}
 P_e=20u,\qquad P_h=100u,\qquad C_e=1+TP_e,
 \qquad P=(1+2TP_h)g(M)C_e+2P_h .
\end{equation}

\begin{lemma}[Residual relation]
\label{lem:residual-relation}
Projection onto the core amplitudes maps \(\ker\widetilde R\) isomorphically onto
\(\ker R\). On a NO instance, \(\norm{(\psi,h)}\le P\,\norm{\widetilde R(\psi,h)}\) for
every \((\psi,h)\). The relation \(\widetilde R\) has uniform exact access
(Definition~\ref{def:uniform-access}) over a fixed finite subset of \(K_8\), with row
and column labels of \(128u\) bits. Every row and every column has at most \(16u^2\)
nonzero entries, and \(\norm{\widetilde R}\le32u^2\).
\end{lemma}
\begin{proof}
At zero residual every history is determined by its core amplitude and has the
exact endpoint, so the aggregation rows are those of \(R\), and the projection is
bijective on the kernels.

On a NO instance let \(\mbres=\widetilde R(\psi,h)\). Every endpoint error enters
one aggregation row, and such a row has at most \(T\) endpoints, so the endpoint
estimate of Lemma~\ref{lem:ver-multiplier} and Cauchy--Schwarz give
\(\norm{R\psi}\le C_e\norm\mbres\), and hence
\(\norm\psi\le g(M)C_e\norm\mbres\) by Lemma~\ref{lem:residual-map}. Each core
amplitude feeds at most \(2T\) histories, so the history estimate gives
\(\norm h^2\le2P_h^2(2T\norm\psi^2+\norm\epsilon^2)\). The two bounds together
prove the second assertion.

For the access, we first describe the labels. The type of a label distinguishes core
columns, history columns, multiplier rows, aggregation rows and complement rows, and the
Horner stages of a multiplier from its factor stages. A core column or complement row is
labeled by its occupation word, an aggregation row by its target and orientation, and a
multiplier row or history column by the occurrence index, orientation and source of its
incidence and by a binary stage index. Such a label is canonical only for an active
incidence. In each multiplier block \(s_0\) has no column, \(q_0\) uses the label of
\(s_{m_0}\), and \(y\) uses that of \(q_{L_0}\). By Lemma~\ref{lem:ver-multiplier} a
stage index has at most \(S_{\mathrm{in}}+4\) bits, since \(t<2^{S_{\mathrm{in}}}\), so
\(128u\) bits suffice after padding with zeros.

With these labels, the rows and columns can be enumerated. A multiplier row lists the
variables in its equation, an aggregation row enumerates
the active incidences with its target by Lemma~\ref{lem:car-incidence-enumeration},
and a complement row has at most one entry. A core column meets the Horner rows of
the multipliers of the active incidences with its word as source and its complement
row, and a history column meets the neighboring recurrence rows and, if it carries an
endpoint, one aggregation row. The tests of \(\mbP\) and \(\mbP'\) compare the
particle number with \(\ell\) and evaluate \(\mbcirc\), as in
Appendix~\ref{sec:canonical-syntax}, and value and adjoint-value access return an
entry and its complex conjugate. All these circuits are constructed from the input
in polynomial time.

The entries are coefficients of multipliers and signed units. Since
\(\sqrt2=\zeta_8-\zeta_8^3\) and \(i\sqrt2=\zeta_8+\zeta_8^3\), they have the
common denominator \(2\) and bounded coordinates in the basis
\((1,\zeta_8,\zeta_8^2,\zeta_8^3)\). A core column has at most
\(2T(3S_{\mathrm{in}}+5)+1\) entries, a history column at most three, an
aggregation row at most \(T\) and a multiplier row at most three, all at most
\(16u^2\). Every entry has modulus at most two, so the row and column sums give the
bound on the norm.
\end{proof}

\subsection{Hermitian completion and the fixed-gate verifier}
\label{sec:hermitian-verifier}

Rudolph's verifier takes a Hermitian matrix of norm at most one, so we complete a
relation to such a matrix with the same kernel. For a relation \(R:X\to Y\) with
\(\norm R\le L\) for a positive rational \(L\), put \(B=2\lceil L\rceil+2\). The
Hermitian completion of \(R\) is
\[
 A=\frac1B\begin{pmatrix}0&R^\dagger\\ R&I\end{pmatrix}
\]
on the canonical labels, which are a block bit followed by a column or row label of
\(R\), extended by the identity on noncanonical labels. For an invalid input, \(A\)
is the identity.

\begin{lemma}[Hermitian completion]\label{lem:completion}
On the canonical labels \(\ker A=\ker R\oplus\{0\}\), and \(\norm A\le1\). If
\(R^\dagger R\succeq P^{-2}I\) for some \(P>0\), then
\(\sigma_{\min}(A)\ge\min(P^{-2},1)/B^2\). If \(R\) has uniform exact access and
\(L\) is polynomially bounded and computable in polynomial time, then \(A\) has
uniform exact access.
\end{lemma}
\begin{proof}
On canonical labels \(A(v,w)=0\) gives \(w=-Rv\) and \(R^\dagger Rv=0\), so
\(Rv=0\) and \(w=0\). A nonzero singular value \(\sigma\) of \(R\) gives the
eigenvalues \((1\pm\sqrt{1+4\sigma^2})/(2B)\) of \(A\), and the remaining
codomain directions have eigenvalue \(1/B\). Since \(\sigma\le L\), all of them
have modulus at most \(1/2\), and
\[
 \frac{\sqrt{1+4\sigma^2}-1}{2B}
 =\frac{2\sigma^2}{B(\sqrt{1+4\sigma^2}+1)}\ge\frac{\sigma^2}{B^2},
\]
which gives the bound on \(\sigma_{\min}(A)\), as \(B\ge1\).

A domain row of \(A\) uses column access to \(R\) and conjugates the values, which
in the basis \((1,\zeta_8,\zeta_8^2,\zeta_8^3)\) sends \((v_0,v_1,v_2,v_3)\) to
\((v_0,-v_3,-v_2,-v_1)\). A codomain row uses row access and adds the diagonal
entry. If \(\mbcden\) is the common denominator of \(R\), then \(B\mbcden\) is one
for \(A\), with numerator \(\mbcden\) for the codomain identity and \(B\mbcden\) on
noncanonical labels. The Boolean gates of the access circuits have exact
decompositions over \(\mathcal G\), since \(\mbgX=\mbgH\mbgT^4\mbgH\),
\(\mbgT^\dagger=\mbgT^7\), and the Toffoli gate equals the standard product of two
gates \(\mbgH\), seven gates \(\mbgT\) or \(\mbgT^\dagger\) and six gates
\(\mathrm{CNOT}\), without an extra phase~\cite[App.~A.1]{WangExactZero}.
\end{proof}

For \(K_8\), the gate set of~\cite[eq.~(7)]{Rudolph2024gateset} is
\(\{\mbgH,\mathrm{CNOT},\operatorname{diag}(1,\zeta_8)\}=\mathcal G\), and the
following theorem is a special case of Lemma~6.1 of~\cite{Rudolph2024gateset}.

\begin{theorem}[{Rudolph~\cite[Problem~2.9, Definition~2.12 and Lemma~6.1]{Rudolph2024gateset}}]
\label{thm:rudolph-verifier}
Let \(\varepsilon\) be a function of \(n\) with \(\varepsilon(n)\le n^{-c}\) for a
constant \(c>0\). Consider the promise problem whose inputs are Hermitian matrices \(H\)
on \(n\) qubits with \(\norm H\le1\), each given by a circuit of size polynomial in
\(n\) that computes the indices and values of the nonzero entries of a given row or
column, with entries in \(K_8\) whose common denominator and integer coordinates in the
basis \((1,\zeta_8,\zeta_8^2,\zeta_8^3)\) are bounded in absolute value by a polynomial
in \(n\). Its YES instances satisfy \(\sigma_{\min}(H)=0\), and its NO instances satisfy
\(\sigma_{\min}(H)\ge\varepsilon(n)\). This problem has a polynomial-time uniform family
of verifier circuits over \(\mathcal G\) that has perfect completeness and accepts every
witness of a NO instance with probability at most \(1-\varepsilon'\) for some
\(\varepsilon'\in\varepsilon^{O(1)}\).
\end{theorem}

\begin{theorem}[Exact sparse common-kernel verification]
\label{thm:exact-common-kernel-verification}
Let \(R\) be an exact sparse relation over \(K_8\) with uniform exact access. Suppose
that every valid input determines positive rationals \(L\) and \(P^{-2}\), computable in
polynomial time and with polynomially bounded numerators and denominators, such that
\(\norm R\le L\). Then the promise problem whose YES instances satisfy \(\ker R\ne0\)
and whose NO instances satisfy \(R^\dagger R\succeq P^{-2}I\) lies in \(\QMAone\) over
\(\mathcal G\).
\end{theorem}
\begin{proof}
Pad the labels of the Hermitian completion \(A\) with zeros to a length
\(n\ge S_{\mathrm{in}}\) that is polynomial in \(S_{\mathrm{in}}\), where the added labels
are noncanonical. There is a polynomial \(r\) with \(r(n)\ge n\) and
\(\min(P^{-2},1)/B^2\ge1/r(n)\) on every valid input, so by
Lemma~\ref{lem:completion}, \(A\) satisfies the hypotheses of
Theorem~\ref{thm:rudolph-verifier} with \(\varepsilon=1/r\), and YES and NO
instances of the problem give YES and NO instances there. The amplification in
Section~\ref{sec:problems-inputs} bounds the acceptance probability on NO
instances by \(1/2\).
\end{proof}

\subsection{Proof of the containment theorem}
\label{app:containment-proofs}

\begin{proof}[Proof of Theorem~\ref{thm:containment}]
Restricting the inputs by a bound on the diameter or on the factor count keeps the
promise and the YES and NO conditions, so it suffices to treat the problems without
these bounds. By Lemmas~\ref{lem:residual-map} and~\ref{lem:residual-relation}, a YES
instance gives \(\ker\widetilde R\ne0\), and a NO instance gives
\(\widetilde R^\dagger\widetilde R\succeq P^{-2}I\). Since \(T,M\le S_{\mathrm{in}}\),
the integer \(P\) of \eqref{eq:total-conditioning-polynomial} is bounded by a fixed
polynomial in \(S_{\mathrm{in}}\). Theorem~\ref{thm:exact-common-kernel-verification},
applied to \(\widetilde R\) with \(L=32u^2\) and this \(P\), gives the verifier.
\end{proof}

\section{Proofs deferred from the main text}
\label{app:deferred}

This appendix gives the proofs deferred from Sections~\ref{sec:model},
\ref{sec:geometry}, \ref{sec:positive} and~\ref{sec:cubic}.

\subsection{The geometric bounds}
\label{app:geometry-proofs}

\begin{proof}[Proof of Lemma~\ref{lem:geometry}]
We first count the modes of a word. The input terms are \(\alpha_kUL_{\ell,k}\), which
vanishes for \(k>0\), and \(\beta_kVL_{r,k}\). Since \(\alpha_0=1\), their clock factors
expand into words with one marker creator, number operators on at most three rail modes of
the cell and number operators on at most two guard modes, so on at most six modes. A data
word adds at most four modes, which gives 10. A word without input acts on at most
nine modes, attained by \(Z\) with both guards.

For the diameters, we locate the words of each cell on the chain, beginning with those
without input. For \(1\le k\le n-3\),
the guarded support of cell \(k\) lies in the clock positions \([6k-2,6k+8]\), namely
the last two modes of \(\mathcal P_k\), all of \(\mathcal P_{k+1}\) and the first three
modes of \(\mathcal P_{k+2}\). Between its first and its last mode lie one mode of
\(\mathcal P_k\), the packets \(C_{k+1},\mathcal P_{k+1},C_{k+2}\) and two modes of
\(\mathcal P_{k+2}\), so the diameter is at most \(1+11+6+11+3=32\). For \(k=0\) and for
\(k=n-2\) a guard is absent, so the guarded support lies in the clock positions \([6k,6k+8]\) or
\([6k-2,6k+6]\), respectively, and the diameter is at most \(30\). A word of a
bridge \(\Xi_k\) lies between the fifth mode of \(\mathcal P_{k+1}\) and the third mode of
\(\mathcal P_{k+2}\) and has diameter at most \(1+11+3=15\).

The clock factor \(\beta_kV\) acts on modes between the clock positions \(6k+2\) and
\(6k+8\), the third modes of \(\mathcal P_{k+1}\) and of \(\mathcal P_{k+2}\), and its input
\(L_{k+2}\) is supported on \(C_{k+2}\cup C_{k+3}\). An input word of this kind therefore
lies between the third mode of \(\mathcal P_{k+1}\) and the last mode of \(C_{k+3}\).
Between them lie three modes of \(\mathcal P_{k+1}\), the packets
\(C_{k+2},\mathcal P_{k+2}\) and ten modes of \(C_{k+3}\), so the diameter is at most
\(3+11+6+11=31\). For \(k=n-2\) the word ends already at the single mode of \(\mathcal P_n\),
because \(\beta_{n-2}=1\) and \(C_{n+1}=\varnothing\). The words of \(UL_1\) lie between the
first mode of \(C_1\) and the last mode of \(C_2\), so their diameter is at most \(27\).

Finally, each cell and each bridge contributes a bounded number of words without input,
and each data occurrence enters exactly one input term, whose clock coefficient expands
into at most four words. So the list has \(O(n+K)=O(N)\) occurrences, by
\eqref{eq:rawlist} and \(n=N\).
\end{proof}

\subsection{Completeness on a line}
\label{app:completeness-proofs}

\begin{proof}[Proof of Theorem~\ref{thm:main}]
Membership is Theorem~\ref{thm:containment}. For hardness, start from a promise
problem in \(\QMAone\). Theorems~\ref{thm:source-chain} and~\ref{thm:construction},
applied to its verifier circuits as in Section~\ref{sec:source-gates}, give a
polynomial-time map from its inputs to exact list data \(\Dhat\) on \(M=17N-5\)
modes with \(\Dhat^2=0\), and by Lemma~\ref{lem:geometry} the words of \(\Dhat\)
satisfy the bounds on support and diameter.

\emph{The polynomial \(g\).} By Theorem~\ref{thm:source-chain}(iv) and
Lemma~\ref{lem:grouping} there are a nondecreasing integer polynomial \(P\ge1\) and
an integer \(\kappa_0\) with \(\gamma^{-1}\le P(N)\) and \(\kappa\le\kappa_0\) for
all these sources. Put \(g(x)=4\kappa_0(x+1)P(x)+64(x+1)^2\). Since \(n=N\le M\),
\[
 \frac{4\kappa n}{\gamma}+16(2n-1)^2\le4\kappa_0MP(M)+64M^2\le g(M),
\]
so \eqref{eq:maingap} gives \(\Delta_{\Dhat}\succeq g(M)^{-2}I\) on \(\F_M\) for
every NO input.

\emph{The polynomial \(p\).} The list has \(O(M)\) occurrences, each with at most
\(20\) factors, and by Remark~\ref{rem:output} all coefficients come from one fixed finite
set, as the theorem claims. So the encoded length, also with the codeword of a degree, is
\(O(M\log M)\) and at most \(p(M)\) for a suitable polynomial \(p\), which we also take at
least as large as the length of the encoding of \(\mbcirc_{\top}\).

\emph{The problems.} Let \(\ell=m+N\), where \(m=2n-2\). Then
\(\ell=3N-2\le M\). On a YES input, \eqref{eq:maincohom} gives
\(H^\ell(\Dhat)\ne0\), and on a NO input the bound on \(\Delta_{\Dhat}\) holds on
all of \(\F_M\). So \(\Dhat\) is a hard instance of the total-cohomology problem and
\((\Dhat,\ell)\) is one of the problem at a specified degree. With the circuit
\(\mbcirc_{\top}\), \((\Dhat,\ell)\) is a hard instance of both variants of the
constrained problem, which coincide with the problem at a specified degree for this
circuit (Section~\ref{sec:constraints}).
\end{proof}

\subsection{Positive thresholds}
\label{app:positive-proofs}

\begin{proof}[Proof of membership in Proposition~\ref{prop:positive}]
The verifier estimates \(\langle\psi,\Delta_D\psi\rangle\) from Pauli
measurements, as in the proof of~\cite[Proposition~8.1]{WangExactZero}. Let
\(D\) be an input with \(T\) occurrences. The Jordan--Wigner transformation in
the order of the modes maps the occupation basis of \(\F_M\) to the
computational basis of \(M\) qubits and writes a normal word on \(s\le k\)
modes as a sum of \(2^s\) Pauli words with coefficients of modulus \(2^{-s}\).
Multiplying out \(DD^\dagger+D^\dagger D\) and collecting equal Pauli words
gives
\[
 \Delta_D=\sum_{j=1}^{J}\theta_jP_j,\qquad J\le2^{2k+1}T^2,\qquad
 \sum_{j=1}^{J}\abs{\theta_j}\le2T^2,
\]
where the \(\theta_j\) are real because \(\Delta_D\) is Hermitian. These coefficients
can have large denominators. In polynomial time one can still compute real dyadic
numbers \(\tilde\theta_j\) with \(\abs{\tilde\theta_j-\theta_j}\le g(M)^{-2}/(8J)\),
since an input coefficient whose exponent \(t\) is much larger than the bit lengths of
its coordinates can be replaced by zero and all others can be written out. Then
\(\widetilde\Delta=\sum_j\tilde\theta_jP_j\) satisfies
\(\norm{\widetilde\Delta-\Delta_D}\le g(M)^{-2}/8\).

Let \(B\) be the least power of two with \(B\ge\max\{1,\sum_j\abs{\tilde\theta_j}\}\),
which is polynomially bounded. On a witness of \(M\) qubits, the verifier chooses \(j\)
with probability \(\abs{\tilde\theta_j}/B\), measures \(P_j\) and accepts if the outcome
and \(\tilde\theta_j\) have opposite signs. With the remaining probability it accepts
with probability \(1/2\). It therefore accepts a state \(\psi\) with probability
\(\tfrac12-\tfrac1{2B}\langle\psi,\widetilde\Delta\psi\rangle\), and the expectation
here is at most \(\tfrac14g(M)^{-2}\) for a suitable \(\psi\) on a YES instance and at
least \(\tfrac78g(M)^{-2}\) for every \(\psi\) on a NO instance. The two acceptance
probabilities differ by at least \(\tfrac5{16B}g(M)^{-2}\), and standard
amplification~\cite{Kitaev2002,MarriottWatrous2005} gives membership in
\(\mathrm{QMA}\). At a specified degree the verifier first measures the particle number
and rejects if it is not \(\ell\). The state after this measurement lies in
\(\F_M^\ell\), so the same two bounds apply.
\end{proof}

\begin{proof}[Proof of hardness in Proposition~\ref{prop:positive}]
By Corollary~\ref{cor:qma} we may start from a promise problem in \(\QMAone\). Its
hard instances from the proofs of Theorems~\ref{thm:main} and~\ref{thm:five-modes}
satisfy the YES and NO conditions of the positive-threshold problems, which proves
hardness without the restriction to inputs with zero cohomology.

For this restriction put \(\mu_0=2^{-\lceil\log_2(3g(M))\rceil}\), where \(M\) is the
number of modes of \(\Dhat\) or \(D_{\mathrm{aux}}\), and use \(\Lsharp+\mu_0I\) in
place of \(\Lsharp\) in the construction. The list \eqref{eq:rawlist} gains one
occurrence of the identity word, with coefficient \(\mu_0\), which we assign to the
first block. The new operators \(L_j\) are positive semidefinite, preserve the particle
number
and satisfy \eqref{eq:clock-input}, and \(\kappa\) stays bounded by an absolute
constant that does not depend on \(g\). The exponent of \(\mu_0\) is \(O(\log M)\). So
the construction works for every sufficiently large \(g\) and, depending on \(g\),
every sufficiently large \(p\).

Let \(D\) be the resulting differential. Since \(\Lsharp\succeq0\), the operator
\(\Lsharp+\mu_0I\) is invertible for every input, and so \(H^\bullet(D)=0\), by
Lemma~\ref{lem:elimination} and Theorem~\ref{thm:clock-sdr} on the line and by
\(\Delta_D=(\Lsharp+\mu_0I)^2\) for five modes. On a NO instance
\(\Lsharp+\mu_0I\succeq\Lsharp\succeq\gamma I\), and as before this gives
\(\Delta_D\succeq g(M)^{-2}I\).

On a YES instance we construct a state of low energy from a unit eigenvector \(u\in W\)
of \(\Lsharp+\mu_0I\) with \(N\) particles and eigenvalue \(\mu_0\). For five modes the
state \(u\) with the auxiliary mode empty has energy \(\mu_0^2\le\tfrac19g(M)^{-2}\). On
the line, the operator \(S=\sum_jL_j=(\Lsharp+\mu_0I)/\kappa\) satisfies
\(Su=(\mu_0/\kappa)u\). Let \(x\) be the domain vector of the path complex with
coordinates
\[
 z_j=u\quad(1\le j\le n),\qquad
 v_j=\frac jn\,Su-\sum_{i\le j}L_iu\quad(0\le j\le n).
\]
Then \(v_0=v_n=0\), as \eqref{eq:typed} requires, and \eqref{eq:typed} gives \(a_j=0\)
and \(b_j=\frac1nSu\). So \(\norm{M_{\mathrm{path}} x}^2=\mu_0^2/(n\kappa^2)\), while
\(\norm x^2\ge n\). To pass to the clock, recall that \(\ret=\inc^\dagger\) in
Theorem~\ref{thm:clock-sdr}, so \(\inc\) is isometric and intertwines \(D_{\mathrm{path}}\) and
\(D_{\mathrm{path}}^\dagger\) with \(Q\) and \(Q^\dagger\). Since \(D_{\mathrm{path}}^\dagger x=0\),
the energy of \(x\) for \(\Delta_{D_{\mathrm{path}}}\) is \(\norm{M_{\mathrm{path}} x}^2\), and \(\inc x\) has
the same energy for \(\Delta_Q\) and has \(m+N\) particles. Since
\(\Delta_D=\tfrac1{16}U_\pi\Delta_QU_\pi^\dagger\), the least
eigenvalue of \(\Delta_D\) on \(\F_M^\ell\) with \(\ell=m+N\) is at most
\((\mu_0/(4n\kappa))^2\le\tfrac19g(M)^{-2}\). The least eigenvalue on \(\F_M\) is not
larger, so the YES conditions of both problems hold.

It remains to show that \(Dh+hD\ne I\) for every linear combination
\(h=\sum_j\chi_jc_j\), which we do by comparing expectations. On the line,
\(\tfrac14U_\pi^\dagger hU_\pi\) is again such a combination, so we may consider \(Q\) in
place of \(D\). Let \(v\in W\) be a unit vector. The proof of
Lemma~\ref{lem:clock-chain} shows that
\(Q(w_1\otimes v)=y_0\otimes v-y_2\otimes v\) and that no state is mapped into
\(w_1\), so \(Q^\dagger(w_1\otimes v)=0\). An annihilation operator takes no
component of \(y_0\otimes v\) or \(y_2\otimes v\) to \(w_1\otimes v\), since the rail
words of \(w_0\), \(w_1\) and \(w_2\) are different and have one particle on every rail.
Hence
\[
 \langle w_1\otimes v,(Qh+hQ)(w_1\otimes v)\rangle
 =\bigl\langle w_1\otimes v,h\bigl((y_0-y_2)\otimes v\bigr)\bigr\rangle=0 ,
\]
whereas the identity gives one. For five modes let \(\psi\in W\) be a unit vector,
with the auxiliary mode empty. Then \(\langle\psi,(Dh+hD)\psi\rangle
=\chi_{\mathrm{aux}}\langle\psi,(\Lsharp+\mu_0I)\psi\rangle\). This cannot be one for
every such \(\psi\), since \(\Lsharp\) has the eigenvalue \(N\) on the vacuum and at
least \(100N\) as its expectation in the state with all data modes occupied.
\end{proof}

\subsection{Words on two modes}
\label{app:cubic-proof}

This subsection proves Theorem~\ref{thm:cubic} and the first assertion of
Remark~\ref{rem:cubic-least}, beginning with the equations \eqref{eq:cubic-nil}. For \(x\ne
x'\) we have \(T_xc_{x'}^\dagger=c_{x'}^\dagger(T_x+w_{xx'})\), because
\(n_{x'}c_{x'}^\dagger=c_{x'}^\dagger(n_{x'}+1)\). The operators \(T_x\) commute with one
another, and \(T_x\) does not involve mode \(x\), so pairing the products for \((x,x')\) and
\((x',x)\) gives
\[
 D^2=\sum_{x<x'}c_x^\dagger c_{x'}^\dagger\bigl(w_{xx'}T_{x'}-w_{x'x}T_x\bigr).
\]
On an occupation state, the term of a pair vanishes unless both of its modes are empty, and
then it fills them, so different pairs give different states. Hence \(D^2=0\) exactly when,
for every pair, \(w_{xx'}T_{x'}-w_{x'x}T_x\) vanishes on all states in which \(x\) and \(x'\)
are empty. The constant term and the coefficients of the other \(n_y\) give
\eqref{eq:cubic-nil}.

\subsubsection{Units and sinks}
\label{sec:cubic-components}
Let \(D^2=0\). Call a mode \(x\) a control if \(w_{xy}\ne0\) for some \(y\), and a sink
otherwise. If \(w_{xx'}\ne0\), then \eqref{eq:cubic-nil} leaves two cases. If \(w_{x'x}=0\),
it gives \(a_{x'}=0\) and \(w_{x'y}=0\) for all \(y\), so \(x'\) is a sink. If
\(w_{x'x}\ne0\), it gives, with \(\lambda=w_{x'x}/w_{xx'}\),
\begin{equation}\label{eq:unit-rows}
 a_{x'}=\lambda a_x,\qquad w_{x'y}=\lambda w_{xy}\quad(y\ne x,x').
\end{equation}
So for two controls, \(w_{xx'}\ne0\) implies \(w_{x'x}\ne0\), and by \eqref{eq:unit-rows} the
operators \(T_x\) and \(T_{x'}\) then involve the same modes other than \(x\) and \(x'\). In
particular, if \(x,x',x''\) are distinct controls with \(w_{xx'}\ne0\) and \(w_{x'x''}\ne0\), then
\(w_{xx''}\ne0\). The controls therefore fall into classes, which we call units, such that
\(w_{xx'}\ne0\) for any two distinct controls \(x,x'\) of one unit and \(w_{xx'}=0\) for controls
of different units. So any two modes of a unit \(u\) occur together in a word of the list, and
\(u\) has diameter at most \(\rho\) and at most \(\rho+1\) modes. For \(x\in u\) the operator \(T_x\) involves only
modes of \(u\) and sinks, and the operators \(T_x\) with \(x\in u\) involve the same set \(N(u)\)
of sinks.

Let \(Y\) be the union of the sets \(N(u)\), and let \(Y_0\) consist of the other sinks. By the
first case \(a_y=0\) for \(y\in Y\), so \(D\) does not change the occupation of the modes in
\(Y\). On the states with a fixed occupation \(s\in\{0,1\}^Y\) we have
\begin{equation}\label{eq:control-form}
 D=\sum_uD_{u,s}+\sum_{y\in Y_0}a_yc_y^\dagger,\qquad
 D_{u,s}=\sum_{x\in u}c_x^\dagger\Bigl(a_x+\sum_{y\in N(u)}w_{xy}s_y
  +\sum_{x'\in u\setminus\{x\}}w_{xx'}n_{x'}\Bigr).
\end{equation}
The summands are odd operators on disjoint sets of modes, so each of them anticommutes with
the others and with their adjoints. The square of \(D\) is therefore the sum of their squares.
Since these change the occupations of disjoint sets of modes, each of them vanishes, and
\begin{equation}\label{eq:control-laplacian}
 \Delta_D=\sum_u\Delta_{D_{u,s}}+\sum_{y\in Y_0}\abs{a_y}^2
\end{equation}
on these states. The Laplacians of the summands are even operators on disjoint sets of modes.
After a permutation of the modes as in \eqref{eq:permsign} that makes every unit consecutive,
they act on different tensor factors, so the harmonic space of \(D\) on these states is the
tensor product of the harmonic spaces of the summands. Hence the Poincar\'e polynomial of
\(D\), whose coefficient of \(z^r\) is the degree-\(r\) Betti number, is
\begin{equation}\label{eq:cubic-poincare}
 \prod_{y\in Y_0}P_y(z)\sum_{s\in\{0,1\}^Y}z^{\sum_ys_y}\prod_uP_{u,s}(z),
\end{equation}
where \(P_y=1+z\) if \(a_y=0\) and \(P_y=0\) otherwise, and \(P_{u,s}\) is the Poincar\'e
polynomial of \(D_{u,s}\) on the Fock space of the modes in \(u\). For a unit that consists of
one mode \(x\), the polynomial \(P_{u,s}\) is \(1+z\) if \(a_x+\sum_yw_{xy}s_y=0\) and zero
otherwise. If all units are of this kind, \eqref{eq:cubic-poincare} agrees with the weight
decomposition for a semidirect product of abelian Lie algebras with diagonal
action~\cite{CaglieroTirao2014}.

\subsubsection{Exact computation with succinct exponents}\label{sec:sparse-zero}
It remains to evaluate \eqref{eq:cubic-poincare} exactly, although the exponents of the
coefficients are binary encoded. Let \(K\) be a constant. A sum of polynomially many terms,
each the product of an integer with polynomially many bits and of at most \(K\) input
coefficients, is tested for zero without
expanding a denominator. Expand the products in the four rational coordinates of
\eqref{eq:coefficient}. In each coordinate, combine equal exponents, sort them from
largest to smallest, and carry an integer numerator. At a jump of the exponent by \(d\),
a nonzero carry must be divisible by \(2^d\) for the sum to vanish, which fails at once
if \(d\) exceeds its bit length. Otherwise divide the carry by \(2^d\) and add the next
numerator. The carry has polynomial bit length throughout, and the coordinate vanishes
exactly when no divisibility test fails and the final carry is zero. The method never
divides by an input coefficient. With \(K=1\) it finds the nonzero coefficients \(a_x\) and
\(w_{xy}\), hence the units and the sinks, and with \(K=2\) it checks \eqref{eq:cubic-nil}.

The polynomials \(P_{u,s}\) are determined by the ranks of the matrices of \(D_{u,s}\)
between consecutive degrees. These matrices have at most
\(K=\binom{\rho+1}{\lfloor(\rho+1)/2\rfloor}\) rows and at most \(K\) columns. Up to signs,
their entries are sums of at most \(2\rho+1\) of the coefficients \(a_x\) and
\(w_{xy}\), because \(u\) and \(N(u)\) together lie in a window of \(2\rho+1\) consecutive
modes. The ranks follow from zero tests of the minors, which are sums of the kind
above. Moreover \(N(u)\) has at most \(2\rho\) elements, so for each unit only a bounded
number of restrictions of \(s\) to \(N(u)\) occur.

Finally, a factor \(P_{u,s}\) with empty \(N(u)\) does not depend on \(s\) and can be taken out
of the sum in \eqref{eq:cubic-poincare}. Extend \(s\) by zero to the modes outside \(Y\) and
beyond the ends of the line. The remaining sum over \(s\) is then a sum of entries of a product
of transfer matrices, which are indexed by the values of \(s\), zero outside \(Y\), on windows of
\(2\rho\) consecutive modes. The matrix for the step from one window to the next sees the values on
\(2\rho+1\) consecutive modes. It contains a factor \(z^{s_y}\) if the added mode \(y\) lies in
\(Y\), and the factor \(P_{u,s}\) for every unit \(u\) for which the added mode is the last one
of \(N(u)\). All integer counts have at most \(M+1\)
bits, since the full Fock space has dimension \(2^M\). This proves Theorem~\ref{thm:cubic}.

\subsubsection{The least eigenvalue}\label{app:cubic-least}
We prove the first assertion of Remark~\ref{rem:cubic-least}. Fix the occupation \(s\) of
the modes in \(Y\). By \eqref{eq:control-laplacian} the Laplacian is then the constant
\(\sum_{y\in Y_0}\abs{a_y}^2\) plus the operators \(\Delta_{D_{u,s}}\), which act on
different tensor factors and preserve the number of particles in their units. Let
\(\lambda_{u,s}(r)\) be the least eigenvalue of \(\Delta_{D_{u,s}}\) on the \(r\)-particle
states of the modes in \(u\). The least eigenvalue of \(\Delta_D\) on \(\F_M^\ell\) is
therefore the minimum of
\[
 \sum_{y\in Y_0}\abs{a_y}^2+\sum_u\lambda_{u,s}(r_u)
\]
over all \(s\) and all numbers \(0\le r_u\le\abs u\) for which the number
\(\ell-\sum_ys_y-\sum_ur_u\) of particles left for the modes in \(Y_0\) lies between \(0\) and
\(\abs{Y_0}\). Since \(\lambda_{u,s}\) depends only on the values of \(s\) on \(N(u)\), the
computation along the line in Appendix~\ref{sec:sparse-zero}, with minima in place of sums and
with the number of particles as a further index, finds this minimum.

It remains to compute the at most \(M\) summands to within \(2^{-q}/M\) each. Let \(T\) be the
number of occurrences and let \(0<\epsilon\le1\). We replace every input coefficient by a
number with dyadic real and imaginary parts and an error of at most \(\epsilon\), namely by zero
if its exponent exceeds the bit length of its coordinates by at least
\(\log_2(1/\epsilon)+3\), and otherwise by rounding. Up to signs, the entries of the matrices
of \(D_{u,s}\) are sums of at most \((2\rho+1)T\) input coefficients. So the matrices of
\(\Delta_{D_{u,s}}\) change in norm by at most \(CT^2\epsilon\), where \(C\) depends only on
\(\rho\), and so do the numbers \(\abs{a_y}^2\) and, by Weyl's inequality, the eigenvalues.
Hence some \(\epsilon\) with \(\log_2(1/\epsilon)=q+O(\log(MT+1))\) suffices. Finally, the least
eigenvalue of a Hermitian matrix \(A\) of constant size with dyadic entries is found to any
given precision by bisection, since it is at least \(\lambda\) exactly when all principal
minors of \(A-\lambda I\) are nonnegative.

\subsection{Three factors at a specified degree}\label{app:cubic-hard}
\begin{proof}[Proof of Theorem~\ref{thm:cubic-hard}]
We first verify that \(D_H\) is a differential. The span of the modes \(y_{j,s}\) and
\(z_{a,k}\) is a two-step nilpotent ideal, since brackets of two \(y\) lie in the span
of the \(z\), which bracket trivially with all \(y\) and \(z\). The \(h_j\) act on it by
commuting diagonal maps, and by \eqref{eq:agr-bracket} each \(z_{a,k}\) has, under every
\(h_i\), the sum of the weights of any \(y_{j,s}\) and \(y_{j+1,t}\) whose bracket
contains it. So the \(h_j\) act by derivations, and the Jacobi identity holds. No
bracket has a component along an \(h_j\), so \(\alpha\) vanishes on
\([\mathfrak g,\mathfrak g]\) and \(D_H^2=0\). Every word of \eqref{eq:ce-form} has
factor count at most three, and \(D_H\) has charge one.

Next we show that outside one weight sector the Laplacian is at least one.
For each register \(j\) let \(W_j\) be the sum of the number operators of the
modes \(y_{j,s}\) and of the modes \(z_{a,k}\) of the projectors acting on
\(B_j\). Every word of \(D_H\) commutes with every \(W_j\). The mode
\(z_{a,k}\) of a projector on \(B_j\otimes B_{j+1}\) precedes \(h_{j+1}\), so
\(f^{z_{a,k}}_{z_{a,k}h_{j+1}}=-1\), and the words of the brackets with the
\(h_j\) combine to
\[
 D_H=d_y+\sum_{j=1}^Nc_{h_j}^\dagger(I-W_j),
\]
where \(d_y\) consists of the words of the first bracket in
\eqref{eq:agr-bracket}. On a joint eigenspace of the \(W_j\) on which
\(W_j=w\ne1\) for some \(j\), the map \(c_{h_j}/(1-w)\) anticommutes with
\(d_y\) and with every \(c_{h_i}^\dagger\), \(i\ne j\). It is therefore a
contracting homotopy of the restriction of \(D_H\) and has norm at most one,
so by Lemma~\ref{lem:least-norm} the Laplacian is at least one there.

There remains the joint eigenspace with all \(W_j=1\), on which the number of occupied
\(y\) modes is \(N\) minus twice the number of occupied \(z\) modes. The particle number
is therefore \(N\) minus the number of occupied \(z\) modes plus the number of occupied
\(h_j\). It is at most \(2N\), with equality exactly for the states in which all \(h_j\)
are occupied, no \(z\) is occupied and each block has one occupied \(y_{j,s}\). These
states correspond to a basis of \(B_1\otimes\cdots\otimes B_N\). On them \(D_H\)
vanishes, and
\(D_HD_H^\dagger=d_yd_y^\dagger=\sum_{a,k}\omega_{a,k}\omega_{a,k}^\dagger\), where
\(\omega_{a,k}=\sum_{s,t}u_{a,k}(s,t)\,c_{y_{j,s}}^\dagger c_{y_{j+1,t}}^\dagger\),
since the other terms contain \(c_zc_{z'}^\dagger\) with \(z\ne z'\), which vanishes
when no \(z\) mode is occupied. Each product \(\omega_{a,k}\omega_{a,k}^\dagger\) is a
sum of products of one hop inside block \(j\) and one hop inside block \(j+1\), and each
hop has sign \(+1\) because only empty \(y\) modes of its block lie between its ends.
Hence \(\omega_{a,k}\omega_{a,k}^\dagger\) acts as \(u_{a,k}u_{a,k}^\dagger\otimes I\),
and \(\Delta_{D_H}\) acts on these states as \(H\). This proves the first two
assertions.

For the complexity statements, apply Theorem~\ref{thm:source-chain} to a verifier
circuit. Assign each source projector \(P\) on one register \(B_j\) to a pair of
adjacent registers, as \(P\otimes I\) on \(B_j\otimes B_{j+1}\) if \(j<N\) and as
\(I\otimes P\) on \(B_{N-1}\otimes B_N\) if \(j=N\). Then \(H=H_{\mathrm{src}}\), and we
take \(\ell=2N\). The coefficients of \(D_H\) are entries of source projectors up to sign or
equal \(\pm1\), so they come from a fixed finite set by Theorem~\ref{thm:source-chain}(ii).
Each word acts on at most three modes, in two consecutive blocks, so by
Theorem~\ref{thm:source-chain}(i) its diameter is at most a constant \(\rho\), and the
number of modes satisfies \(N\le M=O(N)\). So \(p\) is chosen as in
Appendix~\ref{app:completeness-proofs}. On a YES circuit
\(H^\ell(D_H)\cong\ker H_{\mathrm{src}}\ne0\). On a NO circuit the Laplacian on
\(\F_M^\ell\) is at least \(\min\{\gamma,1\}=\gamma\), and by
Theorem~\ref{thm:source-chain}(iv) there is a nondecreasing integer polynomial \(g\ge1\)
with \(\gamma\ge g(N)^{-1}\ge g(M)^{-2}\). With the constraint circuit
\(\mbcirc_{\top}\), both variants of the constrained problem agree with this problem
(Section~\ref{sec:constraints}). For the positive threshold, Corollary~\ref{cor:qma}
makes the same reduction apply to every problem in \(\mathrm{QMA}\), since a zero mode
satisfies the YES condition of Definition~\ref{def:positive} and the NO conditions
agree. Membership follows from Theorem~\ref{thm:containment} and
Proposition~\ref{prop:positive}.
\end{proof}

\bibliographystyle{unsrtnat}
\bibliography{Reference}
\end{document}